\documentclass[11pt,letterpaper]{article}
\usepackage[margin=1in]{geometry}
\usepackage{amsmath,amssymb,amsthm,mathtools}
\usepackage{booktabs,array}
\newcolumntype{L}[1]{>{\raggedright\arraybackslash}p{#1}}
\usepackage[shortlabels]{enumitem}
\usepackage{microtype}
\usepackage{pgfplots}
\pgfplotsset{compat=1.18}
\usepackage{url}
\usepackage[hidelinks]{hyperref}

\newcommand{\E}{\mathbb E}
\newcommand{\R}{\mathbb R}
\newcommand{\C}{\mathbb C}
\newcommand{\Z}{\mathbb Z}
\newcommand{\N}{\mathbb N}
\newcommand{\T}{\mathbb T}
\newcommand{\Cx}{\mathbb C^{\times}}
\newcommand{\HH}{\mathcal H}
\newcommand{\MM}{\mathcal M}
\newcommand{\dom}{\mathcal D}
\newcommand{\dd}{\,\mathrm d}
\newcommand{\abs}[1]{\lvert #1\rvert}
\newcommand{\norm}[1]{\lVert #1\rVert}
\DeclareMathOperator{\Arg}{Arg}
\DeclareMathOperator{\sgn}{sgn}
\DeclareMathOperator{\Var}{Var}
\DeclareMathOperator{\Cov}{Cov}
\DeclareMathOperator{\tr}{tr}
\DeclareMathOperator{\supp}{supp}
\renewcommand{\Re}{\operatorname{Re}}
\renewcommand{\Im}{\operatorname{Im}}

\theoremstyle{plain}
\newtheorem{theorem}{Theorem}[section]
\newtheorem{proposition}[theorem]{Proposition}
\newtheorem{lemma}[theorem]{Lemma}
\newtheorem{corollary}[theorem]{Corollary}
\theoremstyle{definition}
\newtheorem{definition}[theorem]{Definition}
\newtheorem{assumption}[theorem]{Assumption}
\theoremstyle{remark}

\numberwithin{equation}{section}

\allowdisplaybreaks

\title{\bfseries A kime operator for repeated measurements:\\[2pt]
covariant normal observables, latent phase dynamics,\\[2pt] and falsifiable tests}
\author{Ivo D. Dinov\\[2pt]
\small University of Michigan, Ann Arbor, Michigan, USA\\
\small statistics@umich.edu
}
\date{\small December 15, 2026}

\begin{document}
\maketitle

\begin{abstract}
The complex-time (kime) coordinate $\kappa=te^{i\theta}$ attributes the variation among repeated measurements to an unobserved phase $\theta$, while the clock reading $t$ is measured. This study examines whether $\kappa$ can be represented by an operator, as position, momentum, and spin are, and the empirical interpretation of a kime operator. We show that no self-adjoint operator has kime values as spectral values, no continuous functional calculus encodes them in a real spectrum, and the continued evolution $e^{-i\kappa H}$ of a Hamiltonian that is bounded below and unbounded above is bounded only for $\Im\kappa\le0$. 
Instead, a normal operator realizes $\kappa$ exactly. By the Stone--von Neumann--Mackey theorem, covariance under clock dilations and phase rotations determines this operator up to unitary equivalence and multiplicity, with a dilation operator and an integer phase charge as its conjugate generators.
Because only the modulus is read, the empirical content of a kime model lies in the law of its latent phase. A calibrated scalar detector identifies the symmetrized increment law from two visits and the bivariate law from three visits. However, this does not generalize to identifying a trivariate law from four visits, as recorded detector orientations remove the reflection ambiguity and identify the joint phase law. For wrapped L\'evy phases, two harmonics at two lags give a drift-robust contrast that vanishes exactly when the phase has no jumps. We derive six tests and certify their size and power by simulation. These tests include time homogeneity, which separates three kime geometries, even and odd dependence of increments, Gaussianity test, and two tests of the Brownian law. Coherence ladders of entangled probes measure the complex characteristic function, and a Leggett--Garg inequality separates commutative kime models with noninvasive readout from noncommutative ones. A free quantum rotor violates it with $K_3=\sqrt2$ under sharp readout and with $K_3$ up to $1.43$ under a smooth readout of finite energy.
\end{abstract}
\vskip 15 pt

\vskip 15 pt



\newpage

\section{Introduction}\label{sec:intro}

Consider $N$ independent repetitions of one experimental preparation, each observed at chronological times $t_1<t_2<\dots<t_J$. In the spacekime program \cite{TCIU}, the variability among repetitions at a common time $t$ is attributed to an internal circular degree of freedom, and each repetition $k$ is assigned the complex time (kime)
\begin{equation}\label{eq:kime}
 \kappa_k(t)=t\,Z_k(t),\qquad Z_k(t)=e^{i\Theta_k(t)}\in\T=\{z\in\C:\abs z=1\}.
\end{equation}
The magnitude $t=\abs{\kappa}$ is read from a clock. No instrument in the basic experiment reports the kime phase $\Theta_k(t)$. Time is measured in seconds and angles in radians.

In quantum mechanics, position, momentum, and spin components are represented by self-adjoint operators whose spectral values are the possible outcomes of measurements, and time evolution is generated by the Hamiltonian \cite{gasiorowicz2003quantum}. Time itself is different. By Pauli's argument there is no self-adjoint time operator conjugate to a Hamiltonian that is bounded below \cite{Pauli,Galapon}, and time observables are described instead by covariant positive operator-valued measures (POVMs) \cite{BGL1994,Holevo,MugaBook,MugaLeavens} or relationally, through a clock subsystem \cite{PageWootters,Hohn}. The kime coordinate adds a second difficulty, because its phase is not recorded. In this manuscript, we adress the following three questions.
\begin{enumerate}[(Q1),leftmargin=3em]
\item \emph{Kinematics.} Is there an operator whose spectral values are kime values, and is it determined by natural symmetry requirements?
\item \emph{Measurement.} What does an experiment return when only the clock is read, and what can be identified by a detector whose response depends on the phase?
\item \emph{Falsifiability.} Which hypotheses about the phase can repeated measurements reject, and with what statistical guarantees?
\end{enumerate}

This manuscript is organized as follows.
Section~\ref{sec:obstructions} identifies the core \emph{obstructions} including, no self-adjoint operator has the kime values as spectral values, no continuous functional calculus encodes them in a real spectrum (Proposition~\ref{prop:noencode}), a positive clock admits no translation-covariant projection-valued measure (Proposition~\ref{prop:pauli}), and the analytically continued evolution $e^{-i\kappa H}$ is bounded exactly on the closed lower half-plane (Proposition~\ref{prop:kimeevolution}). Therefore,
the kime phase can label outcomes but cannot serve as an evolution parameter on the whole circle.

Section~\ref{sec:operator} presents the \emph{existence and uniqueness} results. While a normal operator $K$ realizes $\kappa$ exactly, covariance under the multiplicative group $\Cx$ of the kime plane determines $K$ up to unitary equivalence and multiplicity (Theorem~\ref{thm:mackey}), and the generators are fixed up to a gauge (Corollary~\ref{cor:gauge}). Its conjugate generators are a dilation operator $D$, canonically conjugate to $\log\abs K$, and an integer phase charge $N$. And its spectrum is purely absolutely continuous, so kime eigenstates are improper, like position eigenstates. Eigenvalues appear only in discrete and empirical realizations (Proposition~\ref{prop:empirical}).

Section~\ref{sec:measurement} covers \emph{identification}. While clock data never identify the phase law, a calibrated scalar detector identifies exactly the reflection-symmetrized increment law from two visits and the globally symmetrized bivariate law from three visits. Yet, this does not generalize to identifying trivariate law from four visits (Theorem~\ref{thm:ident}). A detector whose orientation is varied and recorded identifies the joint law of the phase at the visit times, including the sign of a drift, with no assumption on the phase law (Proposition~\ref{prop:oriented}). Gain and noise can be calibrated from the one-visit marginal (Proposition~\ref{prop:selfcal}).

Section~\ref{sec:dynamics} discusses kime \emph{dynamics}. For a rotation-covariant Markov phase, the transition operators are functions of the phase charge, $P_h=e^{-h\psi(N)}$, and $\psi$ is a kime-phase dispersion relation. We derive signatures for Gaussianity, the L\'evy bound, even and odd dependence of increments, and the Brownian law (Theorem~\ref{thm:signatures}).
We show that a contrast of two harmonics at two lags that is nonnegative for every wrapped L\'evy phase and vanishes exactly in the absence of jumps, for any drift (Proposition~\ref{prop:twolag}). Also, we explicate three kime geometries with their physical realizations, of which only the log-cylinder is covariant under $\Cx$ (Proposition~\ref{prop:geometry}).

Section~\ref{sec:inference} presents the foundations of statistical
\emph{inference}. 
Specifically, we offer
six tests as smooth functions of run-level means with jackknife bias correction and standard errors (Theorem~\ref{thm:validity}). The tests' size and power are certified by simulation (Table~\ref{tab:cert}).
Section~\ref{sec:quantum} covers \emph{quantum implementations}. Greenberger-Horne-Zeilinger (GHZ) coherence ladders measure the complex characteristic function $\chi_n$. A Leggett-Garg inequality holds in every commutative kime model with noninvasive readout and is violated by a free quantum rotor, which reaches $K_3=\sqrt2$ under sharp readout and $K_3=1.43$ under a meter readout that imparts a finite energy (Propositions~\ref{prop:lgclassical}--\ref{prop:meter}).
Specifically, we separate violations from measurement disturbances (Corollary~\ref{cor:disturbance}).
And finally, Section~\ref{sec:application} presents \emph{applications}, along with a complete pipeline for repeated longitudinal measurements, which is demonstrated on simulated studies (Table~\ref{tab:application}). All reported numerical results come from simulated experiments described  in the companion code, see Appendix~\ref{app:code}, not from analyzing observed experimental data.

The paper provides an operator framework and empirical tests without claiming that complex time is physical. Every commutative kime model is a classical stochastic phase model, so a successful prediction establishes compatibility with a phase law and a kime geometry under the tested conditions, not a complex-time ontology. The proposed tests can reject specific phase laws, specific kime geometries, and the classical character of a kime phase that is read noninvasively. 


\section{Preliminaries}\label{sec:prelim}

A \emph{sharp observable} with outcomes in a standard Borel space $\Omega$ is a projection-valued measure (PVM) $E$ on $\Omega$, acting on a separable Hilbert space $\HH$, where an outcome in a state $\rho$ lies in $B$ with probability $\tr(\rho E(B))$. Over the real base field, $\Omega\subseteq\R$, PVMs correspond to self-adjoint operators. While over the complex base field, $\Omega\subseteq\C$, PVMs correspond to normal operators $K=\int\kappa\dd E(\kappa)$, equivalently to pairs of strongly commuting self-adjoint operators $(\Re K,\Im K)$ \cite{ReedSimon}. Therefore, normal operators with nonreal spectra are observables in the same operational sense as self-adjoint ones \cite{LevyLeblond,Roberts}, with complex outcomes represented as pairs of real numbers. \emph{Unsharp observables} are positive operator-valued measures \cite{BGL1994,Holevo}. Hilbert spaces serve both for quantum states and for classical random variables, in which case $\HH=L^2(\Omega,\mathbb P)$ and observables act by multiplication. In practice, we specify the probability rule in each specific application.

The kime plane without its origin is the multiplicative \emph{group}
\begin{equation}
 \Cx=\C\setminus\{0\}\cong(0,\infty)\times\T,\qquad \kappa=re^{i\theta},
\end{equation}
which acts on itself by dilations of the clock and rotations of the phase. Its Haar measure, unique up to a positive factor, is normalized as $\mu(\dd\kappa)=(\dd r/r)(\dd\theta/2\pi)$, equivalently $\dd A(\kappa)/(2\pi\abs\kappa^2)$ with $A$ the area measure. With a reference time $r_0>0$ and $x=\log(r/r_0)$, the map $\kappa\mapsto(x,\theta)$ identifies $\Cx$ with the cylinder $\R\times\T$ and the group law with translations. The dual group is $\widehat{\Cx}\cong\R\times\Z$, with characters
\begin{equation}\label{eq:mellin}
 \chi_{k,n}(\kappa)=\Bigl(\frac{\abs\kappa}{r_0}\Bigr)^{ik}\Bigl(\frac{\kappa}{\abs\kappa}\Bigr)^{n}=e^{i(kx+n\theta)},\qquad k\in\R,\ n\in\Z,
\end{equation}
the kernels of the Mellin transform in the clock variable and of the Fourier series in the phase.

The \emph{kime phase} is a process $(\Theta_t)_{t>0}$ with values in $\T=\R/2\pi\Z$. Its \emph{increment characteristic function} is
\begin{equation}\label{eq:chi}
 \chi_n(t,t')=\E\,e^{in(\Theta_{t'}-\Theta_t)},\qquad n\in\Z,\ 0<t<t'.
\end{equation}
For time-homogeneous phases we write $\chi_n(h)$, $h=t'-t$. A \emph{wrapped L\'evy phase} has independent stationary increments and $\chi_n(h)=e^{-h\psi(n)}$, where, by the L\'evy--Khintchine formula on the circle \cite{Hunt,Applebaum,Coh},
\begin{equation}\label{eq:levykhintchine}
 \psi(n)=Dn^2-i\omega n+\int_{\T\setminus\{0\}}\bigl(1-e^{inx}+in\sin x\bigr)\,\Pi(\dd x),\qquad n\in\Z,
\end{equation}
with a \emph{diffusion coefficient} $D\ge0$, a \emph{drift} $\omega\in\R$, and a \emph{jump measure} $\Pi$ on the punctured circle such that $\int(1-\cos x)\,\Pi(\dd x)<\infty$. Hence, $\psi(0)=0$, $\psi(-n)=\overline{\psi(n)}$, and
\begin{equation}\label{eq:repsi}
 \Re\psi(n)=Dn^2+\int_{\T\setminus\{0\}}(1-\cos nx)\,\Pi(\dd x)\ \ge0 .
\end{equation}
Brownian rotation with diffusion coefficient $D$ and drift $\omega$ is the case $\Pi=0$, $\psi(n)=Dn^2-i\omega n$, which includes the deterministic rotation $D=0$. We say that the increments are \emph{symmetric} if every increment has the same law as its negative, so that $\chi_n$ is real. Throughout this work, we assume a \emph{stationary phase}, Assumption \ref{ass:stationary}.

\begin{assumption}[Stationary phase]\label{ass:stationary}
At the first visit $t_1$, the phase $\Theta_{t_1}$ is uniform on $\T$ and independent of all later increments $\Theta_{t'}-\Theta_t$, $t_1\le t<t'$.
\end{assumption}

Assumption~\ref{ass:stationary} holds whenever the phase starts uniform and independent of its driving noise, because adding an independent uniform angle makes any angle uniform and independent of everything it was added to. It holds for every model in this paper.

\section{Obstructions}\label{sec:obstructions}

In this section, we show that no self-adjoint operator has the kime values as spectral values, and no continuous functional calculus encodes them in a real spectrum (Proposition~\ref{prop:noencode}).
In addition, we'll show that a positive clock admits no translation-covariant projection-valued measure (Proposition~\ref{prop:pauli}), and the analytically continued evolution $e^{-i\kappa H}$ is bounded exactly on the closed lower half-plane (Proposition~\ref{prop:kimeevolution}). 

\begin{proposition}[Real spectra]\label{prop:polar}
Let $A$ be self-adjoint with canonical polar decomposition $A=V\abs A$. On $(\ker A)^\perp$, $V$ is a self-adjoint unitary with spectral values in $\{-1,1\}$, and $V$ is the identity there if $A\ge0$. Consequently, no self-adjoint operator has spectral values $te^{i\theta}$ with $\theta\notin\{0,\pi\}$.
\end{proposition}

\begin{proof}
With $\sgn(0)=0$ the functional calculus gives $V=\sgn(A)$ and $V^2=I-E_A(\{0\})$; positivity removes the negative spectral subspace. The spectrum of a self-adjoint operator is real.
\end{proof}

A self-adjoint operator can carry the phase in its eigenvectors or multiplicities, and a single real label can encode a pair through a Borel isomorphism of standard Borel spaces. The next result shows that any such encoding is topologically incompatible with the circle.

\begin{proposition}[No continuous real encoding]\label{prop:noencode}
Let $K$ be normal and suppose that $\sigma(K)$ contains a subset homeomorphic to a circle.
This holds if $\sigma(K)$ has nonempty interior or contains a circle $\{\abs\kappa=t\}$. Then, there are no self-adjoint $A$ and continuous functions $f:\sigma(K)\to\R$, $g:\sigma(A)\to\C$ with $A=f(K)$ and $K=g(A)$.
\end{proposition}

\begin{proof}
Suppose they exist. Then, $(g\circ f)(K)=g(f(K))=K$, so the continuous function $g\circ f-\mathrm{id}$ vanishes $E_K$-almost everywhere. Since $\supp E_K=\sigma(K)$ and a continuous function that is nonzero at a point of the support is nonzero on a set of positive spectral measure, $g\circ f=\mathrm{id}$ on $\sigma(K)$. Hence, $f$ is a continuous injection of $\sigma(K)$ into $\R$. Its restriction to a subset $S$ homeomorphic to a circle is impossible,
since $f(S)$ is a compact interval $[a,b]$ with $a<b$, and removing a point $p\in S$ with $f(p)\in(a,b)$ leaves the connected set $S\setminus\{p\}$, whose image $[a,b]\setminus\{f(p)\}$ is disconnected.
\end{proof}

Borel encodings exist (Corollary~\ref{cor:borel}), but by Proposition~\ref{prop:noencode} they are discontinuous on every circle in the spectrum, and their values do not order runs by elapsed time.

\begin{proposition}[Translations and dilations]\label{prop:pauli}
\begin{enumerate}[(a)]
\item If $H$ is self-adjoint and bounded below, there is no self-adjoint $S$ with $e^{ibS}He^{-ibS}=H+bI$ for all $b\in\R$ ($\hbar=1$).
\item There is no PVM $E$ on $(0,\infty)$ and family of unitaries $(V_b)_{b\ge0}$ with $V_bE(B)V_b^*=E(B+b)$ for all Borel $B\subseteq(0,\infty)$ and $b\ge0$.
\item The dilations $r\mapsto e^sr$, $s\in\R$, act transitively and freely on $(0,\infty)$, and $E_T(B)\mapsto E_T(e^sB)$ is implemented by the unitary group $e^{-isD}$ of Theorem~\ref{thm:mackey}.
\end{enumerate}
\end{proposition}

\begin{proof}
(a) Unitary equivalence would give $\sigma(H)=\sigma(H)+b$ for every $b$, contradicting a lower bound \cite{Pauli,Galapon}. (b) With $B=(0,\infty)$, covariance gives $E((b,\infty))=V_bV_b^*=I$, hence $E((0,b])=0$ for every $b>0$ and $E((0,\infty))=0$, a contradiction. (c) follows from Theorem~\ref{thm:mackey}(iv).
\end{proof}

Therefore, a positive clock is covariant at most under translations implemented by nonunitary isometries, as for the shift on $L^2(0,\infty)$, whereas the group that acts transitively on positive clock readings is the dilation group. A formal commutator on a dense domain need not integrate to a Weyl relation, which is why bounded self-adjoint operators canonically conjugate to some Hamiltonians exist \cite{Galapon}. Below, none of the operators  is conjugate to a Hamiltonian.

\begin{proposition}[Kime evolution is confined to a half-plane]\label{prop:kimeevolution}
Let $H$ be self-adjoint with $E_0=\inf\sigma(H)>-\infty$ and $\sup\sigma(H)=\infty$, and define $U(\kappa)=e^{-i\kappa H}$ for $\kappa\in\C$ by the functional calculus, on the domain of vectors $\varphi$ with $\int e^{2E\Im\kappa}\dd\langle\varphi,E_H(E)\varphi\rangle<\infty$.
\begin{enumerate}[(i)]
\item $U(\kappa)$ is bounded if and only if $\Im\kappa\le0$, and then $\norm{U(\kappa)}=e^{E_0\Im\kappa}$.
\item On the closed lower half-plane, $U(\kappa_1+\kappa_2)=U(\kappa_1)U(\kappa_2)$. Also, the mapping $\kappa\mapsto U(\kappa)$ is strongly continuous there and holomorphic in the open lower half-plane.
\item For $\kappa=te^{i\theta}$ with $t>0$, $U(\kappa)$ is bounded if and only if $\sin\theta\le0$. For $\sin\theta>0$ it is an unbounded closed operator whose domain contains every vector of bounded energy support.
\item For every vector $\varphi$ of bounded energy support and every $t>0$, $\frac1{2\pi}\int_0^{2\pi}U(te^{i\theta})\varphi\dd\theta=\varphi$.
\end{enumerate}
\end{proposition}

\begin{proof}
(i) By the spectral theorem, $\norm{U(\kappa)}=\sup_{E\in\sigma(H)}\abs{e^{-i\kappa E}}=\sup_{E\in\sigma(H)}e^{E\Im\kappa}$, which is finite if and only if $\Im\kappa\le0$ and then equals $e^{E_0\Im\kappa}$. (ii) The semigroup law holds for the scalar functions $e^{-i\kappa E}$, and strong continuity and holomorphy follow by dominated convergence in the spectral integral \cite{Kato}. (iii) restates (i). (iv) For each $E$, $z\mapsto e^{-itEz}$ is entire, so its mean over the unit circle equals its value $1$ at $z=0$. Note that Fubini's theorem applies because the energy support of $\varphi$ is bounded.
\end{proof}

\begin{corollary}[Imaginary kime and phase diffusion]\label{cor:wick}
For the free planar rotor $H=N^2/(2I)$ on $L^2(\T)$, with $N=-i\partial_\theta$ and $\hbar=1$, one has $U(-is)=e^{-sN^2/(2I)}$, which equals the transition operator $e^{-hDN^2}$ of driftless Brownian phase rotation with $Dh=s/(2I)$ (Section~\ref{sec:dynamics}). The classical diffusion semigroup is thus the evolution of a quantum rotor at kime phase $\theta=3\pi/2$. The identity is an analytic continuation, not a physical equivalence: one family preserves positivity of densities, the other preserves norms of wave functions. Section~\ref{sec:quantum} gives an observable that distinguishes them.
\end{corollary}

\section{The kime operator as a covariant normal observable}\label{sec:operator}

A unitary operator $U$ acts by multiplying spectral components by the phase factor $\kappa/\abs{\kappa}$ for $\kappa \neq 0$, leaving the radial magnitude unchanged. With respect to the spectral measure $\langle \varphi, E(\cdot)\varphi \rangle$ for $\varphi \in \HH$, one has $\langle \varphi, U\varphi \rangle = \int_{\Cx \setminus \{0\}} (\kappa/\abs{\kappa})\,\dd\langle \varphi, E(\kappa)\varphi \rangle + c_0\,\langle \varphi, E(\{0\})\varphi \rangle$, where $c_0$ is a chosen convention at $\kappa = 0$ (unimodular, such as $1$, if $U$ is unitary on all of $\HH$). Because $K$ is normal and $T = \abs{K}$ is positive self-adjoint, $U$ gives the unitary phase factor in the polar decomposition $K = UT = TU$ (on the common domain/support convention). Under covariance, $\kappa/\abs{\kappa}$ transforms by $e^{i\alpha}$ under a phase rotation $\theta \mapsto \theta + \alpha$ and is invariant under a positive clock dilation $t \mapsto \lambda t$ ($\lambda > 0$). On $L^2((0,\infty)\times S^1, \dd t\,\dd\theta)$ with $\kappa = t e^{i\theta}$, $T$ acts as multiplication by $t$ and $U$ as multiplication by $e^{i\theta}$, whose angular Fourier modes $e^{in\theta}$ ($n \in \mathbb{Z}$) correspond to an integer phase charge.

\begin{definition}[Kime observable]\label{def:kime}
A \emph{kime observable} is a PVM $E$ on the Borel sets of $\Cx$, acting on a separable Hilbert space $\HH$. Its \emph{kime operator} is the normal operator $K=\int\kappa\dd E(\kappa)$ with domain $\dom(K)=\{\varphi:\int\abs\kappa^2\dd\langle\varphi,E(\kappa)\varphi\rangle<\infty\}$, its \emph{clock} is $T=\abs K$, and its \emph{phase} is the unitary operator $U=\int(\kappa/\abs\kappa)\dd E(\kappa)$.
\end{definition}

\begin{proposition}[Normal-polar correspondence]\label{prop:normal}
Let $T\ge0$ be self-adjoint with $\ker T=\{0\}$, and let $U$ be a unitary that commutes with every spectral projection of $T$. Then, $K=UT$ with $\dom(K)=\dom(T)$ is a closed, densely defined, injective normal operator, and
\begin{equation}\begin{gathered}
 K=UT=TU,\qquad K^*=U^*T=TU^*\quad\text{on }\dom(K)=\dom(K^*)=\dom(T),\\
 K^*K=KK^*=T^2\quad\text{on }\dom(T^2),\qquad \abs K=T .
\end{gathered}\end{equation}
Conversely, every injective, closed, densely defined normal operator has this form, with $T$ and $U$ the clock and phase of its spectral measure.
\end{proposition}

\begin{proof}
A unitary that commutes with the spectral projections of $T$ commutes with every bounded Borel function of $T$.
Hence, $U\dom(T^k)=\dom(T^k)$ and $UT^k\varphi=T^kU\varphi$ for $\varphi\in\dom(T^k)$, $k=1,2$, and the same holds for $U^*$. This implies that $K=UT$ is closed with $K^*=TU^*=U^*T$ on $\dom(T)$, $\norm{K\varphi}=\norm{T\varphi}=\norm{K^*\varphi}$, and $K^*K=U^*TUT=T^2$ on $\{\varphi\in\dom(T):T\varphi\in\dom(T)\}=\dom(T^2)$, likewise for $KK^*$.
Thus, $K$ is normal and $\abs K=(K^*K)^{1/2}=T$. Conversely, apply the spectral theorem for normal operators to the functions $\abs z$ and $z/\abs z$ \cite{ReedSimon}; injectivity gives $E(\{0\})=0$, so the value of the second function at the origin is immaterial.
\end{proof}

For the joint PVM $P$ of $(T,U)$, the map $(r,z)\mapsto rz$ pushes $P$ forward to $E$, so that $E_T(B)=E(\{\kappa:\abs\kappa\in B\})$, and $K=A+iB_1$ with $A=\int r\Re z\dd P$ and $B_1=\int r\Im z\dd P$ strongly commuting. A joint measurement of both quadratures with arbitrary precision would read the phase at every positive radius, which is exactly what the experiments considered here exclude.

\begin{definition}[Covariance]\label{def:covariance}
A kime observable $E$ is \emph{covariant} if there is a strongly continuous unitary representation $W$ of $\Cx$ on $\HH$ with
\begin{equation}\label{eq:covariance}
 W(g)E(B)W(g)^*=E(gB)\qquad\text{for all }g\in\Cx\text{ and Borel }B\subseteq\Cx .
\end{equation}
\end{definition}

Covariance requires that rescaling all clock readings by $\abs g$ and rotating all phases by $\arg g$ is implemented by a unitary symmetry, in the same way that translation covariance characterizes position.

\begin{theorem}[Covariant kime observables]\label{thm:mackey}
Let $(W,E)$ be covariant. Write $W(s,\alpha)=W(e^{s+i\alpha})$ and $V(k,n)=\int\chi_{k,n}\dd E$ with $\chi_{k,n}$ as in \eqref{eq:mellin}, and $X=\log(T/r_0)$ for the logarithmic clock.
\begin{enumerate}[(i)]
\item \emph{Uniqueness.} There are a separable Hilbert space $\MM$ and a unitary $J:\HH\to L^2(\Cx,\mu)\otimes\MM$ with
\[
 JE(B)J^*=M_{1_B}\otimes I_{\MM},\qquad JW(g)J^*=\lambda(g)\otimes I_{\MM},\qquad (\lambda(g)f)(\kappa)=f(g^{-1}\kappa).
\]
The pair is irreducible if and only if $\dim\MM=1$.
\item \emph{Weyl form.} $V$ is a strongly continuous unitary representation of $\R\times\Z$, and
\begin{equation}\label{eq:weyl}
 W(s,\alpha)\,V(k,n)\,W(s,\alpha)^*=e^{-i(ks+n\alpha)}\,V(k,n).
\end{equation}
Conversely, every pair of strongly continuous unitary representations of $\Cx$ and $\R\times\Z$ satisfying \eqref{eq:weyl} arises from a covariant kime observable.
\item \emph{Spectrum.} $K$ is unitarily equivalent to $M_\kappa\otimes I_\MM$, and $W(g)KW(g)^*=g^{-1}K$ on $\dom(K)$ for every $g\in\Cx$. The spectrum of $K$ is $\C$, every spectral measure $\langle\varphi,E(\cdot)\varphi\rangle$ is absolutely continuous with respect to area measure, and $K$ has no eigenvalues. The clock $T$ has spectrum $[0,\infty)$ and the phase $U$ has spectrum $\T$; both are purely absolutely continuous with infinite multiplicity.
\item \emph{Generators.} In the realization of (i) with coordinates $(x,\theta)$, $W(s,\alpha)=\exp\{-i(sD+\alpha N)\}$ with the self-adjoint operators $D=-i\partial_x$ and $N=-i\partial_\theta$ (periodic boundary conditions), and $\sigma(N)=\Z$. On the dense invariant domain $C_c^\infty(\R\times\T)\otimes\MM$ (algebraic tensor product), which is a core for $X$, $D$, and $N$,
\begin{equation}\label{eq:ccr}
 [X,D]=iI,\qquad [N,U]=U,\qquad [D,U]=[N,T]=[D,N]=0,
\end{equation}
and $e^{-isD}Te^{isD}=e^{-s}T$, $e^{-i\alpha N}Ue^{i\alpha N}=e^{-i\alpha}U$ on $\dom(T)$ and on $\HH$, respectively.
\end{enumerate}
\end{theorem}

\begin{proof}
The group $\Cx$ is abelian, locally compact, and second countable, and acts on itself freely and transitively. Mackey's imprimitivity theorem for the trivial stabilizer \cite{Mackey1949PNAS,Varadarajan} gives the uniqueness (i). Every system of imprimitivity based on $\Cx$ is induced from a representation of the trivial subgroup, that is, a multiple of the regular system. For the Weyl form (ii), the SNAG theorem identifies PVMs on $\Cx$ with unitary representations of its dual group \cite{Folland}.
Inserting \eqref{eq:covariance} into $V(k,n)=\int\chi_{k,n}\dd E$ and substituting $\kappa=g\kappa'$ gives $W(g)V(k,n)W(g)^*=\overline{\chi_{k,n}(g)}V(k,n)$, which is \eqref{eq:weyl}. The converse is the Stone--von Neumann theorem for locally compact abelian groups \cite{Mackey1949Duke}. As for the spectrum (iii), $M_\kappa$ is multiplication by the identity function on $L^2(\Cx,\mu)$, with its maximal domain, whose spectral measures are absolutely continuous with respect to $\mu$ and hence to area measure. as points have measure zero. The clock is multiplication by $r$ on $L^2((0,\infty),\dd r/r)\otimes L^2(\T)\otimes\MM$, so each of its spectral subspaces carries the whole space $L^2(\T)\otimes\MM$,
and the phase is analogous. For the generators (iv), $(\lambda(e^{s+i\alpha})f)(x,\theta)=f(x-s,\theta-\alpha)$ is the translation group with the stated generators, and \eqref{eq:ccr} follows by differentiating $e^{-isD}Xe^{isD}=X-s$ and $e^{-i\alpha N}Ue^{i\alpha N}=e^{-i\alpha}U$ at the origin on the stated domain. The transformation law of $K$ in (iii) follows from \eqref{eq:covariance} by the substitution $\kappa=g\kappa'$ in $\int\kappa\dd E(g\kappa')$.
\end{proof}

Using this notation \footnote{\scriptsize $X$ is the \emph{logarithmic clock}, see Definition \ref{def:covariance}, i.e., $X = \log(T/r_0)$, where $T = \abs{K}$ is the    clock    (the positive self-adjoint radial/magnitude part of the normal kime operator $K = UT = TU$) and $r_0$ is a reference time/scale. In the coordinate representation $(x,\theta)$ with $x = \log(r/r_0)$, $X$ acts as multiplication by $x$.
$D$ is the \emph{dilation generator} introduced in Theorem~\ref{thm:mackey}(iv) as the self-adjoint generator of positive clock dilations $s \mapsto W(e^s)$, given explicitly in the $(x,\theta)$ realization by $D = -i\partial_x$. Together with $X$, $(X,D)$ forms a Schrödinger pair satisfying $[X,D] = iI$ on a common dense core.
$N$ is the \emph{phase / angular charge generator}, which was itroduced in Theorem~\ref{thm:mackey}(iv) as the self-adjoint generator of phase rotations $\alpha \mapsto W(e^{i\alpha})$, given by $N = -i\partial_\theta$ with periodic boundary conditions on $\mathbb{T}$ (and spectrum $\sigma(N) = \mathbb{Z}$). It generates the phase commutation relations $[N,U] = U$, $[N,\Re U] = i\Im U$, and $[N,\Im U] = -i\Re U$.
$\dom(X)$ is the \emph{domain of the self-adjoint operator operator} $X$  in the Hilbert space $\mathcal{H}$. That is, the set of vectors $\varphi \in \mathcal{H}$ such that $X\varphi \in \mathcal{H}$ (in the spectral/coordinate representation, square-integrability with weight $x^2$ against the spectral measure of $\varphi$).
Similarly, $\dom(D)$ \emph{domain of the self-adjoint operator} $D = -i\partial_x$ in $\mathcal{H}$, i.e.,
the set of vectors $\varphi \in \mathcal{H}$ for which the derivative $-i\partial_x \varphi$ exists in $\mathcal{H}$ and belongs to $\mathcal{H}$. 
For a unit vector $\varphi \in \mathcal{H}$ ($\norm{\varphi} = 1$) and an operator $A$ on the Hilbert space $\mathcal{H}$ with $\varphi \in \dom(A)$, the state \emph{expectation value} of $A$ in the state $\varphi$ is the sesquilinear expectation
$\langle A \rangle_\varphi = \langle \varphi, A\varphi \rangle=
\int_{\sigma(A)} \lambda \, \dd\langle \varphi, E_A(\lambda)\varphi \rangle$, and
$\Delta_\varphi(\cdot)$ is the \emph{standard deviation} $\sqrt{\langle A^2\rangle_\varphi - \langle A\rangle_\varphi^2}$.
Note that defining $\Delta_\varphi(N)$ via $\langle N^2 \rangle_\varphi - \langle N \rangle_\varphi^2$ strictly requires $\varphi \in \dom(N^2)$ rather than merely $\varphi \in \dom(N)$, unless $\Delta_\varphi(N)$ is defined via the quadratic form of $N$ or restricted to a core. Also, given a bounded unitary operator $\norm{U} = 1$ and $U^{-1} = U^*$
on $\mathcal{H}$, its \emph{Cartesian decomposition} (Toeplitz/Hermitian decomposition) uniquely expresses
$U = \Re U + i \Im U$,
where the real and imaginary parts are bounded self-adjoint operators on all of $\mathcal{H}$, i.e.,
$\Re U = \frac{1}{2}(U + U^*), \Im U = \frac{1}{2i}(U - U^*) = -\frac{i}{2}(U - U^*)$.}, Corollary \ref{cor:uncertainty} describes the core uncertainty relations.

\begin{corollary}[Uncertainty relations]\label{cor:uncertainty}
For every unit vector $\varphi\in\dom(X)\cap\dom(D)$, and for every unit vector $\varphi\in\dom(N)$, respectively,
\[
 \Delta_\varphi(X)\,\Delta_\varphi(D)\ge\tfrac12,\qquad
 \Delta_\varphi(N)\,\Delta_\varphi(\Re U)\ge\tfrac12\abs{\langle\Im U\rangle_\varphi},\qquad
 \Delta_\varphi(N)\,\Delta_\varphi(\Im U)\ge\tfrac12\abs{\langle\Re U\rangle_\varphi}.
\]
The first inequality does not depend on the reference time $r_0$.
\end{corollary}

\begin{proof}
$(X,D)$ is a Schr\"odinger pair, for which the Heisenberg inequality holds on $\dom(X)\cap\dom(D)$.
It holds on the core of Theorem~\ref{thm:mackey}(iv) by Robertson's argument and extends by continuity in the norm $\norm\varphi+\norm{X\varphi}+\norm{D\varphi}$ \cite[Ch.~12]{Hall}. The operators $\Re U$ and $\Im U$ are bounded and map $\dom(N)$ into itself, so Robertson's inequality applies on $\dom(N)$ with $[N,\Re U]=i\Im U$ and $[N,\Im U]=-i\Re U$ \cite{CarruthersNieto}. A change of $r_0$ shifts $X$ by a constant.
\end{proof}

\begin{corollary}[Interpretation of the generators]\label{cor:generators}
The pair $(X,D)$ is a Schr\"odinger pair in logarithmic time, and the kime operator is the position operator of the cylinder $\R\times\T$ composed with the exponential map, $K=r_0\exp(X+i\Arg U)$. On $L^2((0,\infty),\dd r)$ the dilation generator becomes the familiar $\frac12(rp+pr)$ with $p=-i\partial_r$. The charge $N$ labels the Fourier harmonics $e^{in\theta}$. Later, in Section~\ref{sec:dynamics}, the transition operators of every rotation-covariant Markov phase are functions of $N$. Dilation covariance of a clock is natural for scale-invariant dynamics. For a free particle, the dilation $x\mapsto\lambda x$ maps $H$ to $\lambda^{-2}H$, so arrival times at the origin rescale by $\lambda^2$ \cite{MugaLeavens}.
\end{corollary}

\begin{corollary}[Normalization and gauge]\label{cor:gauge}
Three conventions enter Theorem~\ref{thm:mackey}, and none affects its conclusions. (a) \emph{Units.} The reference time $r_0$ and the origin of the phase are arbitrary.
By Theorem~\ref{thm:mackey}(iii), $K$ and $cK$ are unitarily equivalent for every $c\in\Cx$, and a change of $r_0$ shifts $X$ by a constant. The Haar measure is fixed up to a positive factor, which rescales $J$. No natural constant appears, $D$ and $N$ are dimensionless, and $\sigma(N)=\Z$ because the phase has period $2\pi$. Also, a detector that responds to the harmonic $q\Theta$ reads charges in multiples of $q$ (Assumption~\ref{ass:detector}). (b) \emph{Gauge.} The theorem determines the pair $(W,E)$ up to unitary equivalence, not $W$ for a given $E$. If $b$ is a Borel function on $\Cx$ with values in the unitary operators on $\MM$, then $W_b(g)=b(K)W(g)b(K)^*$ is covariant with the same $E$ and satisfies \eqref{eq:weyl}, because $b(K)$ commutes with $E$ and with every $V(k,n)$.
Conversely, by (i), every representation covariant with $E$ arises in this way. For a smooth scalar function $b=e^{i\phi}$ on the cylinder the generators become $D-\partial_x\phi$ and $N-\partial_\theta\phi$; in particular a character $b=\chi_{k_0,n_0}$, for which $\phi=k_0x+n_0\theta$, gives $W_b(g)=\chi_{k_0,n_0}(g)W(g)$, that is, $D-k_0$ and $N-n_0$. The dilation generator and the phase charge are thus defined by the kime observable up to a gauge, as a momentum is defined up to $p\mapsto p-\partial_x\phi$; the relations \eqref{eq:weyl}--\eqref{eq:ccr} and Corollary~\ref{cor:uncertainty} are gauge invariant. (c) \emph{Orientation.} With \eqref{eq:covariance}, $W(g)$ moves the spectral measure forward by $g$ and therefore maps $K$ to $g^{-1}K$; the opposite convention exchanges $W(g)$ and $W(g^{-1})$.
\end{corollary}

\begin{proposition}[Discrete clocks and the empirical kime operator]\label{prop:empirical}
\begin{enumerate}[(a)]
\item Let $\HH_d=\bigoplus_{j=1}^J\mathcal F_j$ and $T_d=\bigoplus_jt_jI_{\mathcal F_j}$ with distinct $t_j>0$, and let $K_d=\bigoplus_jt_jU_j$ with unitaries $U_j$ on $\mathcal F_j$. Then $K_d$ is normal, $\abs{K_d}=T_d$, each clock eigenvalue $t_j$ has eigenspace $\mathcal F_j$, and the phase can vary throughout $\mathcal F_j$ without changing the clock outcome. For $\mathcal F_j=L^2(\T)$ and $U_j=M_z$, $\sigma(K_d)=\bigcup_jt_j\T$ and $K_d$ has no eigenvalues.
\item For $N$ runs with realized phases $\Theta_k(t)$, the operator $K^{(N)}_t=\operatorname{diag}(tZ_1(t),\dots,tZ_N(t))$ on $\C^N$ is normal with $\abs{K^{(N)}_t}=tI$. Its eigenvalues are exactly the realized kime values, in the uniform state $\varphi_0=N^{-1/2}(1,\dots,1)$ its spectral measure is the empirical kime distribution $N^{-1}\sum_k\delta_{tZ_k(t)}$, and
\begin{equation}\label{eq:moment}
 \bigl\langle\varphi_0,(K^{(N)}_t/t)^m(K^{(N)*}_s/s)^m\varphi_0\bigr\rangle=\frac1N\sum_{k=1}^Ne^{im(\Theta_k(t)-\Theta_k(s))}\longrightarrow\chi_m(s,t)
\end{equation}
almost surely as $N\to\infty$ for independent runs.
\end{enumerate}
\end{proposition}

\begin{proof}
(a) is immediate from Proposition~\ref{prop:normal} on each summand. For $U_j=M_z$ the spectrum of each summand is the circle $t_j\T$ and level sets have measure zero. (b) is a diagonal computation and the strong law of large numbers.
\end{proof}

Proposition~\ref{prop:empirical}(b) gives the kime operator of a finite ensemble a concrete meaning. Specifically, its eigenvalues are the latent kime values of the runs, and the clock eigenvalue $t$ is $N$-fold degenerate, the degeneracy being lifted by the phase. The eigenvalues are not measured, only their moduli are observable. The family $(K^{(N)}_t)_t$ is commutative, so the ensemble is classical. Note that covariance is broken by discreteness. 
And rotations act within each $\mathcal F_j$, and a discrete dilation subgroup survives only on two-sided geometric grids $t_j=t_0\lambda^{j}$, $j\in\Z$, where it acts as shifts of the index.

\begin{proposition}[Self-adjoint doubling]\label{prop:doubling}
On $\HH\oplus\HH$, the operator
\[
 \mathcal Q=\begin{pmatrix}0&K^*\\K&0\end{pmatrix},\qquad \mathcal Q^2=\begin{pmatrix}T^2&0\\0&T^2\end{pmatrix},\qquad \sgn\mathcal Q=\begin{pmatrix}0&U^*\\U&0\end{pmatrix}
\]
is self-adjoint on $\dom(T)\oplus\dom(T)$ and injective, with $\mathcal Q^2$ as displayed on $\dom(T^2)\oplus\dom(T^2)$ and $\abs{\mathcal Q}=T\oplus T$. For each clock eigenvector $Tf=tf$, the vectors $(f,\pm Uf)/\sqrt2$ are eigenvectors of $\mathcal Q$ with eigenvalues $\pm t$, and in the state $(f,g)/\sqrt2$ with unit vectors $f,g$ the mean sign is $\Re\langle g,Uf\rangle$.
\end{proposition}

\begin{proof}
The matrix $\bigl(\begin{smallmatrix}0&T\\T&0\end{smallmatrix}\bigr)$ is self-adjoint on $\dom(T)\oplus\dom(T)$, being unitarily equivalent to $T\oplus(-T)$ through the symmetric and antisymmetric subspaces; conjugating it by the unitary $\operatorname{diag}(I,U)$, which preserves this domain by Proposition~\ref{prop:normal}, gives $\mathcal Q$. Injectivity follows from $\ker T=\{0\}$. The mean sign is $\frac12(\langle f,U^*g\rangle+\langle g,Uf\rangle)=\Re\langle g,Uf\rangle$.
\end{proof}

The doubled operator retains the phase in its spectral subspaces and yields signed times $\pm t$. Its sign carries phase information only for coherent preparations across the two copies and requires a sign detector. Discarding the sign recovers the clock on both copies.

\begin{corollary}[Borel encodings]\label{cor:borel}
By Kuratowski's theorem \cite{kuratowski2014topology,hansell1974borel}, there is a Borel bijection $\phi:\Cx\to\R$ with Borel inverse, and $A=\phi(K)$ is self-adjoint and generates the same von Neumann algebra as $K$. By Proposition~\ref{prop:noencode}, $\phi$ is discontinuous on every circle in $\sigma(K)$, and $A$ is not a time observable in any operational sense.
\end{corollary}

\section{Measurement and identification}\label{sec:measurement}

\begin{proposition}[Clock data can't identify the phase law]\label{prop:nonident}
For an exogenous schedule of visits, every law of the phase trajectory produces the same distribution of clock readings. For a randomly timed event with radial law $\nu$, the same holds for every conditional phase kernel $q_r$ in the joint law $\nu(\dd r)q_r(\dd\theta)$.
\end{proposition}

\begin{proof}
On a design grid, the clock readings are constants. For a random event, integrating over the circle gives $q_r(\T)=1$ for $\nu$-almost every $r$.
\end{proof}

If the selection of events depends on the phase, an explicit hazard or sampling model is needed. The next result describes generalized kime detectors whose clock is sharp.

\begin{proposition}[Sharp clock margin]\label{prop:sharp}
Let $F$ be a POVM on $(0,\infty)\times\T$ whose clock margin is a PVM, $F(B\times\T)=P_B$. Then, $F(B\times C)=P_BF_\theta(C)=F_\theta(C)P_B$ for all Borel $B$ and $C$, where $F_\theta(C)=F((0,\infty)\times C)$.
\end{proposition}

\begin{proof}
From $0\le F(B\times C)\le P_B$ it follows that $F(B\times C)=P_BF(B\times C)P_B$, and likewise $F(B^c\times C)P_B=0$. Adding the two pieces of $F_\theta(C)$ yields the claim \cite{Heinosaari}.
\end{proof}

Therefore, every joint kime detector with a sharp clock is a product of the clock with a phase POVM that commutes with it. A general POVM admits a projective dilation on a larger space, which need not be a normal spectral measure on the original space. An unsharp clock margin can have a deterministic first-moment operator and a nondeterministic outcome law. For instance, $F_r(\{t_1\})=F_r(\{t_2\})=I/2$ has first moment $\frac12(t_1+t_2)I$.

\begin{assumption}[Calibrated scalar detector]\label{ass:detector}
At each visit $t_j$ the response is $Y_j=\mu+a\cos\Theta_{t_j}+\epsilon_j$ with $a>0$, where the errors $\epsilon_j$ are independent and identically distributed, independent of the phase, and centered with known moments up to the order used. The response depends on the fundamental harmonic of the phase.
This harmonic label is fixed by calibration with imposed rotations, since a response to $q\Theta$ would rescale every inferred rate by $q^2$ \cite{Coh}.
\end{assumption}

Write $X_j=(Y_j-\mu)/a=\cos\Theta_{t_j}+\eta_j$ with noise moments $\nu_k=\E\eta^k$, $\nu_1=0$, and $v=\nu_2=\sigma^2/a^2$.

\begin{lemma}[Debiased Chebyshev harmonics]\label{lem:harmonics}
Define polynomials $p_0=1$ and $p_k(x)=x^k-\sum_{j<k}\binom kj\nu_{k-j}\,p_j(x)$, and let $H_m=\sum_k\tau_{m,k}p_k$, where $T_m(c)=\sum_k\tau_{m,k}c^k$ is the Chebyshev polynomial, $T_m(\cos\theta)=\cos m\theta$. Then,
\begin{equation}
 \E[p_k(X)\mid\Theta]=\cos^k\Theta,\qquad \E[H_m(X)\mid\Theta]=\cos(m\Theta).
\end{equation}
In particular, $H_1(x)=x$ and $H_2(x)=2(x^2-v)-1$ for every noise law with variance $v$. For Gaussian noise, $p_k(x)=v^{k/2}\mathrm{He}_k(x/\sqrt v)$ with the probabilists' Hermite polynomials.
\end{lemma}

\begin{proof}
Conditionally on $\Theta$, $\E X^k=\sum_j\binom kj\cos^j\Theta\,\nu_{k-j}$, and induction on $k$ gives the first identity; the second follows by linearity. The Gaussian case is the Appell property $\E\,\mathrm{He}_k(y+Z)=y^k$ for $Z\sim N(0,1)$. Explicit formulas up to $m=4$ are given in supplementary Appendix~\ref{app:harmonics}.
\end{proof}

\begin{corollary}[Two- and three-visit moments]\label{cor:moments}
Under Assumptions~\ref{ass:stationary} and~\ref{ass:detector}, for visits $t<t'<t''$ with increments $\delta_1=\Theta_{t'}-\Theta_t$ and $\delta_2=\Theta_{t''}-\Theta_{t'}$,
\begin{align}
 C_m(t,t')&:=2\,\E[H_m(X_t)H_m(X_{t'})]=\Re\chi_m(t,t'),\qquad 2\,\E[H_m(X_t)H_n(X_{t'})]=0\ (m\ne n),\label{eq:Cm}\\
 G(t,t',t'')&:=4\,\E[H_1(X_t)H_2(X_{t'})H_1(X_{t''})]=\E\cos(\delta_1-\delta_2),\qquad C_1(t,t'')=\E\cos(\delta_1+\delta_2).\label{eq:G}
\end{align}
Consequently, $\E[\cos\delta_1\cos\delta_2]=\frac12[C_1(t,t'')+G]$ and $\E[\sin\delta_1\sin\delta_2]=\frac12[G-C_1(t,t'')]$ are estimable.
\end{corollary}

\begin{proof}
Errors at distinct visits are independent, so the expectations reduce to products of cosines of the phase. Expanding products of cosines into cosines of signed sums, every term whose coefficients of the phase do not sum to zero has mean zero under Assumption~\ref{ass:stationary}. The surviving terms are $\frac12\cos(m\delta)$ in \eqref{eq:Cm} and $\frac14\cos(\Theta_t-2\Theta_{t'}+\Theta_{t''})=\frac14\cos(\delta_2-\delta_1)$ in \eqref{eq:G}.
\end{proof}

For a random vector $\delta$ write $\mathcal L^{s}(\delta)=\frac12[\mathcal L(\delta)+\mathcal L(-\delta)]$ for its law symmetrized under the global reflection $\delta\mapsto-\delta$.

\begin{theorem}[Identification by a scalar detector]\label{thm:ident}
Let Assumptions~\ref{ass:stationary} and~\ref{ass:detector} hold, and let the error law be known with a characteristic function that vanishes nowhere. Let $\delta_j=\Theta_{t_{j+1}}-\Theta_{t_j}$.
\begin{enumerate}[(a)]
\item \emph{Two visits.} The law of $(Y_1,Y_2)$ determines, and is determined by, $\{\Re\chi_n(t_1,t_2):n\ge1\}$, equivalently $\mathcal L^s(\delta_1)$.
\item \emph{Three visits.} The law of $(Y_1,Y_2,Y_3)$ determines, and is determined by, $\mathcal L^s(\delta_1,\delta_2)$.
\item \emph{Four visits.} The law of $(Y_1,\dots,Y_4)$ does not in general determine $\mathcal L^s(\delta_1,\delta_2,\delta_3)$. For $0<\abs\varepsilon\le\frac14$, the increment laws
\[
 \mathrm A:\ \text{i.i.d.\ uniform},\qquad \mathrm B:\ \text{density }(2\pi)^{-3}\bigl(1+4\varepsilon\sin\delta_1\sin\delta_3\bigr)
\]
are invariant under global reflection and distinct, since $\E_{\mathrm B}[\sin\delta_1\sin\delta_3]=\varepsilon$, yet they induce the same law of $(Y_1,\dots,Y_4)$.
\item In every case, the sign of a drift and $\Im\chi_n$ are not identified.
\end{enumerate}
\end{theorem}

\begin{proof}[Proof sketch]
Deconvolution with the known error law identifies the law of $(\cos\Theta_{t_j})_j$ on $[-1,1]^J$, which is determined by the mixed moments $\E\prod_j\cos(k_j\Theta_{t_j})$, $k\in\N_0^J$. Expanding, each moment equals $2^{-J}$ times the sum of $\E e^{i\sum_j\epsilon_jk_j\Theta_{t_j}}$ over sign vectors $\epsilon$ with $\sum_j\epsilon_jk_j=0$, which are values of the characteristic function of the increments. For $J=2$, the only such terms are $\Re\chi_n$.
While for $J=3$, every neutral coefficient vector with nonzero entries arises from exactly one pair $\pm\epsilon$, so each value $\Re\E e^{i(k_1\delta_1+k_2\delta_2)}$ is identified, and these are the Fourier coefficients of $\mathcal L^s(\delta_1,\delta_2)$. For $J=4$ the moment $\E\prod_{j\le4}\cos\Theta_{t_j}$ contains three distinct terms, two of which are $\Re\E e^{i(\delta_1\pm\delta_3)}$. Note that phase law $\mathrm B$ changes them by $\mp\varepsilon$ and no other Fourier coefficient. The details are included in Appendix~\ref{app:proofs}.
\end{proof}

Theorem~\ref{thm:ident} sets the reach of scalar data with a fixed detector. More directly, two- and three-visit statistics suffice for tests of the increment law and of dependence between adjacent increments, whereas dependence between nonadjacent increments, the sign of a drift, and $\Im\chi_n$ require recorded detector orientations (see paragraph below) 
or quantum probes (see Section~\ref{sec:quantum}). The four-visit indeterminacy was verified exactly for all moments with $k_j\le4$ and by Monte Carlo, see Appendix~\ref{app:code}.

The reflection ambiguity of Theorem~\ref{thm:ident} belongs to the detector, not to the phase. A fixed scalar detector responds to $\cos\Theta$ and is blind to the sign of $\sin\Theta$. Many phase-sensitive detectors have a reference direction that the experimenter controls, such as the axis of an analyzer, the phase of a local oscillator in homodyne or lock-in detection \cite{LvovskyRaymer}, or the direction of a probing field.

\begin{assumption}[Oriented detector]\label{ass:oriented}
The detector has a reference angle $\alpha$ that can be set and recorded at each visit without perturbing the phase trajectory, and the response is $Y_j=\mu+a\cos(\Theta_{t_j}-\alpha_j)+\epsilon_j$, with $\mu$, $a$, and the errors as in Assumption~\ref{ass:detector}. The orientations $\alpha_1,\dots,\alpha_J$ are independent of each other, of the trajectory, and of the errors, and each is uniform either on $\T$ or on $L$ equally spaced settings $\{2\pi k/L:0\le k<L\}$.
\end{assumption}

\begin{proposition}[Identification with recorded orientations]\label{prop:oriented}
Let Assumption~\ref{ass:oriented} hold with noise moments known up to order $m\ge1$, and suppose that the orientations are uniform on $\T$, or uniform on $L$ settings with $L\nmid2n$ for $1\le n\le m$ (for instance, any odd $L>m$). Write $X_j=(Y_j-\mu)/a$, and set $Z_{j,0}=1$ and $Z_{j,n}=2e^{in\alpha_j}H_{\abs n}(X_j)$ for $0<\abs n\le m$. Then, for every law of the phase trajectory and every $n\in\Z^J$ with $\abs{n_j}\le m$,
\begin{equation}\label{eq:oriented}
 \E\prod_{j=1}^JZ_{j,n_j}=\E\exp\Bigl(i\sum_{j=1}^Jn_j\Theta_{t_j}\Bigr).
\end{equation}
In particular, $\chi_1(t,t')=4\,\E[X_tX_{t'}e^{i(\alpha_{t'}-\alpha_t)}]$, so that $\Re\chi_1$, $\Im\chi_1$, and the sign of a drift are identified from two visits. If the assumptions hold to all orders, the joint law of $(\Theta_{t_1},\dots,\Theta_{t_J})$ on $\T^J$ is identified, without the need of Assumption~\ref{ass:stationary}.
\end{proposition}

\begin{proof}
Conditionally on the trajectory and the orientations the errors are independent, and Lemma~\ref{lem:harmonics} applied to $X_j=\cos(\Theta_{t_j}-\alpha_j)+\eta_j$ gives, for $n\ne0$,
\[
 \E[Z_{j,n}\mid\Theta,\alpha]=2e^{in\alpha_j}\cos\bigl(n(\Theta_{t_j}-\alpha_j)\bigr)=e^{in\Theta_{t_j}}+e^{2in\alpha_j}e^{-in\Theta_{t_j}}.
\]
Multiply over $j$ and average over the orientations, which are independent of each other and of the trajectory. Every term that contains a factor $e^{2in_j\alpha_j}$ with $n_j\ne0$ vanishes, because $\E e^{2in\alpha}=0$ for a uniform angle and, for $L$ equally spaced settings, whenever $L\nmid2n$. The remaining term is \eqref{eq:oriented}. The case $n=(-1,1)$ is the formula for $\chi_1$, and Fourier coefficients determine a probability measure on $\T^J$.
\end{proof}

Therefore, three orientations at $120^\circ$ identify all moments with harmonics up to $m=2$, and a quadrature pair $\{0,\pi/2\}$ identifies those with first harmonics only. Even fixed orientations can remove an indeterminacy.
For the laws $\mathrm A$ and $\mathrm B$ of Theorem~\ref{thm:ident}(c), the orientations $(\pi/2,0,\pi/2,0)$ give $\E\prod_jX_j=\E[\sin\Theta_{t_1}\cos\Theta_{t_2}\sin\Theta_{t_3}\cos\Theta_{t_4}]$, which is $0$ under $\mathrm A$ and $4\varepsilon(-\frac14)^2=\varepsilon/4$ under $\mathrm B$, because $\E[\sin x\cos y\sin(y-x)]=-\frac14$ for independent uniform angles $x,y$.

Randomizing the orientation has a price in precision. For one pair of visits, the estimator $4X_tX_{t'}\cos(\alpha_{t'}-\alpha_t)$ of $\Re\chi_1$ has variance $2+\frac12C_2+8v+8v^2-C_1^2$, against $1+\frac12C_2+4v+4v^2-C_1^2$ for the fixed-orientation estimator $2X_tX_{t'}$ under Assumption~\ref{ass:stationary}, and the ratio is $2.27$ for Brownian rotation with $Dh=\frac12$ and $v=0.09$. In return, the design delivers $\Im\chi_n$ and removes two assumptions -- the uniform initial phase, and the symmetry of the increments on which two of the tests in Section~\ref{sec:inference} rely on, which leads a testable hypothesis, $\Im\chi_1=0$, see
Section~\ref{sec:inference}. Identity \eqref{eq:oriented}, the separation of $\mathrm A$ from $\mathrm B$, and the variance ratio were confirmed by simulation with dependent, skewed increments and a nonuniform initial phase (Appendix~\ref{app:code}).


\begin{proposition}[Self-calibration from the one-visit marginal]\label{prop:selfcal}
Under Assumption~\ref{ass:stationary} with Gaussian errors, let $c_2=\Var Y_j$ and $c_4=\E(Y_j-\mu)^4$. Then $\mu=\E Y_j$, $3c_2^2-c_4=\frac38a^4>0$, and
\begin{equation}\label{eq:selfcal}
 \frac{a^2}{2}=\sqrt{\tfrac23\bigl(3c_2^2-c_4\bigr)},\qquad \sigma^2=c_2-\frac{a^2}2 .
\end{equation}
\end{proposition}

\begin{proof}
With $\E\cos^2\Theta=\frac12$, $\E\cos^4\Theta=\frac38$, and $A=a^2/2$: $c_2=A+\sigma^2$ and $c_4=\frac32A^2+6A\sigma^2+3\sigma^4=3c_2^2-\frac32A^2$.
\end{proof}

\begin{proposition}[Sensitivity to calibration error]\label{prop:sensitivity}
Suppose the gain is misestimated by the factor $g=a/\hat a$, with $\mu$ and $\sigma^2$ correct. Then the estimated harmonic correlations satisfy $\hat C_1=g^2C_1$ and $\hat C_2=g^4C_2+2(g^2-1)^2$. If the Gaussian law $C_2=C_1^4$ holds, the contrast $R_G=C_2-C_1^4$ of Section~\ref{sec:inference} is estimated as $g^4(1-g^4)C_1^4+2(g^2-1)^2$, which is $-4(g-1)C_1^4$ to first order in $g-1$. If the increments are independent, the even and odd contrasts $M$ and $O$ of Theorem~\ref{thm:signatures} are estimated as $\frac12g^2(g^2-1)C_1(2h)$ and, for symmetric increments, $\frac32g^2(g^2-1)C_1(2h)$. Assuming a driftless Brownian rotation, the two-lag contrast $J_h$ of Proposition~\ref{prop:twolag} is estimated as $2(g^4C_2+\varkappa)^2-g^4C_2^2-\varkappa-g^8(2g^2-1)^4C_2^2$ with $C_2=C_2(h)$ and $\varkappa=2(g^2-1)^2$, which is $-0.005$ when the gain is overestimated by $5\%$ ($g=1/1.05$) at $Dh=\frac12$. A misestimated noise variance $\hat v=v-\Delta$ instead changes $\hat C_2$ by $8\Delta^2$, a second-order effect.
\end{proposition}

\begin{proof}
With gain error, $\E[H_1\mid\Theta]=g\cos\Theta$ and $\E[H_2\mid\Theta]=g^2\cos2\Theta+g^2-1$, which can then be inserted into \eqref{eq:Cm}--\eqref{eq:G} and used with $\E\cos2\Theta=0$. For $J_h$, the estimates of $C_1$ and $C_2$ at both lags are $g^2C_1$ and $g^4C_2+\varkappa$.
Again, assuming a driftless Brownian rotation $C_n(2h)=C_n(h)^2$ and $C_1(h)^4=C_2(h)$, so that $q_1$ is estimated as $g^2(2g^2-1)C_1(h)^2$ and $q_2$ as $2(g^4C_2+\varkappa)^2-g^4C_2^2-\varkappa$. A variance error adds the constant $2\Delta$ to $\E[H_2\mid\Theta]$.
\end{proof}

Gain errors bias all phase contrasts at first order, so calibration must be part of the uncertainty budget. Self-calibration (Proposition~\ref{prop:selfcal}) removes the bias at the price of additional sampling variability, which the jackknife of Section~\ref{sec:inference} propagates automatically.

\section{Phase dynamics: dispersion relations and kime geometry}\label{sec:dynamics}

Phase dynamics involve transition operators as functions of the phase charge.

\begin{proposition}[Kime-phase dispersion relation]\label{prop:dispersion}
Let $(P_h)_{h\ge0}$ be a strongly continuous semigroup of Markov operators on $L^2(\T)$ whose kernels commute with rotations. Then, there is a function $\psi:\Z\to\C$ with $\psi(0)=0$, $\psi(-n)=\overline{\psi(n)}$, and $\Re\psi\ge0$, negative definite on $\Z$, such that
\begin{equation}\label{eq:dispersion}
 P_h=e^{-h\psi(N)},\qquad P_he_n=e^{-h\psi(n)}e_n,\qquad e_n(\theta)=e^{in\theta},
\end{equation}
and $\chi_n(h)=e^{-h\psi(n)}$ for the corresponding phase. Conversely, every such $\psi$ is the exponent of a wrapped L\'evy phase.
\end{proposition}

\begin{proof}
A rotation-covariant Markov kernel is a convolution with a probability measure $\mu_h$, so $P_he_n=\widehat\mu_h(n)e_n$ with $\widehat\mu_h(n)=\int e^{inx}\mu_h(\dd x)=\chi_n(h)$. The semigroup law makes $h\mapsto\widehat\mu_h(n)$ multiplicative and strong continuity makes it continuous, hence exponential. Positive definiteness of $\widehat\mu_h$ for every $h>0$ is equivalent to negative definiteness of $\psi$ (Schoenberg's theorem \cite{BergCR}).
The converse is the L\'evy--Khintchine representation \eqref{eq:levykhintchine} on the circle group \cite{Hunt,Applebaum,Coh}.
\end{proof}

Thus, the transition operator of the kime phase is a function of the charge $N$ of Theorem~\ref{thm:mackey}, in the way that a free Hamiltonian is a function of momentum. Brownian rotation has the quadratic dispersion relation $\psi(N)=DN^2-i\omega N$, generated by $D\partial_\theta^2+\omega\partial_\theta$.
Also, jumps flatten $\psi$ and the harmonic profile $n\mapsto\Re\psi(n)$ determines $D$ and the symmetrized jump measure \cite{Coh}.


We use the following 10 reference models, all with a uniform initial phase, where $\chi_n(h)$ denotes the increment characteristic function at lag $h$,
see Table~\ref{tab:models}.

\begin{enumerate}[(M1),leftmargin=3.4em]
\item \emph{Brownian rotation}, $\dd\Theta=\omega\dd t+\sqrt{2D}\dd W$, with $\chi_n(h)=e^{-Dn^2h+in\omega h}$. A freely rotating overdamped marker with torque $\tau_0$, drag $\zeta$, and thermal torque noise realizes it with $\omega=\tau_0/\zeta$ and $D=k_BT_{\rm bath}/\zeta$.
\item \emph{Uniform resets} at rate $\lambda$, with or without a drift $\omega$: in each interval with at least one reset the phase is redrawn uniformly; $\chi_n(h)=e^{-\lambda h+in\omega h}$ for $n\ne0$.
\item \emph{Wrapped Cauchy}: a symmetric $1$-stable L\'evy phase with scale $c$; $\chi_n(h)=e^{-c\abs nh}$.
\item \emph{Skewed jumps}: Brownian rotation with drift plus Poisson jumps of fixed size $j_0$ at rate $\lambda_J$, a L\'evy phase whose jump measure is not symmetric; $\psi(n)=Dn^2-i\omega n+\lambda_J(1-e^{inj_0})$.
\item \emph{Heterogeneous diffusion}: each run has its own $D\sim\mathrm{Exp}(\text{mean }\bar D)$, a scale mixture of Brownian laws; $\chi_n(h)=(1+n^2h\bar D)^{-1}$.
\item \emph{Ornstein--Uhlenbeck (OU) frequency noise}: $\dd\Theta=\Omega\dd t$ with stationary OU angular velocity of correlation time $\tau_c$ and long-lag diffusion coefficient $D$ (inertial rotational diffusion) \cite{UhlenbeckOrnstein}; $\chi_n(h)=\exp\{-n^2D[h-\tau_c(1-e^{-h/\tau_c})]\}$.
\item \emph{Telegraph frequency noise}: $\dd\Theta=\xi\dd t$, with $\xi=\pm u$ switching at rate $w$; the phase of a coherence coupled to one two-level fluctuator \cite{Coh}. With $\varpi_n=\sqrt{w^2-n^2u^2}$,
\begin{equation}\label{eq:telegraph}
 \chi_n(h)=e^{-wh}\Bigl[\cosh(\varpi_nh)+\frac{w}{\varpi_n}\sinh(\varpi_nh)\Bigr].
\end{equation}
\item[(M8--10)] \emph{Kime geometries}: Gaussian independent symmetric increments with local rate $D(s)=D\,(s/s_{\rm ref})^{-\beta}$ for $\beta=0,1,2$ (Section~\ref{sec:dynamics}), with $\chi_n(t,t')=(t'/t)^{-n^2Ds_{\rm ref}}$ for the log-cylinder (M9), and $\exp\{-n^2Ds_{\rm ref}^2(1/t-1/t')\}$ for the polar plane (M10). The cylinder model (M8), $\beta=0$, coincides with driftless (M1).
\end{enumerate}
Models (M1)--(M4) are wrapped L\'evy phases,
while (M5)--(M7) are not, through heterogeneity across runs or memory within runs. And models (M9)--(M10) have independent but nonstationary increments.

\begin{table}[t]
\centering\small
\caption{Reference models and population signatures at lag $h=1$\,s. Parameters: $D=0.5\,\mathrm s^{-1}$; $\omega=0.5$\,rad\,s$^{-1}$ for (M1) with drift; $\lambda=c=0.5\,\mathrm s^{-1}$; $\omega=\pi/4$\,rad\,s$^{-1}$ for (M2) with drift, so that $\omega h=\pi/4$; $D=0.1\,\mathrm s^{-1}$, $\omega=0.5$\,rad\,s$^{-1}$, $\lambda_J=0.4\,\mathrm s^{-1}$, $j_0=\pi/2$ for (M4); $\bar D=0.5\,\mathrm s^{-1}$; $\tau_c=1$\,s; $u/w=0.45$ with $w=4.674\,\mathrm s^{-1}$; $s_{\rm ref}=3.75$\,s, with the geometric models evaluated at base time $t=3.25$\,s. $C_n=\Re\chi_n$; $\Upsilon=\log\abs{\chi_2}/\log\abs{\chi_1}$; $M$ and $O$ are the even and odd dependence contrasts of adjacent increments, $R_G=C_2-C_1^4$, and $B$ is the Brownian contrast (Theorem~\ref{thm:signatures}); $J$ is the two-lag contrast $J_h$ (Proposition~\ref{prop:twolag}).}
\label{tab:models}
\setlength{\tabcolsep}{5pt}
\begin{tabular}{@{}lcccccccc@{}}
\toprule
Model & $C_1$ & $C_2$ & $\Upsilon$ & $M$ & $O$ & $R_G$ & $B$ & $J$\\
\midrule
(M1) Brownian & 0.607 & 0.135 & 4 & 0 & 0 & 0 & 0 & 0\\
(M1) Brownian with drift & 0.532 & 0.073 & 4 & 0 & 0.085 & $-$0.007 & 0 & 0\\
(M2) Uniform resets & 0.607 & 0.607 & 1 & 0 & 0 & 0.471 & 0.471 & 0.350\\
(M2) Resets with drift & 0.429 & 0 & 1 & 0 & 0.184 & $-$0.034 & 0 & 0.350\\
(M3) Wrapped Cauchy & 0.607 & 0.368 & 2 & 0 & 0 & 0.233 & 0.233 & 0.117\\
(M4) Skewed jumps & 0.377 & 0.163 & 2.4 & 0 & 0.226 & 0.143 & 0.193 & 0.072\\
(M5) Heterogeneous $D$ & 0.667 & 0.333 & 2.71 & 0.056 & 0 & 0.136 & 0.139 & $-$0.001\\
(M6) OU frequency & 0.832 & 0.479 & 4 & 0.014 & 0.139 & 0 & 0.016 & $-$0.091\\
(M7) Telegraph & 0.643 & 0.117 & 4.85 & 0 & 0.023 & $-$0.054 & $-$0.053 & $-$0.017\\
(M9) Log-cylinder, $\beta=1$ & 0.605 & 0.134 & 4 & 0 & 0 & 0 & 0.002 & $-$0.003\\
(M10) Polar plane, $\beta=2$ & 0.601 & 0.131 & 4 & 0 & 0 & 0 & 0.006 & $-$0.009\\
\bottomrule
\end{tabular}
\end{table}

The results in Table~\ref{tab:models} agree with Monte Carlo simulation of $4\times10^5$ noiseless paths per model to within sampling error.

\begin{theorem}[Signatures of phase laws]\label{thm:signatures}
Let Assumption~\ref{ass:stationary} hold, and let $\delta_1,\delta_2$ be the increments over adjacent intervals $[t,t+h]$ and $[t+h,t+2h]$. Define the even and odd dependence contrasts
\begin{equation}\label{eq:MO}
 M=\E[\cos\delta_1\cos\delta_2]-\Re\chi(\delta_1)\Re\chi(\delta_2),\qquad O=\E[\sin\delta_1\sin\delta_2],
\end{equation}
where $\chi(\delta)=\E e^{i\delta}$, and the semigroup defect $S=C_1(t,t+2h)-C_1(t,t+h)C_1(t+h,t+2h)$.
\begin{enumerate}[(a)]
\item \emph{Gaussian increments.} If the unwrapped increment over an interval is Gaussian with mean $m$ and variance $V>0$, as for every jointly Gaussian phase process, with any memory and any spectrum, then $\chi_n=e^{inm-n^2V/2}$, so that $\abs{\chi_2}=\abs{\chi_1}^4$ and $\Upsilon=4$, and
\begin{equation}\label{eq:RGdrift}
 R_G:=C_2-C_1^4=-e^{-2V}\sin^4m\ \le0,
\end{equation}
which vanishes if and only if $m\in\pi\Z$, as in the case of symmetric increments.
\item \emph{L\'evy bound.} For every wrapped L\'evy phase,
\begin{equation}\label{eq:levybound}
 4\Re\psi(1)-\Re\psi(2)=2\int_{\T\setminus\{0\}}(1-\cos x)^2\,\Pi(\dd x)\ \ge0 .
\end{equation}
Hence, if $\Re\psi(1)>0$, the ratio $\Upsilon=\Re\psi(2)/\Re\psi(1)\in[0,4]$ does not depend on the lag, and $\Upsilon=4$ if and only if $\Pi=0$, that is, if and only if the phase is Brownian rotation with drift. The bound concerns the moduli $\abs{\chi_n}$; for symmetric increments $C_n=\abs{\chi_n}$ and $C_2\ge C_1^4$.
\item \emph{Independence.} If $\delta_1$ and $\delta_2$ are independent, then $M=0$ for any drift and any jump law, and $O=\Im\chi(\delta_1)\Im\chi(\delta_2)$, which vanishes if one of the increments is symmetric. In general $S=M-O$.
\item \emph{Heterogeneity.} For a nondegenerate mixture over runs of symmetric Brownian laws with rate $D$, $C_2-C_1^4>0$ and $M=\Var_D(e^{-Dh})>0$, while $O=0$.
\item \emph{Gaussian memory.} For jointly Gaussian symmetric increments with variances $V_1,V_2$ and covariance $c_{12}$, $M=e^{-(V_1+V_2)/2}(\cosh c_{12}-1)\ge0$ and $O=e^{-(V_1+V_2)/2}\sinh c_{12}$.
\item \emph{Brownian rotation with drift} (time-homogeneous). With $c=C_1(h)$, $b=C_1(2h)$, and $q=2c^2-b$,
\begin{equation}\label{eq:brownian}
 q=e^{-2Dh},\qquad B:=C_2(h)-q\,b=0 .
\end{equation}
The condition $B=0$ is necessary for the Brownian law but not sufficient (Proposition~\ref{prop:twolag}).
\end{enumerate}
\end{theorem}

\begin{proof}
(a) The Gaussian characteristic function gives $C_1=e^{-V/2}\cos m$ and $C_2=e^{-2V}\cos2m$, and $\cos2m-\cos^4m=-(1-\cos^2m)^2$. (b) By \eqref{eq:repsi}, the diffusion terms cancel in $4\Re\psi(1)-\Re\psi(2)$, and $4(1-\cos x)-(1-\cos2x)=2(1-\cos x)^2$, which is strictly positive on the punctured circle.
The ratio of $\log\abs{\chi_n(h)}=-h\Re\psi(n)$ does not depend on $h$. (c) For independent increments, $\E\cos\delta_1\cos\delta_2$ and $\E\sin\delta_1\sin\delta_2$ factorize, and $\Im\chi(\delta)=\E\sin\delta$. The identity $\cos(\delta_1+\delta_2)=\cos\delta_1\cos\delta_2-\sin\delta_1\sin\delta_2$ gives $S=M-O$. (d) Conditionally on $D$ the increments are independent and symmetric.
Jensen's inequality gives $\E e^{-4Dh}>(\E e^{-Dh})^4$, and $M=\E e^{-2Dh}-(\E e^{-Dh})^2=\Var_D(e^{-Dh})>0$.
For intervals of unequal length, $M$ is the covariance of two decreasing functions of $D$, which is positive by Chebyshev's association inequality. (e) follows from $\E\cos(\delta_1\pm\delta_2)=e^{-(V_1+V_2\pm2c_{12})/2}$. (f) Here $c=e^{-Dh}\cos\omega h$, $b=e^{-2Dh}\cos2\omega h$, and $C_2(h)=e^{-4Dh}\cos2\omega h$, so $2c^2-b=e^{-2Dh}$ and $C_2(h)=q\,b$.
\end{proof}

\begin{figure}[!htb]
\centering
\begin{tikzpicture}
\begin{axis}[
 width=0.64\linewidth, height=6.4cm,
 xlabel={lag $h$ (s)}, ylabel={$\Upsilon(h)=\log\abs{\chi_2(h)}/\log\abs{\chi_1(h)}$},
 xmin=0, xmax=4.1, ymin=0.5, ymax=5.6,
 ytick={1,2,3,4,5},
 legend style={at={(1.02,0.5)},anchor=west,font=\footnotesize,draw=none},
 tick label style={font=\footnotesize}, label style={font=\small},
 every axis plot/.append style={line width=1pt}]
\addplot[draw=none,fill=black!8,forget plot] coordinates {(0,4) (4.1,4) (4.1,5.6) (0,5.6)} -- cycle;
\node[font=\scriptsize,anchor=north east] at (axis cs:4.05,5.55) {excluded for L\'evy phases};
\addplot[black,solid] coordinates {(0.10,4.000) (0.20,4.000) (0.30,4.000) (0.40,4.000) (0.50,4.000) (0.60,4.000) (0.70,4.000) (0.80,4.000) (0.90,4.000) (1.00,4.000) (1.10,4.000) (1.20,4.000) (1.30,4.000) (1.40,4.000) (1.50,4.000) (1.60,4.000) (1.70,4.000) (1.80,4.000) (1.90,4.000) (2.00,4.000) (2.10,4.000) (2.20,4.000) (2.30,4.000) (2.40,4.000) (2.50,4.000) (2.60,4.000) (2.70,4.000) (2.80,4.000) (2.90,4.000) (3.00,4.000) (3.10,4.000) (3.20,4.000) (3.30,4.000) (3.40,4.000) (3.50,4.000) (3.60,4.000) (3.70,4.000) (3.80,4.000) (3.90,4.000) (4.00,4.000)};
\addlegendentry{Brownian (M1)}
\addplot[blue!70!black,dashed] coordinates {(0.10,4.000) (0.20,4.000) (0.30,4.000) (0.40,4.000) (0.50,4.000) (0.60,4.000) (0.70,4.000) (0.80,4.000) (0.90,4.000) (1.00,4.000) (1.10,4.000) (1.20,4.000) (1.30,4.000) (1.40,4.000) (1.50,4.000) (1.60,4.000) (1.70,4.000) (1.80,4.000) (1.90,4.000) (2.00,4.000) (2.10,4.000) (2.20,4.000) (2.30,4.000) (2.40,4.000) (2.50,4.000) (2.60,4.000) (2.70,4.000) (2.80,4.000) (2.90,4.000) (3.00,4.000) (3.10,4.000) (3.20,4.000) (3.30,4.000) (3.40,4.000) (3.50,4.000) (3.60,4.000) (3.70,4.000) (3.80,4.000) (3.90,4.000) (4.00,4.000)};
\addlegendentry{OU frequency (M6)}
\addplot[red!75!black,solid] coordinates {(0.10,4.060) (0.20,4.176) (0.30,4.302) (0.40,4.420) (0.50,4.525) (0.60,4.615) (0.70,4.691) (0.80,4.755) (0.90,4.808) (1.00,4.853) (1.10,4.892) (1.20,4.924) (1.30,4.952) (1.40,4.976) (1.50,4.997) (1.60,5.015) (1.70,5.031) (1.80,5.045) (1.90,5.058) (2.00,5.069) (2.10,5.080) (2.20,5.089) (2.30,5.097) (2.40,5.105) (2.50,5.112) (2.60,5.119) (2.70,5.125) (2.80,5.130) (2.90,5.135) (3.00,5.140) (3.10,5.145) (3.20,5.149) (3.30,5.153) (3.40,5.156) (3.50,5.160) (3.60,5.163) (3.70,5.166) (3.80,5.169) (3.90,5.172) (4.00,5.174)};
\addlegendentry{telegraph (M7)}
\addplot[orange!85!black,dashdotted] coordinates {(0.10,3.737) (0.20,3.530) (0.30,3.363) (0.40,3.224) (0.50,3.106) (0.60,3.005) (0.70,2.917) (0.80,2.840) (0.90,2.771) (1.00,2.710) (1.10,2.654) (1.20,2.604) (1.30,2.558) (1.40,2.516) (1.50,2.477) (1.60,2.442) (1.70,2.408) (1.80,2.378) (1.90,2.349) (2.00,2.322) (2.10,2.297) (2.20,2.273) (2.30,2.251) (2.40,2.229) (2.50,2.210) (2.60,2.191) (2.70,2.173) (2.80,2.155) (2.90,2.139) (3.00,2.124) (3.10,2.109) (3.20,2.095) (3.30,2.081) (3.40,2.068) (3.50,2.056) (3.60,2.044) (3.70,2.032) (3.80,2.021) (3.90,2.010) (4.00,2.000)};
\addlegendentry{heterogeneous $D$ (M5)}
\addplot[green!45!black,densely dotted] coordinates {(0.10,2.000) (0.20,2.000) (0.30,2.000) (0.40,2.000) (0.50,2.000) (0.60,2.000) (0.70,2.000) (0.80,2.000) (0.90,2.000) (1.00,2.000) (1.10,2.000) (1.20,2.000) (1.30,2.000) (1.40,2.000) (1.50,2.000) (1.60,2.000) (1.70,2.000) (1.80,2.000) (1.90,2.000) (2.00,2.000) (2.10,2.000) (2.20,2.000) (2.30,2.000) (2.40,2.000) (2.50,2.000) (2.60,2.000) (2.70,2.000) (2.80,2.000) (2.90,2.000) (3.00,2.000) (3.10,2.000) (3.20,2.000) (3.30,2.000) (3.40,2.000) (3.50,2.000) (3.60,2.000) (3.70,2.000) (3.80,2.000) (3.90,2.000) (4.00,2.000)};
\addlegendentry{wrapped Cauchy (M3)}
\addplot[violet,loosely dashed] coordinates {(0.10,1.000) (0.20,1.000) (0.30,1.000) (0.40,1.000) (0.50,1.000) (0.60,1.000) (0.70,1.000) (0.80,1.000) (0.90,1.000) (1.00,1.000) (1.10,1.000) (1.20,1.000) (1.30,1.000) (1.40,1.000) (1.50,1.000) (1.60,1.000) (1.70,1.000) (1.80,1.000) (1.90,1.000) (2.00,1.000) (2.10,1.000) (2.20,1.000) (2.30,1.000) (2.40,1.000) (2.50,1.000) (2.60,1.000) (2.70,1.000) (2.80,1.000) (2.90,1.000) (3.00,1.000) (3.10,1.000) (3.20,1.000) (3.30,1.000) (3.40,1.000) (3.50,1.000) (3.60,1.000) (3.70,1.000) (3.80,1.000) (3.90,1.000) (4.00,1.000)};
\addlegendentry{uniform resets (M2)}
\end{axis}
\end{tikzpicture}
\caption{Coherence-order ratio $\Upsilon(h)$ for six reference models (Table~\ref{tab:models}). Gaussian phases give $\Upsilon=4$ at every lag, with or without memory (Brownian and OU curves coincide). L\'evy phases satisfy $\Upsilon\le4$ at every lag (shaded region excluded), with a value that does not depend on the lag: $2$ (Cauchy) and $1$ (resets). Heterogeneity across runs lowers $\Upsilon$ with the lag, and weakly coupled telegraph noise exceeds $4$, which no L\'evy phase can do.}
\label{fig:upsilon}
\end{figure}
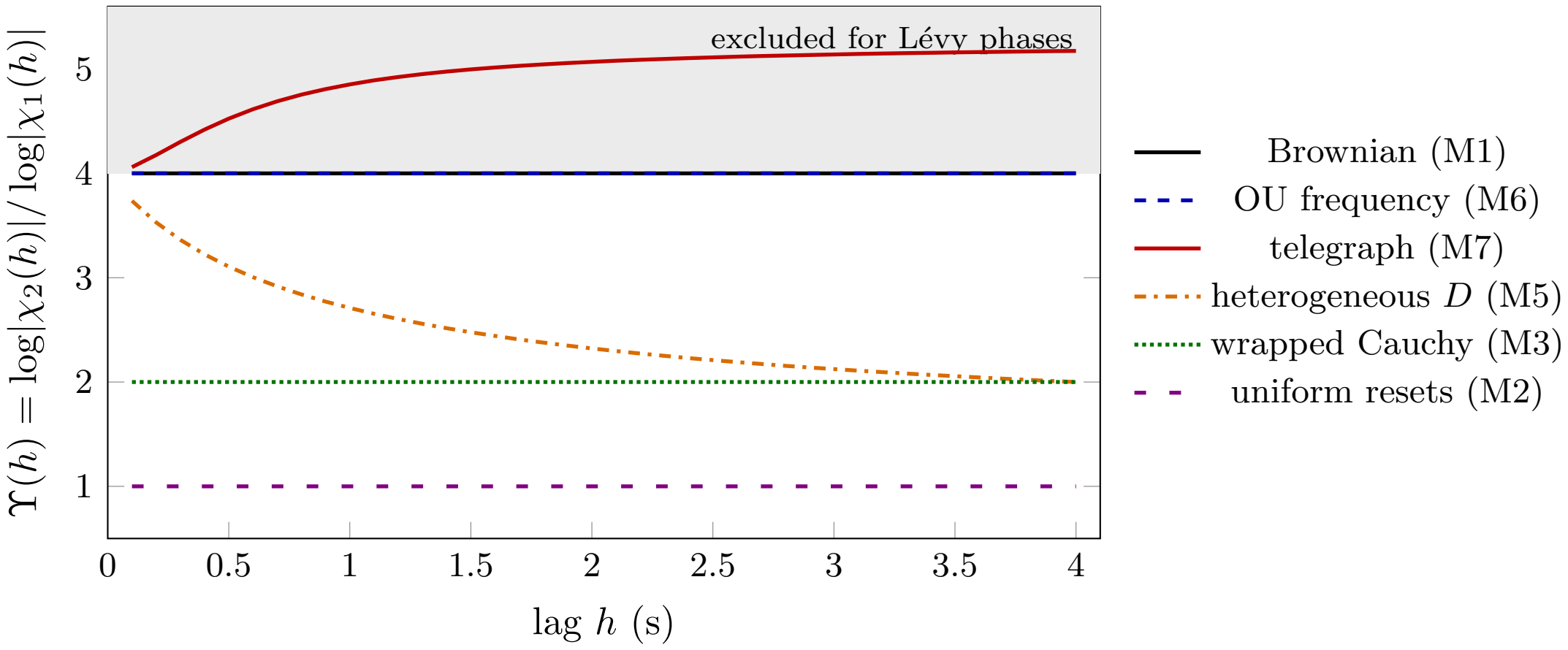

Note that $\Upsilon$ involves two harmonics only. Within the L\'evy class $\Upsilon=4$ characterizes Brownian rotation by (b), but outside it $\Upsilon=4$ does not imply Gaussian increments, and $\Upsilon$ may depend on the lag (Figure~\ref{fig:upsilon}). Also, a scalar detector delivers the real parts $C_n$, not the moduli.
With a drift, or a skewed jump law, $C_2\ge C_1^4$ can fail for a L\'evy phase and $R_G<0$ for a Gaussian one, by \eqref{eq:RGdrift}. Lastly, the contrast $B$ removes the drift from the Brownian law, but its vanishing does not characterize that law. The next Proposition \ref{prop:twolag} recovers the moduli from real parts at two lags and gives a contrast that does.

\begin{proposition}[Two harmonics at two lags]\label{prop:twolag}
Let the phase be a wrapped L\'evy phase with exponent \eqref{eq:levykhintchine}. For $n\ge1$ and $h>0$ put
\begin{equation}\label{eq:qJ}
 q_n(h)=2C_n(h)^2-C_n(2h),\qquad J_h=q_2(h)-q_1(h)^4 .
\end{equation}
\begin{enumerate}[(i)]
\item $q_n(h)=\abs{\chi_n(h)}^2=e^{-2h\Re\psi(n)}$, for every drift and every jump measure.
\item $J_h=q_1(h)^4\bigl[\exp\bigl\{4h\int_{\T\setminus\{0\}}(1-\cos x)^2\,\Pi(\dd x)\bigr\}-1\bigr]\ge0$, with equality if and only if $\Pi=0$, that is, if and only if the phase is Brownian rotation with arbitrary drift, including the deterministic rotation $D=0$.
\item If $q_1(h)<1$, then $\Upsilon=\log q_2(h)/\log q_1(h)$.
\item With $\varphi_n=-\Im\psi(n)$, the Brownian contrast of Theorem~\ref{thm:signatures}(f) is
\[
 B=e^{-h\Re\psi(2)}\cos(h\varphi_2)-e^{-4h\Re\psi(1)}\cos(2h\varphi_1),
\]
which can vanish for phases with jumps. For uniform resets at rate $\lambda$ with a drift such that $\cos2\omega h=0$, one has $C_1(2h)=C_2(h)=0$ and $B=0$, whereas $J_h=e^{-2\lambda h}-e^{-8\lambda h}>0$.
\end{enumerate}
\end{proposition}

\begin{proof}
(i) Independent stationary increments give $\chi_n(2h)=\chi_n(h)^2$, and $2(\Re z)^2-\Re(z^2)=\abs z^2$ for every complex $z$. (ii) By (i), $q_2=e^{-2h\Re\psi(2)}$ and $q_1^4=e^{-8h\Re\psi(1)}$, so $J_h=q_1^4[e^{2h(4\Re\psi(1)-\Re\psi(2))}-1]$, and \eqref{eq:levybound} applies. Its integrand is strictly positive on the punctured circle. (iii) restates (i). (iv) Since $C_n(h)=e^{-h\Re\psi(n)}\cos(h\varphi_n)$ and $q_1=e^{-2h\Re\psi(1)}$, the formula for $B$ follows.
For resets with drift, $\psi(n)=\lambda-in\omega$ for $n\ne0$, so $\varphi_n=n\omega$ and both cosines equal $\cos2\omega h$.
\end{proof}

The contrast $J_h$ uses four estimable quantities, $C_1$ and $C_2$ at the lags $h$ and $2h$ from the same visits, and no division. It accommodates any drift and any skewness of the jumps. Its interpretation presupposes the L\'evy model. Without independent stationary increments, $q_n$ need not equal $\abs{\chi_n}^2$, and $J_h$ can have either sign, as for OU frequency noise, where $J_h=-0.091$ (Table~\ref{tab:models}). Because $J_h\ge0$ for every wrapped L\'evy phase, a negative value is itself evidence against the L\'evy class. Statement (iv) guards against a natural but false inference. As model (M2) with $\omega h=\pi/4$ shows, the vanishing of $B$ is not a signature of Brownian rotation.

The contrasts $M$ and $O$ split the dependence of adjacent increments into an even part $M$, which is drift-robust and detects heterogeneity and amplitude memory, and an odd part $O$, which detects persistence of the sign of the increments, such as frequency memory, but requires symmetric increments, because a drift also produces $O=e^{-2Dh}\sin^2\omega h>0$. For symmetric telegraph noise, $M=0$ exactly. And conditionally on the frequency at the boundary, the two increments are independent, and their even moments do not depend on its sign. Then, memory appears only through $O$, see Table~\ref{tab:models}.

The kime representation treats $t$ as a radial coordinate, measured from a reference event such as stimulus onset, a preparation pulse, or a quench. Whether the statistics of the phase depend on the time elapsed since that event, and how, is an empirical question, which we pose for phases with independent Gaussian increments and a local diffusion rate $D(s)$. For power-law rates this is the class of scaled Brownian motions \cite{LimMuniandy,Jeon}. Proposition \ref{prop:geometry} explicates three kime geometries, differentiated by a symmetry or by a mechanism.

\begin{proposition}[Three kime geometries]\label{prop:geometry}
Let the phase have independent symmetric Gaussian increments with a locally integrable rate $D(s)$ on $(0,\infty)$, so that $\chi_n(t,t')=\exp\{-n^2\int_t^{t'}D(s)\dd s\}$.
\begin{enumerate}[(i)]
\item \emph{Cylinder} (invariance under time translations): the law of the increment over $[t,t+h]$ does not depend on $t$, for every $h$, if and only if $D$ is constant.
\item \emph{Log-cylinder} (invariance under dilations): the law of the increment over $[t,t']$ is invariant under all dilations $(t,t')\mapsto(\lambda t,\lambda t')$ if and only if $D(s)=\widetilde D/s$. Then, $\chi_n(t,t')=(t'/t)^{-n^2\widetilde D}$ depends only on $t'/t$, and the phase is a Brownian rotation in the logarithmic time $x=\log(t/r_0)$, the group parameter of $\Cx$.
\item \emph{Polar plane} (isotropic diffusion in the Euclidean kime plane): if the kime point diffuses along the circle of radius $r(t)=\mathsf vt$ with arclength diffusivity $D_a$, the angular rate is $D(s)=D_p/s^2$ with $D_p=D_a/\mathsf v^2$, and $\chi_n(t,t')=\exp\{-n^2D_p(1/t-1/t')\}$. The same law governs the angular part of a planar Brownian motion conditionally on the radial path $r(t)=\mathsf vt$, by the skew-product representation \cite{RevuzYor}.
\item \emph{Long times and the initial phase.} For $D(s)=D_{\rm ref}(s/s_{\rm ref})^{-\beta}$, the coherence $\chi_n(t,t')$ tends to $0$ as $t'\to\infty$ if $\beta\le1$, and to the positive limit $\exp\{-n^2D_{\rm ref}s_{\rm ref}^{\beta}t^{1-\beta}/(\beta-1)\}$ if $\beta>1$. If $\beta\ge1$, then $\int_0^tD=\infty$ for every $t>0$, and the phase is uniform at every positive time whatever its law near the reference event, so that Assumption~\ref{ass:stationary} holds automatically; if $\beta<1$ it is an assumption about the preparation.
\end{enumerate}
\end{proposition}

\begin{proof}
(i) is immediate. (ii) Invariance requires $\int_{\lambda t}^{\lambda t'}D=\int_t^{t'}D$ for all $\lambda,t,t'$, hence $\lambda D(\lambda s)=D(s)$ for almost every $s$ and every $\lambda$, that is, $D(s)=\widetilde D/s$; then $\int_t^{t'}D=\widetilde D\,[x(t')-x(t)]$. (iii) An arclength displacement $\dd\ell=\sqrt{2D_a}\dd W$ on a circle of radius $r$ is an angular displacement $\dd\Theta=\sqrt{2D_a}\,r^{-1}\dd W$.
In the skew-product representation, the angular part of a planar Brownian motion is a Brownian rotation run by the clock $\int r(s)^{-2}\dd s$ and independent of the radial part. (iv) The limits follow from $\int_t^\infty s^{-\beta}\dd s$. For $0<s<t$, independence of the increments gives $\E e^{in\Theta_t}=\E e^{in\Theta_s}\,\chi_n(s,t)$, which tends to $0$ as $s\to0$ for $n\ne0$ when $\int_0^tD=\infty$; so $\Theta_t$ is uniform, and it is independent of the later increments.
\end{proof}

The family $D(s)=D_{\rm ref}(s/s_{\rm ref})^{-\beta}$ interpolates between these cases ($\beta=0,1,2$), and the three geometries make distinct predictions,
e.g., a coherence that decays exponentially in the lag, or as a power of the ratio $t'/t$, or to a nonzero plateau, reflecting a phase that freezes. They also differ in what they require of the environment. A time-dependent rate cannot arise in a stationary thermal environment \cite{Jeon}. For the overdamped marker of (M1), $D(s)=k_BT_{\rm bath}(s)/\zeta(s)$, so $\beta\ne0$ means a bath that cools, or a drag that grows, as a power of the time since the reference event. The cylinder is rotational diffusion in a stationary bath. The log-cylinder is ultraslow scaled Brownian motion, whose variance grows logarithmically.
It describes self-diffusion in a freely cooling granular gas with a constant coefficient of restitution, where at long times the granular temperature follows Haff's law $T\propto t^{-2}$ and the diffusivity decays as $1/t$ \cite{BodrovaNJP,BodrovaPCCP}, and its signature, two-time correlations that depend only on $t'/t$, is the \emph{simple aging} familiar from glassy dynamics \cite{Bouchaud}. The polar plane is transverse diffusion on a front that expands at constant speed.

Only the log-cylinder is covariant under the kime similitude group of Theorem~\ref{thm:mackey}, and its log-phase $\log\kappa=\log t+i\Theta$ performs a L\'evy process on the cylinder in logarithmic time. A rejection of time homogeneity followed by a selection of $\beta=1$ or $\beta=2$ would establish aging of the phase relative to a physical time origin. It would not by itself establish a kime geometry, because classical phase noise in a bath with the corresponding temperature history has the same rate function. A kime-specific claim needs a prediction that such a bath does not make: the same exponent $\beta$ for every probe that shares the reference event, whatever its coupling to the environment, and no dependence of $\beta$ on an independently measured temperature or drag history.

\section{Inference and certification}\label{sec:inference}

Consider $N$ independent runs observed at $t_j=t_1+(j-1)\Delta$, $j=1,\dots,J$, and a design lag $h=\ell\Delta$. For each run $k$ and base visit $j$ form the debiased products $2H_1H_1$ and $2H_2H_2$ at the lags $h$ and $2h$, $4H_1H_2H_1$ at $(t_j,t_j+h,t_j+2h)$, and $2H_1H_1$ at adjacent visits. Their across-run means estimate $C_1$ and $C_2$ over $[t_j,t_j+h]$ and $[t_j,t_j+2h]$, the three-visit moment $G_j$, and $C_1(t_j,t_{j+1})$ by Corollary~\ref{cor:moments}. With self-calibration, the debiased products are polynomials in the responses whose coefficients depend on $(\mu,a,\sigma^2)$, so every statistic below is a smooth function of run-level means of monomials in the responses, together with the pooled one-visit moments of Proposition~\ref{prop:selfcal}.

\begin{theorem}[Asymptotic validity]\label{thm:validity}
Let $s_1,\dots,s_N\in\R^p$ be independent and identically distributed run summaries with $\E\norm{s_k}^2<\infty$, mean $m$, and covariance $\Sigma$, and let $\widehat\Psi=f(\bar s)$ with $f$ continuously differentiable near $m$ and $\nabla f(m)^\top\Sigma\nabla f(m)>0$. Then, $\sqrt N(\widehat\Psi-f(m))$ converges in law to $N(0,\nabla f^\top\Sigma\nabla f)$, the leave-one-run-out jackknife variance estimator is consistent, and the test that rejects $f(m)=0$ when $\abs{\widehat\Psi}>1.96\,\widehat{\mathrm{se}}_{\rm jack}$ has asymptotic level $0.05$. If $f$ is twice continuously differentiable near $m$, the same holds with $\widehat\Psi$ replaced by the bias-corrected estimator $\widetilde\Psi=N\widehat\Psi-(N-1)\overline\Psi_{(\cdot)}$, where $\overline\Psi_{(\cdot)}$ is the mean of the $N$ leave-one-run-out estimates, and $\widetilde\Psi-\widehat\Psi=O_p(N^{-1})$.
\end{theorem}

\begin{proof}
The multivariate central limit theorem and the delta method give the limit law \cite{vanderVaart}.
The consistency of the jackknife variance estimator for smooth functions of means is a classical result \cite{ShaoTu}. For twice continuously differentiable $f$, a second-order expansion of the leave-one-out estimates around $\bar s$ shows that the jackknife bias estimate $(N-1)(\overline\Psi_{(\cdot)}-\widehat\Psi)$ equals $\frac1{2N}\tr(\nabla^2f(m)\Sigma)+o(N^{-1})$ almost surely \cite{ShaoTu}, so the correction does not change the limit law. Slutsky's lemma \cite{vanderVaart} completes the argument.
\end{proof}

Whole runs are the resampling unit, so overlap and dependence within runs are allowed. Under Gaussian errors all moments are finite. Self-calibration requires $3c_2^2>c_4$, which holds with a margin of $\frac38a^4$. The statistics below contain powers of estimated correlations, whose bias of order $N^{-1}$ is not negligible against the standard error at moderate $N$.
For instance, $\E\widehat C_1^{\,4}-C_1^4\approx6C_1^2\Var\widehat C_1$. All test statistics are therefore jackknife bias-corrected. In the reference design of Section~\ref{sec:inference}, the correction moved the mean of the estimate of $R_G$ under Brownian rotation from $-0.013$ to $-0.001$, against a standard deviation of $0.060$.

Next we explicate six direct statistical tests. For each base visit $t_j$, write
\begin{equation}\label{eq:notation}
\begin{gathered}
 c_j=C_1(t_j,t_j{+}h),\qquad c_j'=C_1(t_j{+}h,t_j{+}2h),\qquad b_j=C_1(t_j,t_j{+}2h),\\
 d_j=C_2(t_j,t_j{+}h),\qquad G_j=G(t_j,t_j{+}h,t_j{+}2h),
\end{gathered}
\end{equation}
all estimated by across-run means, and let $\bar C_n(h)$ and $\bar C_n(2h)$, $n=1,2$, be the averages over base visits of the estimates of $C_n(t_j,t_j+h)$ and $C_n(t_j,t_j+2h)$. Table~\ref{tab:tests} lists the statistics, all of which vanish under their null hypotheses. For $\mathsf T_M$, $\mathsf T_O$, and $\mathsf T_G$ the products are formed visit by visit before averaging, so that time-inhomogeneous laws are handled correctly. The homogeneity statistic is the least-squares slope
\begin{equation}\label{eq:Lambda}
 \Lambda=\sum_{j=1}^{J-1}w_j\,C_1(t_j,t_{j+1}),\quad w_j=\frac{x_j-\bar x}{\sum_i(x_i-\bar x)^2},\quad x_j=\log\sqrt{t_jt_{j+1}}\,.
\end{equation}
The sixth statistic estimates the two-lag contrast of Proposition~\ref{prop:twolag} from the pooled correlations,
\begin{equation}\label{eq:Jhat}
 \widehat J=\widehat q_2-\widehat q_1^{\,4},\qquad \widehat q_n=2\,\bar C_n(h)^2-\bar C_n(2h),
\end{equation}
pooling being legitimate because its null hypothesis includes time homogeneity. The tests are two-sided. Within the L\'evy class $J_h\ge0$, so a one-sided version of $\mathsf T_J$ is also valid there; we keep the two-sided form because a negative $J_h$ indicates memory.

When homogeneity is rejected, the geometry is estimated by least squares on the correlation scale,
\begin{equation}\label{eq:geomfit}
 \widehat\theta(\beta)=\operatorname*{arg\,min}_{\theta\ge0}\ \sum_{j=1}^{J-1}\Bigl[\widehat C_1(t_j,t_{j+1})-\exp\Bigl\{-\theta\int_{t_j}^{t_{j+1}}(s/s_{\rm ref})^{-\beta}\,\dd s\Bigr\}\Bigr]^2,
\end{equation}
profiled over $\beta$,
and selection among $\beta\in\{0,1,2\}$ compares the three one-parameter fits. The criterion is defined for every data set. A regression of $\log\widehat C_1$ on the integrated rate, to which \eqref{eq:geomfit} is equivalent to first order, is undefined whenever an estimated correlation is nonpositive; this occurred in $10.6\%$ of the polar-plane studies below, where the smallest adjacent correlation is $0.096$.

\begin{table}[t]
\centering\small
\caption{The six tests, in the notation of Eqs.~\eqref{eq:notation} and \eqref{eq:Jhat}. Bar notations represent averages over base visits $t_j$. Each statistic is zero under its null hypothesis and is jackknife bias-corrected. Alternatives are listed with the sign of the population statistic.}
\label{tab:tests}
\renewcommand{\arraystretch}{1.2}
\begin{tabular}{@{}L{0.7cm}L{3.9cm}L{3.0cm}L{2.5cm}L{3.9cm}@{}}
\toprule
Test & Statistic & Null hypothesis & Extra assumption & Detects\\
\midrule
$\mathsf{T}_{H}$ & $\Lambda$, Eq.~\eqref{eq:Lambda} & time homogeneity & none (drift allowed) & kime geometries $\beta\ne0$ ($+$); aging\\
$\mathsf{T}_{M}$ & $\overline{\tfrac12(b_j+G_j)-c_jc_j'}$ & independent increments (even part) & none (drift allowed) & heterogeneity ($+$); amplitude memory ($+$)\\
$\mathsf{T}_{O}$ & $\overline{\tfrac12(G_j-b_j)}$ & independent increments (odd part) & symmetric increments & frequency memory ($\pm$); drift, skewed jumps ($+$)\\
$\mathsf{T}_{G}$ & $R_G=\overline{d_j-c_j^4}$ & Gaussian increments & symmetric increments & jumps, heterogeneity ($+$); drift, non-Gaussian memory ($-$)\\
$\mathsf{T}_{B}$ & $\overline{d_j-(2c_j^2-b_j)\,b_j}$ & Brownian rotation with drift & time homogeneity & jump laws and heterogeneity with $B\ne0$; blind where $B=0$\\
$\mathsf{T}_{J}$ & $\widehat J$, Eq.~\eqref{eq:Jhat} & Brownian rotation with drift & time homogeneity; L\'evy phase & jumps of any law, with any drift ($+$); memory ($-$)\\
\bottomrule
\end{tabular}
\end{table}

The reference design has $J=12$ visits at $t=1.0,1.5,\dots,6.5$\,s, lag $h=1$\,s, $N=200$ runs, and responses $Y=0.5+\cos\Theta+\epsilon$ with $\sigma=0.3$, so that $\sigma/a=0.3$. Table~\ref{tab:cert} reports rejection rates at the $5\%$ level over $5000$ simulated studies under Brownian rotation and $2000$ under each alternative.
Monte Carlo standard errors are at most $0.003$ for sizes near $0.05$ under Brownian rotation and at most $0.011$ elsewhere.

\begin{table}[t]
\centering\small
\caption{Certified rejection rates at the 5\% level (external calibration; $N=200$, $J=12$, $h=1$\,s, $\sigma/a=0.3$). Entries for which the population value of the test statistic on this design is zero (sizes) are in roman type; entries for which it is nonzero (powers) are in bold.}
\label{tab:cert}
\begin{tabular}{@{}lrcccccc@{}}
\toprule
Generating model & Studies & $\mathsf{T}_{H}$ & $\mathsf{T}_{M}$ & $\mathsf{T}_{O}$ & $\mathsf{T}_{G}$ & $\mathsf{T}_{B}$ & $\mathsf{T}_{J}$\\
\midrule
(M1) Brownian & 5000 & 0.052 & 0.052 & 0.052 & 0.048 & 0.047 & 0.047\\
(M1) Brownian with drift & 2000 & 0.044 & 0.050 & \textbf{0.596} & \textbf{0.047} & 0.049 & 0.051\\
(M2) Uniform resets & 2000 & 0.051 & 0.056 & 0.053 & \textbf{1.000} & \textbf{1.000} & \textbf{0.681}\\
(M2) Resets with drift & 2000 & 0.053 & 0.052 & \textbf{0.999} & \textbf{0.115} & 0.056 & \textbf{0.999}\\
(M3) Wrapped Cauchy & 2000 & 0.057 & 0.049 & 0.053 & \textbf{0.952} & \textbf{0.900} & \textbf{0.194}\\
(M4) Skewed jumps & 2000 & 0.044 & 0.050 & \textbf{1.000} & \textbf{0.719} & \textbf{0.862} & \textbf{0.172}\\
(M5) Heterogeneous $D$ & 2000 & 0.059 & \textbf{0.341} & 0.049 & \textbf{0.474} & \textbf{0.424} & \textbf{0.056}\\
(M6) OU frequency & 2000 & 0.052 & \textbf{0.067} & \textbf{0.926} & 0.047 & \textbf{0.050} & \textbf{0.017}\\
(M7) Telegraph & 2000 & 0.052 & 0.050 & \textbf{0.081} & \textbf{0.136} & \textbf{0.121} & \textbf{0.061}\\
(M9) Log-cylinder, $\beta=1$ & 2000 & \textbf{0.991} & 0.049 & 0.050 & 0.050 & \textbf{0.054} & \textbf{0.054}\\
(M10) Polar plane, $\beta=2$ & 2000 & \textbf{1.000} & 0.055 & 0.053 & 0.051 & \textbf{0.049} & \textbf{0.041}\\
\bottomrule
\end{tabular}
\end{table}

All six tests hold their nominal size under Brownian rotation, also at $N=100$ (rates $0.042$--$0.057$) and $N=400$ ($0.044$--$0.053$). The drift-robust tests $\mathsf{T}_{H}$, $\mathsf{T}_{M}$, $\mathsf{T}_{B}$, and $\mathsf{T}_{J}$ keep their size under drift, whereas $\mathsf{T}_{O}$ rejects in $60\%$ of studies, as it should, because a drift violates its symmetry assumption.
The drift moves $R_G$ only to $-0.007$, by \eqref{eq:RGdrift}, which $\mathsf T_G$ does not detect at this sample size. Jumps are detected by $\mathsf{T}_{G}$ and $\mathsf{T}_{B}$ when their contrasts are nonzero, heterogeneity by $\mathsf{T}_{M}$, $\mathsf{T}_{G}$, and $\mathsf{T}_{B}$, and frequency memory by $\mathsf{T}_{O}$.

The two tests of the Brownian law are complementary. Under resets with drift $\omega h=\pi/4$, a phase with no Brownian component, the contrast $B$ vanishes and $\mathsf T_B$ rejects in $5.6\%$ of studies, its size, as Proposition~\ref{prop:twolag}(iv) predicts; $\mathsf T_J$ rejects in $99.9\%$. Where $B\ne0$, however, $\mathsf T_B$ is the more powerful: $\mathsf T_J$ rejects in $68\%$ of studies under driftless resets, $19\%$ under wrapped Cauchy jumps, and $17\%$ under skewed jumps, because $\widehat J$ carries the sampling error of the second harmonic at the double lag. Its standard deviation is $0.07$ to $0.15$ under these laws, against population values of $0.350$, $0.117$, and $0.072$. With $N=800$ runs the last two rates rise to $69\%$ and $51\%$. 
Thus, $\mathsf T_J$ is the consistent test of the Brownian law within the L\'evy class, and $\mathsf T_B$ the more efficient one for jump laws with $B\ne0$, and in general, both should be reported. $\mathsf T_J$ does not respond to heterogeneity, for which $J_h=-0.001$, and it is conservative under OU memory ($1.7\%$), where $J_h<0$ and the sampling variance is large.

Weak alternatives remain hard, the OU effects on $M$ and $B$ are $0.014$ and $0.016$.
Symmetric telegraph noise has $M=0$ exactly, so $\mathsf{T}_{M}$ cannot detect it.
And the geometric models leave $\mathsf{T}_{B}$ and $\mathsf T_J$ near their sizes because the population values of their statistics on this design are at most $0.004$ and $0.016$. Weakly coupled telegraph noise is detected in at most $14\%$ of studies; its signature $\Upsilon>4$ is small at this lag.

Self-calibration (Proposition~\ref{prop:selfcal}) preserved the size under Brownian rotation (rates $0.039$--$0.057$) and the power of $\mathsf T_G$ and $\mathsf T_B$ against resets ($1.000$) and of $\mathsf T_M$ and $\mathsf T_G$ against heterogeneity ($0.291$ and $0.432$).
Self-calibration also halved the power of $\mathsf T_J$ against resets ($0.315$). A gain overestimated by $5\%$ under external calibration raised the rejection rates under Brownian rotation to $0.112$ ($\mathsf{T}_{M}$), $0.282$ ($\mathsf{T}_{O}$), $0.106$ ($\mathsf{T}_{G}$), and $0.108$ ($\mathsf{T}_{B}$), as Proposition~\ref{prop:sensitivity} predicts,
while $\mathsf{T}_{H}$ and $\mathsf T_J$ were hardly affected ($0.051$ and $0.059$). The geometry was selected correctly in $96\%$, $94\%$, and $98\%$ of studies for $\beta=0,1,2$, with median profile estimates $0.00$, $1.00$, and $2.00$ and standard deviations $0.30$, $0.25$, and $0.34$.

\emph{Oriented design.} With three recorded orientations at $120^\circ$ and the same visits, runs, and noise, the average over base visits and runs of $4X_jX_{j+\ell}\sin(\alpha_{j+\ell}-\alpha_j)$ estimates $\Im\chi_1(h)$ by Proposition~\ref{prop:oriented}, and its across-run standard error gives a test $\mathsf T_S$ of symmetric increments. Over $2000$ studies per model, $\mathsf T_S$ rejected in at most $5.0\%$ of studies under Brownian rotation, uniform resets, and OU frequency noise, whose increments are symmetric, and in every study under Brownian rotation with drift ($\Im\chi_1=0.291$), resets with drift ($0.429$), and skewed jumps ($0.475$).
These estimates are unbiased, with standard deviations between $0.033$ and $0.038$. Therefore, the symmetry that $\mathsf T_O$ and $\mathsf T_G$ assume is testable, and the sign of a drift is measured.

For one noiseless pair per run at zero drift, $u=e^{-Dh}$, and $A_m=2\cos(m\Theta)\cos(m(\Theta+\delta))=\cos m\delta+\cos m(2\Theta+\delta)$, uniformity and independence give, under Brownian rotation,
\begin{equation}\label{eq:planning}
 \Var A_m=1+\tfrac12u^{4m^2}-u^{2m^2},\qquad \Cov(A_1,A_2)=\tfrac12(u+u^9)-u^5 .
\end{equation}
With the gradient $(-4u^3,1)$ of $R_G=C_2-C_1^4$, the standard error of $\widehat R_G$ is $1.0652/\sqrt N$ for $Dh=\frac12$. In this design, the test rejects in $4.82\%$ of $10^4$ simulated studies of $N=100$ pairs under Brownian rotation and in $92.17\%$ under uniform resets with the same first harmonic. With noise or several pairs per run, pilot covariances or the simulation code should be used for planning.

\emph{Protocol and decision rules}. 
A complete confirmatory study requires five stages. (1) \emph{Calibration}: reference runs with imposed rotations fix the harmonic label, gain, offset, and error law, which are then frozen.
Or alternatively, the gain and error variance are self-calibrated and propagated. (2) \emph{Design}: visit times, lag, harmonics, statistics, and decision rules are preregistered, and the power is computed by simulation for the expected noise level. (3) \emph{Acquisition}: settings are randomized, reference measurements are repeated at the same lag to detect correlated readout errors, and temperature, drift, missing visits, and saturation are recorded. (4) \emph{Analysis}: the one-visit marginal is checked against the arcsine law convolved with the error law, and the six tests of Table~\ref{tab:tests} are applied with Holm's adjustment \cite{Holm}.
$\mathsf{T}_{O}$ and $\mathsf{T}_{G}$ are interpreted only if symmetric increments are assured by design, e.g., by phase-reversal controls, or have been tested with recorded orientations ($\mathsf T_S$), and $\mathsf T_B$ and $\mathsf T_J$ only if $\mathsf T_H$ and $\mathsf T_M$ do not reject. (5) \emph{Interpretation}: a rejection rejects the named hypothesis under the stated detector model. It can also reflect detector misspecification, heterogeneous drift, or colored noise. A non-rejection establishes compatibility only under the tested conditions, and claims of agreement with a law should use equivalence tests with preregistered margins.

\section{Quantum implementations}\label{sec:quantum}

Let a classical random phase $\phi$ act on fresh two-level probes through $V_\phi=\exp(-i\phi\sigma_z/2)$ during a common interval $h$, and write $\chi_n=\E e^{in\phi}$. The average channel multiplies the coherence $\rho_{10}$ of one probe by $\chi_1$, so a probe prepared in $\lvert+\rangle$ yields $\Re\chi_1$ and $\Im\chi_1$ from measurements of $\sigma_x$ and $\sigma_y$ \cite{Szankowski,Degen}.

\begin{proposition}[GHZ coherence ladder]\label{prop:ghz}
Prepare $n$ probes in $\lvert\mathrm{GHZ}_n\rangle=(\lvert0\rangle^{\otimes n}+\lvert1\rangle^{\otimes n})/\sqrt2$ and apply $V_\phi^{\otimes n}$ with the same realization of $\phi$. Then the state is $(\lvert0\rangle^{\otimes n}+e^{in\phi}\lvert1\rangle^{\otimes n})/\sqrt2$ up to a global phase, and
\begin{equation}
 \E\langle X^{\otimes n}\rangle=\Re\chi_n,\qquad \E\langle X^{\otimes(n-1)}\otimes Y\rangle=\Im\chi_n .
\end{equation}
If instead the probes undergo independent phases with common law, the ladder gives $\chi_1^n$. For two probes in $(\lvert01\rangle+\lvert10\rangle)/\sqrt2$, a common phase cancels identically, whereas independent phases give $\abs{\chi_1}^2$.
\end{proposition}

\begin{proof}
$V_\phi$ multiplies $\lvert0\rangle$ by $e^{-i\phi/2}$ and $\lvert1\rangle$ by $e^{i\phi/2}$; $X^{\otimes n}$ exchanges the two branches, and replacing one factor by $Y$ contributes the factors $\pm i$ that select the imaginary part.
\end{proof}

\begin{table}[t]
\centering\small
\caption{Coherence ladders for four mechanisms. The order-$n$ decay exponent $L_n=-\log\abs{\chi_n}$ and its ratio to $L_1$ classify the noise; the antisymmetric two-probe control separates common from independent noise. Simulations with $6\times10^4$ phase draws per entry agreed with the predictions to within $0.007$.}
\label{tab:ghz}
\begin{tabular}{@{}lccc@{}}
\toprule
Mechanism & $\abs{\chi_n(h)}$ & $L_n/L_1$ & control $(\lvert01\rangle+\lvert10\rangle)/\sqrt2$\\
\midrule
Common Brownian rotation & $e^{-Dn^2h}$ & $n^2$ & $1$\\
Common uniform resets & $e^{-\lambda h}$ & $1$ & $1$\\
Common wrapped Cauchy & $e^{-cnh}$ & $n$ & $1$\\
Independent Brownian rotations & $e^{-Dnh}$ & $n$ & $e^{-2Dh}$\\
\bottomrule
\end{tabular}
\end{table}

The ladder measures $\chi_n$ itself, including its imaginary part, so it resolves the reflection ambiguity of Theorem~\ref{thm:ident}(d), as recorded orientations do for a classical detector (Proposition~\ref{prop:oriented}), and the orders $n=1,2$ give the coherence-order ratio $\Upsilon$ without any zero-drift assumption. The quadratic law has been observed for GHZ states of trapped ions dominated by collective magnetic-field noise \cite{Monz}, whereas the decay rate on a superconducting processor dominated by uncorrelated noise grew linearly with $n$ \cite{Ozaeta,Palma}. Table~\ref{tab:ghz} shows that common $1$-stable noise and independent Brownian noise produce the same linear ladder; the antisymmetric control separates them. Through this coupling the probes respond only to the increment law, so identical increment laws give identical channels: the experiment characterizes a phase process and cannot distinguish a complex-time ontology from a classical fluctuating field \cite{Coh}.

\emph{Testing commutativity: a temporal Bell inequality}.
All kime models of Sections~\ref{sec:measurement}--\ref{sec:inference} are commutative. The clock, the phase, and every readout at every time are functions on one probability space, and the readouts do not act on the phase. These two properties together have a testable consequence.

\begin{proposition}[Leggett--Garg bound for commutative kime models]\label{prop:lgclassical}
Let $Q_j\in\{-1,1\}$ be readouts at times $t_1<t_2<t_3$, and let $C_{ij}$ be their correlations, each measured in separate runs with only the two readouts $i$ and $j$. If the readouts are functions of a classical latent phase and of independent detector noise, and if reading at $t_i$ does not alter the later phase, then
\begin{equation}\label{eq:lg}
 K_3=C_{12}+C_{23}-C_{13}\le1 .
\end{equation}
More generally, \eqref{eq:lg} holds in every state whenever the Heisenberg-picture readout operators $Q(t_1)$, $Q(t_2)$, and $Q(t_3)$ commute pairwise.
\end{proposition}

\begin{proof}
Under either hypothesis the three readouts have a joint distribution whose bivariate margins are the measured correlations; since $q_1q_2+q_2q_3-q_1q_3\le1$ for all $q_j\in\{-1,1\}$, taking expectations gives \eqref{eq:lg} \cite{LeggettGarg,Emary}.
\end{proof}

For a dichotomized cosine readout $Q=\sgn\cos\Theta$ and a stationary classical phase, Fourier expansion gives $C(t,t')=\sum_{k\ \mathrm{odd}}\frac{8}{\pi^2k^2}\Re\chi_k(t,t')$. Deterministic rotation saturates \eqref{eq:lg} for $2\omega h\le\pi$, whereas Brownian rotation stays below it (maximum $0.991$ on the grid examined), and a noisy dichotomized detector gave $K_3=0.736$ in simulation. A stochastic binary readout with response $\mathbb P(\pm1\mid\Theta)=\frac12[1\pm F(\Theta)]$ is covered as well, and for driftless Brownian rotation it gives $K_3\le\E F(\Theta)^2\le1$, because $2u-u^2\le1$ for the factors $u=e^{-k^2\zeta}$ of its harmonics.

\begin{proposition}[A noncommutative kime phase violates the bound]\label{prop:rotor}
On $L^2(\T)$ let $U=e^{i\theta}$, $N=-i\partial_\theta$, $H=N^2/(2I)$ ($\hbar=1$), the readout $Q=\sgn\cos\theta$ (a projective two-outcome measurement of the half-circle containing the rotor axis), and the stationary state $\lvert0\rangle$, whose phase density is uniform. The sequential correlator of two projective readouts separated by $\tau$ is
\begin{equation}\label{eq:rotor}
 C(\tau)=\tfrac12\langle\{Q(0),Q(\tau)\}\rangle=\sum_{k\ \mathrm{odd}\ge1}\frac{8}{\pi^2k^2}\cos\Bigl(\frac{k^2\tau}{2I}\Bigr).
\end{equation}
At $\tau=\pi I/2$, one eighth of the revival time $T_{\rm rev}=4\pi I$, one has $C(\tau)=\frac{\sqrt2}2$ and $C(2\tau)=0$, so equally spaced readouts give $K_3=\sqrt2$.
\end{proposition}

\begin{proof}
For dichotomic projective readouts the sequential correlator equals $\frac12\langle\{Q(t_1),Q(t_2)\}\rangle$ in every state \cite{Fritz}. Since $H\lvert0\rangle=0$, $C(\tau)=\Re\langle Q0\vert e^{iH\tau}\vert Q0\rangle$, and $\sgn\cos\theta=\frac4\pi\sum_{k\ \mathrm{odd}\ge1}\frac{(-1)^{(k-1)/2}}{k}\cos k\theta$ gives \eqref{eq:rotor}. For odd $k$, $k^2\equiv1\pmod 8$, so $\cos(k^2\pi/4)=\frac{\sqrt2}2$ and $\cos(k^2\pi/2)=0$ for every term, and $\sum_{k\ \mathrm{odd}}k^{-2}=\pi^2/8$.
\end{proof}

\begin{figure}[t]
\centering
\begin{tikzpicture}
\begin{axis}[
 width=0.8\linewidth, height=6.6cm,
 xlabel={dimensionless delay: $\zeta=Dh$ (classical), $\tau/2I$ (quantum rotor)},
 ylabel={$K_3=2C(\cdot)-C(2\,\cdot)$},
 xmin=0, xmax=1.6, ymin=0.2, ymax=1.62,
 legend style={at={(0.5,-0.24)},anchor=north,font=\footnotesize,draw=none,legend columns=2,
   /tikz/every even column/.append style={column sep=0.6em}},
 tick label style={font=\footnotesize}, label style={font=\small}]
\addplot[black!55,dashed,line width=0.8pt,domain=0:1.6] {1};
\addlegendentry{classical bound $K_3=1$}
\addplot[black!55,dotted,line width=1pt,domain=0:1.6] {1.5};
\addlegendentry{L\"uders bound $K_3=3/2$}
\addplot[red!75!black,line width=0.6pt] coordinates {(0.0050,0.9793) (0.0075,0.9747) (0.0100,0.9696) (0.0125,0.9659) (0.0150,0.9643) (0.0175,0.9629) (0.0200,0.9577) (0.0225,0.9537) (0.0250,0.9547) (0.0275,0.9550) (0.0300,0.9406) (0.0325,0.9459) (0.0350,0.9360) (0.0374,0.9498) (0.0399,0.9470) (0.0424,0.9288) (0.0449,0.9448) (0.0474,0.9437) (0.0499,0.9382) (0.0524,0.9265) (0.0549,0.9105) (0.0574,0.9307) (0.0599,0.9394) (0.0624,0.9389) (0.0649,0.9267) (0.0674,0.9361) (0.0699,0.9220) (0.0724,0.9083) (0.0749,0.8925) (0.0774,0.8908) (0.0799,0.9034) (0.0824,0.9286) (0.0849,0.9312) (0.0874,0.9402) (0.0899,0.9288) (0.0924,0.9312) (0.0949,0.9011) (0.0974,0.9103) (0.0999,0.9096) (0.1023,0.9271) (0.1048,0.9229) (0.1073,0.8975) (0.1098,0.8997) (0.1123,0.8834) (0.1148,0.8721) (0.1173,0.8661) (0.1198,0.8590) (0.1223,0.8431) (0.1248,0.8318) (0.1273,0.8344) (0.1298,0.8368) (0.1323,0.8596) (0.1348,0.8693) (0.1373,0.8957) (0.1398,0.9172) (0.1423,0.9266) (0.1448,0.9368) (0.1473,0.9252) (0.1498,0.9284) (0.1523,0.9380) (0.1548,0.9404) (0.1573,0.9517) (0.1598,0.9387) (0.1623,0.9365) (0.1647,0.9256) (0.1672,0.9219) (0.1697,0.9428) (0.1722,0.9297) (0.1747,0.9187) (0.1772,0.8986) (0.1797,0.8803) (0.1822,0.8547) (0.1847,0.8376) (0.1872,0.8607) (0.1897,0.8778) (0.1922,0.8659) (0.1947,0.8717) (0.1972,0.8723) (0.1997,0.8701) (0.2022,0.8697) (0.2047,0.8589) (0.2072,0.8616) (0.2097,0.8909) (0.2122,0.9090) (0.2147,0.9328) (0.2172,0.9300) (0.2197,0.9185) (0.2222,0.9207) (0.2247,0.9164) (0.2272,0.8907) (0.2296,0.8877) (0.2321,0.8662) (0.2346,0.8463) (0.2371,0.8266) (0.2396,0.8466) (0.2421,0.8465) (0.2446,0.8416) (0.2471,0.8518) (0.2496,0.8307) (0.2521,0.8315) (0.2546,0.8242) (0.2571,0.8194) (0.2596,0.8092) (0.2621,0.7831) (0.2646,0.7688) (0.2671,0.7599) (0.2696,0.7556) (0.2721,0.7483) (0.2746,0.7474) (0.2771,0.7330) (0.2796,0.7207) (0.2821,0.7437) (0.2846,0.7397) (0.2871,0.7326) (0.2896,0.7271) (0.2921,0.7200) (0.2945,0.7259) (0.2970,0.7235) (0.2995,0.7439) (0.3020,0.7303) (0.3045,0.6957) (0.3070,0.6884) (0.3095,0.6782) (0.3120,0.6608) (0.3145,0.6219) (0.3170,0.6183) (0.3195,0.6148) (0.3220,0.6178) (0.3245,0.6193) (0.3270,0.6199) (0.3295,0.6240) (0.3320,0.5928) (0.3345,0.5770) (0.3370,0.5455) (0.3395,0.5523) (0.3420,0.5660) (0.3445,0.5721) (0.3470,0.5477) (0.3495,0.5346) (0.3520,0.5532) (0.3545,0.5612) (0.3569,0.5487) (0.3594,0.5861) (0.3619,0.5815) (0.3644,0.6052) (0.3669,0.6154) (0.3694,0.6206) (0.3719,0.6159) (0.3744,0.5971) (0.3769,0.5841) (0.3794,0.6010) (0.3819,0.6026) (0.3844,0.6033) (0.3869,0.6009) (0.3894,0.5984) (0.3919,0.5993) (0.3944,0.6411) (0.3969,0.6645) (0.3994,0.6792) (0.4019,0.6912) (0.4044,0.7151) (0.4069,0.7091) (0.4094,0.7270) (0.4119,0.7585) (0.4144,0.7628) (0.4169,0.7635) (0.4194,0.7570) (0.4218,0.7490) (0.4243,0.7504) (0.4268,0.7444) (0.4293,0.7586) (0.4318,0.7716) (0.4343,0.7687) (0.4368,0.7957) (0.4393,0.8197) (0.4418,0.8255) (0.4443,0.8254) (0.4468,0.8408) (0.4493,0.8851) (0.4518,0.9022) (0.4543,0.9234) (0.4568,0.9185) (0.4593,0.9158) (0.4618,0.9158) (0.4643,0.9343) (0.4668,0.9521) (0.4693,0.9752) (0.4718,1.0254) (0.4743,1.0369) (0.4768,1.0371) (0.4793,1.0451) (0.4818,1.0597) (0.4842,1.0614) (0.4867,1.0403) (0.4892,1.0311) (0.4917,1.0333) (0.4942,1.0329) (0.4967,1.0410) (0.4992,1.0427) (0.5017,1.0578) (0.5042,1.0494) (0.5067,1.0724) (0.5092,1.0995) (0.5117,1.0937) (0.5142,1.1097) (0.5167,1.1192) (0.5192,1.1397) (0.5217,1.1631) (0.5242,1.2021) (0.5267,1.1968) (0.5292,1.1923) (0.5317,1.1958) (0.5342,1.1888) (0.5367,1.1933) (0.5392,1.1720) (0.5417,1.1781) (0.5442,1.1818) (0.5467,1.1731) (0.5491,1.1830) (0.5516,1.1950) (0.5541,1.2115) (0.5566,1.1980) (0.5591,1.2097) (0.5616,1.2004) (0.5641,1.1711) (0.5666,1.1617) (0.5691,1.1453) (0.5716,1.1149) (0.5741,1.0940) (0.5766,1.0777) (0.5791,1.0881) (0.5816,1.1006) (0.5841,1.1104) (0.5866,1.1002) (0.5891,1.1030) (0.5916,1.1039) (0.5941,1.1058) (0.5966,1.0963) (0.5991,1.0832) (0.6016,1.1082) (0.6041,1.1300) (0.6066,1.1405) (0.6091,1.1379) (0.6115,1.1417) (0.6140,1.1406) (0.6165,1.1179) (0.6190,1.1160) (0.6215,1.1251) (0.6240,1.1248) (0.6265,1.1316) (0.6290,1.1333) (0.6315,1.1279) (0.6340,1.1194) (0.6365,1.1321) (0.6390,1.1266) (0.6415,1.1206) (0.6440,1.1024) (0.6465,1.0939) (0.6490,1.0750) (0.6515,1.0848) (0.6540,1.0834) (0.6565,1.1107) (0.6590,1.1160) (0.6615,1.1425) (0.6640,1.1586) (0.6665,1.1854) (0.6690,1.1794) (0.6715,1.1954) (0.6740,1.2204) (0.6764,1.2149) (0.6789,1.2243) (0.6814,1.2132) (0.6839,1.1846) (0.6864,1.1906) (0.6889,1.1924) (0.6914,1.2035) (0.6939,1.2047) (0.6964,1.2009) (0.6989,1.2012) (0.7014,1.1979) (0.7039,1.1862) (0.7064,1.1809) (0.7089,1.2009) (0.7114,1.2281) (0.7139,1.2430) (0.7164,1.2488) (0.7189,1.2284) (0.7214,1.2318) (0.7239,1.2355) (0.7264,1.2344) (0.7289,1.2256) (0.7314,1.2523) (0.7339,1.2641) (0.7364,1.2554) (0.7388,1.2585) (0.7413,1.2493) (0.7438,1.2742) (0.7463,1.2724) (0.7488,1.2731) (0.7513,1.2899) (0.7538,1.2863) (0.7563,1.2985) (0.7588,1.2935) (0.7613,1.3032) (0.7638,1.3098) (0.7663,1.3144) (0.7688,1.3241) (0.7713,1.3291) (0.7738,1.3370) (0.7763,1.3449) (0.7788,1.3560) (0.7813,1.3683) (0.7838,1.3853) (0.7854,1.4141) (0.7863,1.3929) (0.7888,1.3725) (0.7913,1.3596) (0.7938,1.3493) (0.7963,1.3381) (0.7988,1.3305) (0.8013,1.3267) (0.8037,1.3158) (0.8062,1.3151) (0.8087,1.3097) (0.8112,1.2964) (0.8137,1.2934) (0.8162,1.2951) (0.8187,1.2813) (0.8212,1.2851) (0.8237,1.2667) (0.8262,1.2666) (0.8287,1.2681) (0.8312,1.2698) (0.8337,1.2459) (0.8362,1.2460) (0.8387,1.2416) (0.8412,1.2505) (0.8437,1.2589) (0.8462,1.2417) (0.8487,1.2171) (0.8512,1.2221) (0.8537,1.2198) (0.8562,1.2157) (0.8587,1.2082) (0.8612,1.2036) (0.8637,1.2277) (0.8662,1.2415) (0.8686,1.2339) (0.8711,1.2287) (0.8736,1.2056) (0.8761,1.1935) (0.8786,1.1640) (0.8811,1.1738) (0.8836,1.1738) (0.8861,1.1778) (0.8886,1.1736) (0.8911,1.1627) (0.8936,1.1678) (0.8961,1.1607) (0.8986,1.1544) (0.9011,1.1567) (0.9036,1.1484) (0.9061,1.1364) (0.9086,1.1376) (0.9111,1.1519) (0.9136,1.1786) (0.9161,1.1963) (0.9186,1.2063) (0.9211,1.2109) (0.9236,1.2225) (0.9261,1.2137) (0.9286,1.2146) (0.9310,1.1854) (0.9335,1.1865) (0.9360,1.1842) (0.9385,1.1857) (0.9410,1.1836) (0.9435,1.1525) (0.9460,1.1313) (0.9485,1.1118) (0.9510,1.1070) (0.9535,1.1105) (0.9560,1.0894) (0.9585,1.0671) (0.9610,1.0335) (0.9635,1.0288) (0.9660,1.0116) (0.9685,1.0204) (0.9710,1.0424) (0.9735,1.0594) (0.9760,1.0595) (0.9785,1.0554) (0.9810,1.0539) (0.9835,1.0543) (0.9860,1.0608) (0.9885,1.0492) (0.9910,1.0475) (0.9935,1.0766) (0.9959,1.0914) (0.9984,1.0879) (1.0009,1.0701) (1.0034,1.0490) (1.0059,1.0515) (1.0084,1.0442) (1.0109,1.0244) (1.0134,1.0198) (1.0159,1.0103) (1.0184,0.9917) (1.0209,0.9965) (1.0234,1.0270) (1.0259,1.0329) (1.0284,1.0324) (1.0309,1.0238) (1.0334,1.0198) (1.0359,1.0199) (1.0384,1.0182) (1.0409,1.0157) (1.0434,1.0094) (1.0459,1.0065) (1.0484,0.9941) (1.0509,0.9903) (1.0534,0.9846) (1.0559,0.9804) (1.0583,0.9851) (1.0608,0.9818) (1.0633,0.9727) (1.0658,0.9922) (1.0683,0.9877) (1.0708,0.9776) (1.0733,0.9690) (1.0758,0.9485) (1.0783,0.9647) (1.0808,0.9630) (1.0833,0.9799) (1.0858,0.9489) (1.0883,0.9300) (1.0908,0.9267) (1.0933,0.9351) (1.0958,0.9280) (1.0983,0.9185) (1.1008,0.9176) (1.1033,0.9294) (1.1058,0.9312) (1.1083,0.9382) (1.1108,0.9359) (1.1133,0.9405) (1.1158,0.9251) (1.1183,0.9271) (1.1208,0.9229) (1.1232,0.9420) (1.1257,0.9645) (1.1282,0.9708) (1.1307,0.9601) (1.1332,0.9693) (1.1357,1.0035) (1.1382,1.0213) (1.1407,1.0220) (1.1432,1.0593) (1.1457,1.0668) (1.1482,1.0969) (1.1507,1.1002) (1.1532,1.1122) (1.1557,1.1131) (1.1582,1.1033) (1.1607,1.0993) (1.1632,1.1164) (1.1657,1.1452) (1.1682,1.1416) (1.1707,1.1578) (1.1732,1.1794) (1.1757,1.1987) (1.1782,1.2483) (1.1807,1.2482) (1.1832,1.2459) (1.1856,1.2512) (1.1881,1.2543) (1.1906,1.2427) (1.1931,1.2452) (1.1956,1.2620) (1.1981,1.2618) (1.2006,1.2510) (1.2031,1.2324) (1.2056,1.2173) (1.2081,1.2175) (1.2106,1.2205) (1.2131,1.2254) (1.2156,1.2392) (1.2181,1.2371) (1.2206,1.2598) (1.2231,1.2816) (1.2256,1.2827) (1.2281,1.2754) (1.2306,1.3037) (1.2331,1.3218) (1.2356,1.3393) (1.2381,1.3345) (1.2406,1.3230) (1.2431,1.3133) (1.2456,1.3103) (1.2481,1.3412) (1.2505,1.3521) (1.2530,1.3638) (1.2555,1.3843) (1.2566,1.4099) (1.2580,1.3805) (1.2605,1.3622) (1.2630,1.3532) (1.2655,1.3375) (1.2680,1.3298) (1.2705,1.2963) (1.2730,1.2852) (1.2755,1.2913) (1.2780,1.2875) (1.2805,1.2924) (1.2830,1.3019) (1.2855,1.3286) (1.2880,1.3263) (1.2905,1.3346) (1.2930,1.3449) (1.2955,1.3321) (1.2980,1.3453) (1.3005,1.3477) (1.3030,1.3526) (1.3055,1.3629) (1.3080,1.3737) (1.3105,1.3397) (1.3129,1.3071) (1.3154,1.2852) (1.3179,1.2625) (1.3204,1.2554) (1.3229,1.2308) (1.3254,1.2245) (1.3279,1.2293) (1.3304,1.2044) (1.3329,1.1976) (1.3354,1.1970) (1.3379,1.1891) (1.3404,1.1668) (1.3429,1.1621) (1.3454,1.1415) (1.3479,1.0951) (1.3504,1.0837) (1.3529,1.0624) (1.3554,1.0501) (1.3579,1.0374) (1.3604,1.0434) (1.3629,1.0602) (1.3654,1.0659) (1.3679,1.0773) (1.3704,1.0670) (1.3729,1.0713) (1.3754,1.0700) (1.3778,1.0655) (1.3803,1.0747) (1.3828,1.0562) (1.3853,1.0808) (1.3878,1.0899) (1.3903,1.0931) (1.3928,1.0794) (1.3953,1.0881) (1.3978,1.0865) (1.4003,1.0803) (1.4028,1.0798) (1.4053,1.1040) (1.4078,1.1047) (1.4103,1.1096) (1.4128,1.1177) (1.4153,1.1148) (1.4178,1.1051) (1.4203,1.1091) (1.4228,1.0871) (1.4253,1.0892) (1.4278,1.0847) (1.4303,1.0761) (1.4328,1.0734) (1.4353,1.0792) (1.4378,1.1029) (1.4403,1.1301) (1.4427,1.1272) (1.4452,1.1375) (1.4477,1.1458) (1.4502,1.1593) (1.4527,1.1387) (1.4552,1.1479) (1.4577,1.1562) (1.4602,1.1297) (1.4627,1.1118) (1.4652,1.0990) (1.4677,1.0666) (1.4702,1.0683) (1.4727,1.0697) (1.4752,1.0716) (1.4777,1.0757) (1.4802,1.0715) (1.4827,1.0855) (1.4852,1.0817) (1.4877,1.0756) (1.4902,1.0681) (1.4927,1.0958) (1.4952,1.1024) (1.4977,1.1015) (1.5002,1.0944) (1.5027,1.0667) (1.5051,1.0627) (1.5076,1.0664) (1.5101,1.0726) (1.5126,1.0645) (1.5151,1.0788) (1.5176,1.0828) (1.5201,1.0627) (1.5226,1.0600) (1.5251,1.0621) (1.5276,1.0661) (1.5301,1.0622) (1.5326,1.0542) (1.5351,1.0601) (1.5376,1.0474) (1.5401,1.0490) (1.5426,1.0460) (1.5451,1.0528) (1.5476,1.0445) (1.5501,1.0428) (1.5526,1.0420) (1.5551,1.0376) (1.5576,1.0345) (1.5601,1.0306) (1.5626,1.0271) (1.5651,1.0224) (1.5676,1.0171) (1.5700,1.0081) (1.5708,0.9999) (1.5725,0.9276) (1.5750,0.8869) (1.5775,0.8568) (1.5800,0.8328) (1.5825,0.8123) (1.5850,0.7939) (1.5875,0.7761) (1.5900,0.7560) (1.5925,0.7437) (1.5950,0.7251) (1.5975,0.7156) (1.6000,0.7043)};
\addlegendentry{quantum rotor, sharp readout}
\addplot[blue!70!black,line width=1.1pt] coordinates {(0.0050,0.9702) (0.0150,0.9484) (0.0251,0.9334) (0.0351,0.9212) (0.0451,0.9106) (0.0552,0.9012) (0.0652,0.8926) (0.0752,0.8846) (0.0853,0.8771) (0.0953,0.8701) (0.1053,0.8634) (0.1153,0.8571) (0.1254,0.8510) (0.1354,0.8452) (0.1454,0.8395) (0.1555,0.8341) (0.1655,0.8288) (0.1755,0.8237) (0.1856,0.8187) (0.1956,0.8138) (0.2056,0.8090) (0.2157,0.8044) (0.2257,0.7998) (0.2357,0.7953) (0.2458,0.7909) (0.2558,0.7865) (0.2658,0.7822) (0.2758,0.7779) (0.2859,0.7737) (0.2959,0.7695) (0.3059,0.7654) (0.3160,0.7613) (0.3260,0.7572) (0.3360,0.7531) (0.3461,0.7490) (0.3561,0.7450) (0.3661,0.7409) (0.3762,0.7369) (0.3862,0.7329) (0.3962,0.7288) (0.4063,0.7248) (0.4163,0.7208) (0.4263,0.7168) (0.4364,0.7127) (0.4464,0.7087) (0.4564,0.7047) (0.4664,0.7006) (0.4765,0.6966) (0.4865,0.6925) (0.4965,0.6885) (0.5066,0.6844) (0.5166,0.6803) (0.5266,0.6763) (0.5367,0.6722) (0.5467,0.6681) (0.5567,0.6640) (0.5668,0.6599) (0.5768,0.6559) (0.5868,0.6518) (0.5969,0.6477) (0.6069,0.6436) (0.6169,0.6395) (0.6269,0.6354) (0.6370,0.6312) (0.6470,0.6271) (0.6570,0.6230) (0.6671,0.6189) (0.6771,0.6148) (0.6871,0.6107) (0.6972,0.6066) (0.7072,0.6025) (0.7172,0.5985) (0.7273,0.5944) (0.7373,0.5903) (0.7473,0.5862) (0.7574,0.5821) (0.7674,0.5781) (0.7774,0.5740) (0.7875,0.5700) (0.7975,0.5659) (0.8075,0.5619) (0.8175,0.5579) (0.8276,0.5538) (0.8376,0.5498) (0.8476,0.5458) (0.8577,0.5419) (0.8677,0.5379) (0.8777,0.5339) (0.8878,0.5300) (0.8978,0.5260) (0.9078,0.5221) (0.9179,0.5182) (0.9279,0.5143) (0.9379,0.5104) (0.9480,0.5065) (0.9580,0.5027) (0.9680,0.4989) (0.9781,0.4950) (0.9881,0.4912) (0.9981,0.4874) (1.0081,0.4836) (1.0182,0.4799) (1.0282,0.4761) (1.0382,0.4724) (1.0483,0.4687) (1.0583,0.4650) (1.0683,0.4613) (1.0784,0.4577) (1.0884,0.4540) (1.0984,0.4504) (1.1085,0.4468) (1.1185,0.4432) (1.1285,0.4396) (1.1386,0.4361) (1.1486,0.4325) (1.1586,0.4290) (1.1686,0.4255) (1.1787,0.4221) (1.1887,0.4186) (1.1987,0.4152) (1.2088,0.4118) (1.2188,0.4084) (1.2288,0.4050) (1.2389,0.4016) (1.2489,0.3983) (1.2589,0.3950) (1.2690,0.3917) (1.2790,0.3884) (1.2890,0.3851) (1.2991,0.3819) (1.3091,0.3787) (1.3191,0.3755) (1.3292,0.3723) (1.3392,0.3692) (1.3492,0.3660) (1.3592,0.3629) (1.3693,0.3598) (1.3793,0.3568) (1.3893,0.3537) (1.3994,0.3507) (1.4094,0.3477) (1.4194,0.3447) (1.4295,0.3417) (1.4395,0.3387) (1.4495,0.3358) (1.4596,0.3329) (1.4696,0.3300) (1.4796,0.3271) (1.4897,0.3243) (1.4997,0.3215) (1.5097,0.3186) (1.5197,0.3159) (1.5298,0.3131) (1.5398,0.3103) (1.5498,0.3076) (1.5599,0.3049) (1.5699,0.3022) (1.5799,0.2995) (1.5900,0.2969) (1.6000,0.2943)};
\addlegendentry{Brownian rotation, sharp readout (classical)}
\addplot[green!40!black,line width=1.1pt,dashed] coordinates {(0.0050,0.6521) (0.0100,0.6522) (0.0150,0.6522) (0.0200,0.6523) (0.0250,0.6524) (0.0300,0.6525) (0.0350,0.6526) (0.0400,0.6528) (0.0450,0.6530) (0.0500,0.6532) (0.0550,0.6534) (0.0600,0.6536) (0.0650,0.6539) (0.0700,0.6541) (0.0750,0.6544) (0.0800,0.6547) (0.0850,0.6550) (0.0900,0.6553) (0.0950,0.6556) (0.1000,0.6560) (0.1050,0.6563) (0.1100,0.6567) (0.1150,0.6570) (0.1200,0.6574) (0.1250,0.6578) (0.1300,0.6582) (0.1350,0.6586) (0.1400,0.6590) (0.1450,0.6594) (0.1500,0.6598) (0.1550,0.6602) (0.1600,0.6606) (0.1650,0.6610) (0.1700,0.6615) (0.1750,0.6619) (0.1800,0.6623) (0.1850,0.6628) (0.1900,0.6632) (0.1950,0.6637) (0.2000,0.6641) (0.2050,0.6646) (0.2100,0.6651) (0.2150,0.6656) (0.2200,0.6662) (0.2250,0.6667) (0.2300,0.6673) (0.2350,0.6679) (0.2400,0.6685) (0.2450,0.6692) (0.2500,0.6699) (0.2550,0.6706) (0.2600,0.6714) (0.2650,0.6722) (0.2700,0.6731) (0.2750,0.6740) (0.2800,0.6750) (0.2850,0.6760) (0.2900,0.6771) (0.2950,0.6783) (0.3000,0.6795) (0.3050,0.6808) (0.3100,0.6821) (0.3150,0.6836) (0.3200,0.6851) (0.3250,0.6866) (0.3300,0.6883) (0.3350,0.6900) (0.3400,0.6918) (0.3450,0.6937) (0.3500,0.6957) (0.3550,0.6978) (0.3600,0.6999) (0.3650,0.7022) (0.3700,0.7045) (0.3750,0.7069) (0.3800,0.7093) (0.3850,0.7119) (0.3900,0.7145) (0.3950,0.7172) (0.4000,0.7200) (0.4050,0.7229) (0.4100,0.7258) (0.4150,0.7289) (0.4200,0.7319) (0.4250,0.7351) (0.4300,0.7383) (0.4350,0.7416) (0.4400,0.7450) (0.4450,0.7485) (0.4500,0.7520) (0.4550,0.7555) (0.4600,0.7591) (0.4650,0.7628) (0.4700,0.7665) (0.4750,0.7703) (0.4800,0.7742) (0.4850,0.7781) (0.4900,0.7820) (0.4950,0.7860) (0.5000,0.7900) (0.5050,0.7941) (0.5100,0.7982) (0.5150,0.8024) (0.5200,0.8066) (0.5250,0.8109) (0.5300,0.8152) (0.5350,0.8195) (0.5400,0.8239) (0.5450,0.8283) (0.5500,0.8327) (0.5550,0.8372) (0.5600,0.8417) (0.5650,0.8462) (0.5700,0.8508) (0.5750,0.8554) (0.5800,0.8600) (0.5850,0.8647) (0.5900,0.8694) (0.5950,0.8741) (0.6000,0.8789) (0.6050,0.8836) (0.6100,0.8885) (0.6150,0.8933) (0.6200,0.8981) (0.6250,0.9030) (0.6300,0.9079) (0.6350,0.9129) (0.6400,0.9178) (0.6450,0.9228) (0.6500,0.9278) (0.6550,0.9329) (0.6600,0.9379) (0.6650,0.9430) (0.6700,0.9481) (0.6750,0.9532) (0.6800,0.9584) (0.6850,0.9635) (0.6900,0.9687) (0.6950,0.9739) (0.7000,0.9791) (0.7050,0.9843) (0.7100,0.9895) (0.7150,0.9948) (0.7200,1.0000) (0.7250,1.0052) (0.7300,1.0105) (0.7350,1.0157) (0.7400,1.0209) (0.7450,1.0261) (0.7500,1.0313) (0.7550,1.0365) (0.7600,1.0417) (0.7650,1.0468) (0.7700,1.0519) (0.7750,1.0570) (0.7800,1.0620) (0.7850,1.0670) (0.7854,1.0674) (0.7900,1.0720) (0.7950,1.0769) (0.8000,1.0817) (0.8050,1.0865) (0.8100,1.0912) (0.8150,1.0959) (0.8200,1.1005) (0.8250,1.1050) (0.8300,1.1094) (0.8350,1.1138) (0.8400,1.1181) (0.8450,1.1223) (0.8500,1.1264) (0.8550,1.1304) (0.8600,1.1343) (0.8650,1.1381) (0.8700,1.1418) (0.8750,1.1455) (0.8800,1.1490) (0.8850,1.1524) (0.8900,1.1557) (0.8950,1.1589) (0.9000,1.1621) (0.9050,1.1651) (0.9100,1.1680) (0.9150,1.1707) (0.9200,1.1734) (0.9250,1.1760) (0.9300,1.1785) (0.9350,1.1808) (0.9400,1.1831) (0.9450,1.1853) (0.9500,1.1873) (0.9550,1.1893) (0.9600,1.1911) (0.9650,1.1928) (0.9700,1.1944) (0.9750,1.1960) (0.9800,1.1974) (0.9850,1.1987) (0.9900,1.1999) (0.9950,1.2010) (1.0000,1.2021) (1.0050,1.2030) (1.0100,1.2038) (1.0150,1.2045) (1.0200,1.2051) (1.0250,1.2056) (1.0300,1.2060) (1.0350,1.2063) (1.0400,1.2065) (1.0450,1.2066) (1.0472,1.2066) (1.0500,1.2066) (1.0550,1.2065) (1.0600,1.2063) (1.0650,1.2059) (1.0700,1.2055) (1.0750,1.2050) (1.0800,1.2044) (1.0850,1.2036) (1.0900,1.2028) (1.0950,1.2018) (1.1000,1.2008) (1.1050,1.1996) (1.1100,1.1983) (1.1150,1.1970) (1.1200,1.1955) (1.1250,1.1938) (1.1300,1.1921) (1.1350,1.1903) (1.1400,1.1883) (1.1450,1.1862) (1.1500,1.1841) (1.1550,1.1817) (1.1600,1.1793) (1.1650,1.1768) (1.1700,1.1741) (1.1750,1.1713) (1.1800,1.1683) (1.1850,1.1653) (1.1900,1.1621) (1.1950,1.1588) (1.2000,1.1554) (1.2050,1.1518) (1.2100,1.1481) (1.2150,1.1443) (1.2200,1.1404) (1.2250,1.1363) (1.2300,1.1321) (1.2350,1.1278) (1.2400,1.1233) (1.2450,1.1187) (1.2500,1.1140) (1.2550,1.1092) (1.2600,1.1043) (1.2650,1.0992) (1.2700,1.0941) (1.2750,1.0888) (1.2800,1.0834) (1.2850,1.0779) (1.2900,1.0723) (1.2950,1.0666) (1.3000,1.0608) (1.3050,1.0549) (1.3100,1.0489) (1.3150,1.0428) (1.3200,1.0366) (1.3250,1.0304) (1.3300,1.0240) (1.3350,1.0176) (1.3400,1.0111) (1.3450,1.0046) (1.3500,0.9979) (1.3550,0.9912) (1.3600,0.9844) (1.3650,0.9776) (1.3700,0.9707) (1.3750,0.9638) (1.3800,0.9568) (1.3850,0.9497) (1.3900,0.9426) (1.3950,0.9354) (1.4000,0.9282) (1.4050,0.9209) (1.4100,0.9136) (1.4150,0.9062) (1.4200,0.8988) (1.4250,0.8913) (1.4300,0.8838) (1.4350,0.8763) (1.4400,0.8687) (1.4450,0.8610) (1.4500,0.8533) (1.4550,0.8455) (1.4600,0.8377) (1.4650,0.8299) (1.4700,0.8220) (1.4750,0.8140) (1.4800,0.8060) (1.4850,0.7980) (1.4900,0.7899) (1.4950,0.7817) (1.5000,0.7735) (1.5050,0.7653) (1.5100,0.7570) (1.5150,0.7486) (1.5200,0.7402) (1.5250,0.7318) (1.5300,0.7233) (1.5350,0.7147) (1.5400,0.7061) (1.5450,0.6975) (1.5500,0.6888) (1.5550,0.6800) (1.5600,0.6712) (1.5650,0.6624) (1.5700,0.6535) (1.5750,0.6446) (1.5800,0.6357) (1.5850,0.6267) (1.5900,0.6176) (1.5950,0.6085) (1.6000,0.5994)};
\addlegendentry{quantum rotor, meter readout $g=\pi/4$}
\addplot[orange!85!black,line width=1.1pt,dashdotted] coordinates {(0.0050,0.6915) (0.0100,0.6916) (0.0150,0.6917) (0.0200,0.6918) (0.0250,0.6919) (0.0300,0.6921) (0.0350,0.6923) (0.0400,0.6925) (0.0450,0.6928) (0.0500,0.6931) (0.0550,0.6934) (0.0600,0.6937) (0.0650,0.6940) (0.0700,0.6944) (0.0750,0.6947) (0.0800,0.6951) (0.0850,0.6955) (0.0900,0.6958) (0.0950,0.6962) (0.1000,0.6965) (0.1050,0.6968) (0.1100,0.6972) (0.1150,0.6974) (0.1200,0.6977) (0.1250,0.6979) (0.1300,0.6981) (0.1350,0.6982) (0.1400,0.6983) (0.1450,0.6984) (0.1500,0.6984) (0.1550,0.6983) (0.1600,0.6982) (0.1650,0.6980) (0.1700,0.6977) (0.1750,0.6974) (0.1800,0.6970) (0.1850,0.6965) (0.1900,0.6960) (0.1950,0.6954) (0.2000,0.6948) (0.2050,0.6941) (0.2100,0.6933) (0.2150,0.6925) (0.2200,0.6917) (0.2250,0.6909) (0.2300,0.6900) (0.2350,0.6891) (0.2400,0.6883) (0.2450,0.6874) (0.2500,0.6866) (0.2550,0.6858) (0.2600,0.6850) (0.2650,0.6844) (0.2700,0.6837) (0.2750,0.6832) (0.2800,0.6828) (0.2850,0.6825) (0.2900,0.6823) (0.2950,0.6822) (0.3000,0.6823) (0.3050,0.6825) (0.3100,0.6829) (0.3150,0.6835) (0.3200,0.6842) (0.3250,0.6851) (0.3300,0.6862) (0.3350,0.6875) (0.3400,0.6889) (0.3450,0.6906) (0.3500,0.6925) (0.3550,0.6945) (0.3600,0.6968) (0.3650,0.6992) (0.3700,0.7019) (0.3750,0.7047) (0.3800,0.7077) (0.3850,0.7109) (0.3900,0.7143) (0.3950,0.7179) (0.4000,0.7216) (0.4050,0.7255) (0.4100,0.7295) (0.4150,0.7337) (0.4200,0.7381) (0.4250,0.7425) (0.4300,0.7471) (0.4350,0.7519) (0.4400,0.7567) (0.4450,0.7617) (0.4500,0.7668) (0.4550,0.7720) (0.4600,0.7773) (0.4650,0.7827) (0.4700,0.7881) (0.4750,0.7937) (0.4800,0.7993) (0.4850,0.8050) (0.4900,0.8108) (0.4950,0.8167) (0.5000,0.8226) (0.5050,0.8285) (0.5100,0.8346) (0.5150,0.8406) (0.5200,0.8468) (0.5250,0.8530) (0.5300,0.8592) (0.5350,0.8654) (0.5400,0.8718) (0.5450,0.8781) (0.5500,0.8845) (0.5550,0.8909) (0.5600,0.8973) (0.5650,0.9038) (0.5700,0.9103) (0.5750,0.9168) (0.5800,0.9234) (0.5850,0.9300) (0.5900,0.9366) (0.5950,0.9432) (0.6000,0.9499) (0.6050,0.9566) (0.6100,0.9634) (0.6150,0.9701) (0.6200,0.9769) (0.6250,0.9838) (0.6300,0.9907) (0.6350,0.9976) (0.6400,1.0046) (0.6450,1.0116) (0.6500,1.0187) (0.6550,1.0259) (0.6600,1.0330) (0.6650,1.0403) (0.6700,1.0476) (0.6750,1.0550) (0.6800,1.0624) (0.6850,1.0699) (0.6900,1.0775) (0.6950,1.0852) (0.7000,1.0929) (0.7050,1.1006) (0.7100,1.1085) (0.7150,1.1164) (0.7200,1.1243) (0.7250,1.1323) (0.7300,1.1404) (0.7350,1.1485) (0.7400,1.1566) (0.7450,1.1647) (0.7500,1.1729) (0.7550,1.1811) (0.7600,1.1893) (0.7650,1.1974) (0.7700,1.2056) (0.7750,1.2137) (0.7800,1.2218) (0.7850,1.2298) (0.7854,1.2304) (0.7900,1.2377) (0.7950,1.2455) (0.8000,1.2533) (0.8050,1.2609) (0.8100,1.2685) (0.8150,1.2758) (0.8200,1.2831) (0.8250,1.2902) (0.8300,1.2971) (0.8350,1.3039) (0.8400,1.3105) (0.8450,1.3169) (0.8500,1.3231) (0.8550,1.3292) (0.8600,1.3350) (0.8650,1.3406) (0.8700,1.3461) (0.8750,1.3513) (0.8800,1.3563) (0.8850,1.3612) (0.8900,1.3658) (0.8950,1.3702) (0.9000,1.3744) (0.9050,1.3785) (0.9100,1.3823) (0.9150,1.3860) (0.9200,1.3895) (0.9250,1.3928) (0.9300,1.3959) (0.9350,1.3988) (0.9400,1.4016) (0.9450,1.4042) (0.9500,1.4067) (0.9550,1.4090) (0.9600,1.4112) (0.9650,1.4132) (0.9700,1.4151) (0.9750,1.4168) (0.9800,1.4184) (0.9850,1.4199) (0.9900,1.4213) (0.9950,1.4225) (1.0000,1.4236) (1.0050,1.4246) (1.0100,1.4255) (1.0150,1.4262) (1.0200,1.4269) (1.0250,1.4274) (1.0300,1.4279) (1.0350,1.4282) (1.0400,1.4284) (1.0450,1.4285) (1.0472,1.4285) (1.0500,1.4285) (1.0550,1.4284) (1.0600,1.4281) (1.0650,1.4278) (1.0700,1.4274) (1.0750,1.4268) (1.0800,1.4261) (1.0850,1.4254) (1.0900,1.4245) (1.0950,1.4235) (1.1000,1.4223) (1.1050,1.4211) (1.1100,1.4197) (1.1150,1.4182) (1.1200,1.4166) (1.1250,1.4148) (1.1300,1.4129) (1.1350,1.4109) (1.1400,1.4087) (1.1450,1.4064) (1.1500,1.4039) (1.1550,1.4012) (1.1600,1.3984) (1.1650,1.3954) (1.1700,1.3923) (1.1750,1.3889) (1.1800,1.3854) (1.1850,1.3817) (1.1900,1.3778) (1.1950,1.3736) (1.2000,1.3693) (1.2050,1.3648) (1.2100,1.3600) (1.2150,1.3551) (1.2200,1.3499) (1.2250,1.3445) (1.2300,1.3388) (1.2350,1.3330) (1.2400,1.3269) (1.2450,1.3206) (1.2500,1.3141) (1.2550,1.3074) (1.2600,1.3005) (1.2650,1.2933) (1.2700,1.2860) (1.2750,1.2784) (1.2800,1.2707) (1.2850,1.2628) (1.2900,1.2548) (1.2950,1.2465) (1.3000,1.2382) (1.3050,1.2296) (1.3100,1.2210) (1.3150,1.2122) (1.3200,1.2034) (1.3250,1.1944) (1.3300,1.1853) (1.3350,1.1761) (1.3400,1.1669) (1.3450,1.1576) (1.3500,1.1483) (1.3550,1.1389) (1.3600,1.1294) (1.3650,1.1200) (1.3700,1.1104) (1.3750,1.1009) (1.3800,1.0913) (1.3850,1.0818) (1.3900,1.0722) (1.3950,1.0625) (1.4000,1.0529) (1.4050,1.0432) (1.4100,1.0335) (1.4150,1.0238) (1.4200,1.0141) (1.4250,1.0043) (1.4300,0.9945) (1.4350,0.9846) (1.4400,0.9748) (1.4450,0.9648) (1.4500,0.9548) (1.4550,0.9448) (1.4600,0.9347) (1.4650,0.9246) (1.4700,0.9143) (1.4750,0.9040) (1.4800,0.8937) (1.4850,0.8833) (1.4900,0.8727) (1.4950,0.8621) (1.5000,0.8515) (1.5050,0.8407) (1.5100,0.8299) (1.5150,0.8190) (1.5200,0.8080) (1.5250,0.7969) (1.5300,0.7857) (1.5350,0.7744) (1.5400,0.7631) (1.5450,0.7517) (1.5500,0.7402) (1.5550,0.7286) (1.5600,0.7169) (1.5650,0.7052) (1.5700,0.6934) (1.5750,0.6815) (1.5800,0.6696) (1.5850,0.6576) (1.5900,0.6456) (1.5950,0.6335) (1.6000,0.6213)};
\addlegendentry{quantum rotor, meter readout $g=1.04$}
\addplot[only marks,mark=*,mark size=1.6pt,black] coordinates {(0.7854,1.4142) (1.0472,1.4285) (1.0472,1.2066)};
\node[font=\scriptsize,anchor=east] at (axis cs:0.77,1.45) {$\sqrt2$};
\end{axis}
\end{tikzpicture}
\caption{Leggett--Garg combination $K_3$ for three equally spaced readouts. Stationary Brownian rotation read by $\sgn\cos\Theta$, like every commutative kime model with noninvasive readout, satisfies $K_3\le1$. A free quantum rotor in its uniform ground state violates the bound: with the sharp readout it reaches $\sqrt2$ at $\tau=T_{\rm rev}/8$ ($\tau/2I=\pi/4$), and with the finite-energy meter readout of Proposition~\ref{prop:meter} it reaches $1.2066$ for $g=\pi/4$ and $1.4285$ for $g=1.04$ at $\tau=T_{\rm rev}/6$ ($\tau/2I=\pi/3$).}
\label{fig:lg}
\end{figure}
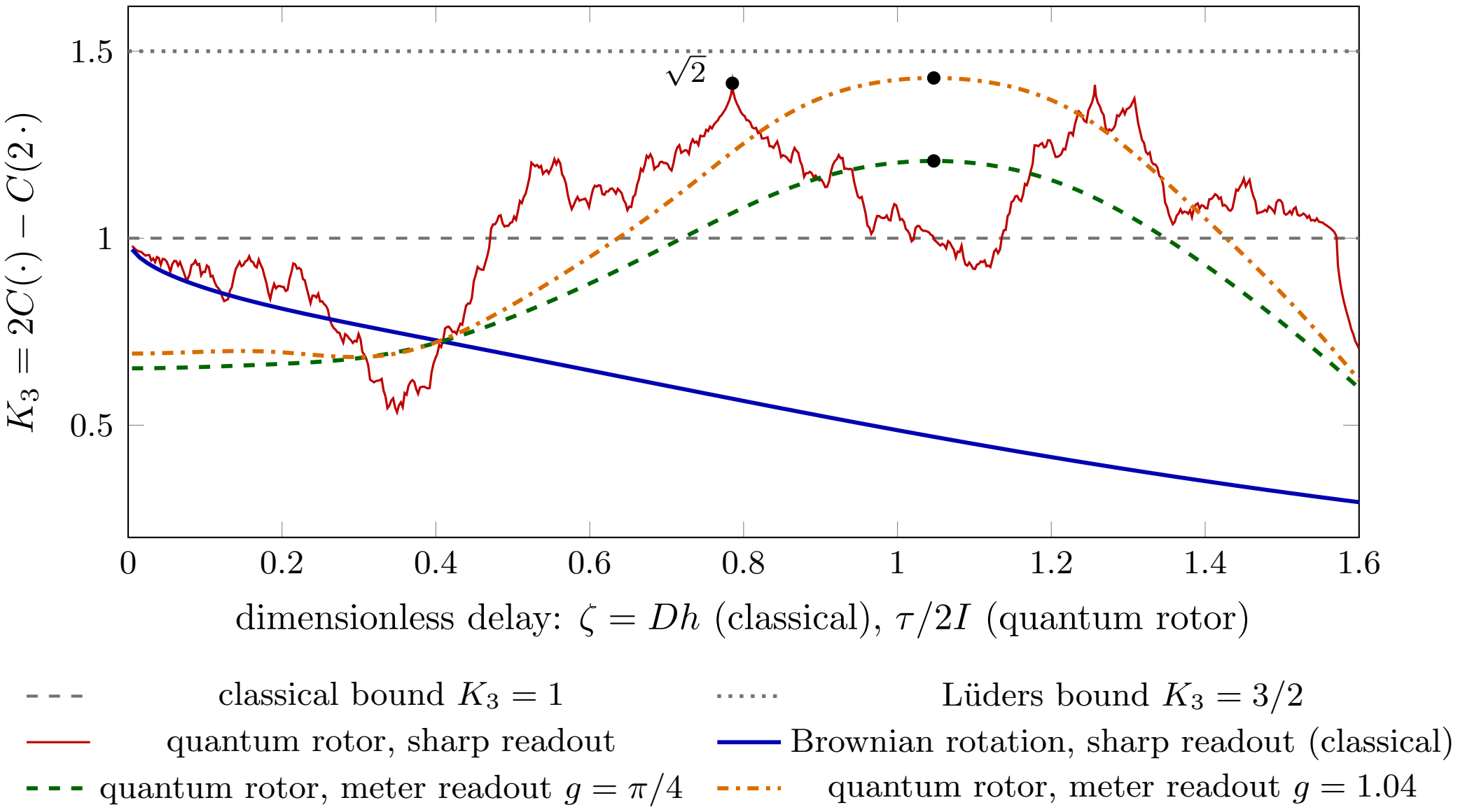

The correlator \eqref{eq:rotor} has cusps at rational multiples of $\pi I$, a quantum carpet. A search over all rational points $\tau/(2I)=\pi p/q$ with $q\le40$ and a grid of $3000$ points found no value of $K_3$ above $\sqrt2$, which is below the L\"uders bound $\frac32$ for two-outcome projective measurements \cite{BudroniEmary}. Every one-time statistic of the rotor in $\lvert0\rangle$ coincides with that of the classical uniform phase; only multi-time correlations reveal noncommutativity (Figure~\ref{fig:lg}).

\begin{corollary}[The quantum rotor as imaginary-time phase diffusion]\label{cor:continuation}
The classical sign correlator of stationary Brownian rotation is $C_{\rm cl}(\zeta)=\sum_{k\ \mathrm{odd}}\frac8{\pi^2k^2}e^{-k^2\zeta}$ with $\zeta=Dh$, and \eqref{eq:rotor} is $C(\tau)=\Re C_{\rm cl}(i\tau/2I)$. In the language of Proposition~\ref{prop:kimeevolution} and Corollary~\ref{cor:wick}, rotating the kime phase of the evolution parameter by a quarter turn maps a commutative kime model that obeys \eqref{eq:lg} onto a noncommutative one that violates it. The Leggett--Garg combination is an observable that separates the two, subject to the caveats of Corollary~\ref{cor:disturbance}.
\end{corollary}

The sharp readout is an idealization. Its post-readout states are the normalized indicators of the two half-circles, whose angular-momentum distributions decay as $k^{-2}$, so that their mean kinetic energy $\langle N^2\rangle/(2I)$ is infinite. A projection onto a half-circle would transfer unbounded energy to the rotor. A readout of finite resolution and finite energy is obtained by coupling the rotor to a two-level meter.

\begin{proposition}[Meter readout of finite energy]\label{prop:meter}
Let the rotor of Proposition~\ref{prop:rotor} interact impulsively with a two-level meter prepared in $\lvert0\rangle$ through the unitary $\exp(-ig\cos\theta\otimes\sigma_y)$, $g>0$, and let the meter then be read in the eigenbasis of $\sigma_x$, with outcomes $a=\pm1$. Write $A=\cos(g\cos\theta)$, $B=\sin(g\cos\theta)$, and $F_g=\sin(2g\cos\theta)$.
\begin{enumerate}[(i)]
\item \emph{Instrument.} The outcome $a$ has the Kraus operator $M_a=(A+aB)/\sqrt2$, a multiplication operator, and the effect $M_a^2=\frac12(1+aF_g)$. For $g\le\pi/4$, $M_a\ge0$, and the readout is the L\"uders instrument of the unsharp phase observable $F_g$.
\item \emph{Energy.} In the state $\lvert0\rangle$ both outcomes have probability $\frac12$, and each post-readout state has $\langle N^2\rangle=g^2/2$, that is, mean kinetic energy $g^2/(4I)$.
\item \emph{Correlator.} With $V_\tau=e^{-iH\tau}$, the sequential correlator of two readouts separated by $\tau$ is
\[
 C_g(\tau)=2\,\Re\langle V_\tau A,F_gV_\tau B\rangle,
\]
a combination of the functions $\cos(n\tau/2I)$ with odd $n$ only. Consequently $C_g(T_{\rm rev}/4)=0$, $C_g(T_{\rm rev}/3)=-C_g(T_{\rm rev}/6)$, and $\tau=T_{\rm rev}/6$ is a stationary point of $K_3(\tau)=2C_g(\tau)-C_g(2\tau)$.
\item \emph{Leggett--Garg values.} With the Bessel function $J_0$, three equally spaced readouts give
\begin{align}
 K_3(T_{\rm rev}/8)&=2C_g(T_{\rm rev}/8)=\sqrt2\,\bigl[J_0(\sqrt2\,g)-J_0(\sqrt{10}\,g)\bigr],\label{eq:meter8}\\
 K_3(T_{\rm rev}/6)&=3C_g(T_{\rm rev}/6)=J_0(g)+J_0(\sqrt3\,g)+J_0(2g)+\tfrac12J_0(4g)\notag\\
 &\qquad{}-J_0(\sqrt7\,g)-J_0(3g)-J_0(2\sqrt3\,g)-\tfrac12 .\label{eq:meter6}
\end{align}
\item \emph{No signaling for two readouts.} A readout at time $0$ whose outcome is ignored does not change the outcome distribution of a readout at any later time.
\end{enumerate}
\end{proposition}

\begin{proof}[Proof sketch]
(i) $e^{-i\phi\sigma_y}\lvert0\rangle=\cos\phi\,\lvert0\rangle+\sin\phi\,\lvert1\rangle$ with $\phi=g\cos\theta$, and the $\sigma_x$ eigenvectors are $(\lvert0\rangle\pm\lvert1\rangle)/\sqrt2$. (ii) $F_g$ changes sign under the half-turn $\theta\mapsto\theta+\pi$, so $\langle M_a^2\rangle=\frac12$.
The normalized post-readout states are $A+aB$, and $\partial_\theta(A+aB)=g\sin\theta\,(B-aA)$ has squared norm $g^2\langle\sin^2\theta\,(1-aF_g)\rangle=g^2/2$. (iii) Summing over the first outcome, $C_g=\sum_aa\langle V_\tau M_a1,F_gV_\tau M_a1\rangle=2\Re\langle V_\tau A,F_gV_\tau B\rangle$. The function $A$ contains only even Fourier modes $k$, and $B$ only odd modes $l$.
The mode pair $(k,l)$ contributes the frequency $(k^2-l^2)/(2I)$, and $k^2-l^2$ is odd. For odd $n$, $\cos(n\pi/2)=0$, $\cos(2n\pi/3)=-\cos(n\pi/3)$, and $\sin(2n\pi/3)=\sin(n\pi/3)$, which give the three statements. (iv) At $T_{\rm rev}/8$ and $T_{\rm rev}/6$ the propagator maps $A$ and $B$ to finite combinations of their rotated copies, and the uniform average of $\cos(u\cos\theta+w\sin\theta)$ is $J_0(\sqrt{u^2+w^2})$.
This computation is shown in Appendix~\ref{app:proofs}. (v) The half-turn commutes with $H$, so $V_\tau A$ is even and $V_\tau B$ odd under it, while $F_g$ is odd; hence $\langle V_\tau A,F_gV_\tau A\rangle=\langle V_\tau B,F_gV_\tau B\rangle=0$, and the later outcome has probability $\frac12+\frac b2[\langle V_\tau A,F_gV_\tau A\rangle+\langle V_\tau B,F_gV_\tau B\rangle]=\frac12$ for $b=\pm1$, as without the first readout.
\end{proof}

Statements (iii) and (v) use only the oddness of the readout under the half-turn and hold for the sharp readout as well; there $C(T_{\rm rev}/6)=\frac13$ and $K_3(T_{\rm rev}/6)=1$, so the sharp readout does not violate \eqref{eq:lg} at the delay that is optimal for the meter. For $g=\pi/4$, the largest coupling for which the readout is a L\"uders instrument, \eqref{eq:meter8} and \eqref{eq:meter6} give $K_3=1.0674$ and $K_3=1.2066$, with post-readout energy $0.154/I$, and a scan over equal delays confirmed that $T_{\rm rev}/6$ maximizes $K_3$. The bound \eqref{eq:lg} is violated at $T_{\rm rev}/6$ for $g>0.672$ and at $T_{\rm rev}/8$ for $g>0.737$. Over all couplings $0<g\le3$ and equal delays, the largest value found is $K_3=1.4285$, at $g=1.04$ and $T_{\rm rev}/6$, with post-readout energy $0.269/I$. A smooth readout of finite energy exceeds the value $\sqrt2$ of the sharp readout and stays below $\frac32$. A classical driftless Brownian phase read with the same response function obeys $K_3\le\E F_g^2=\frac12[1-J_0(4g)]$, which is $0.652$ for $g=\pi/4$. All closed forms agree with a grid simulation of the rotor to within $10^{-9}$ (Appendix~\ref{app:code}).

\begin{corollary}[Disturbance and noncommutativity]\label{cor:disturbance}
Inequality \eqref{eq:lg} rests on two assumptions, a classical latent phase and readouts that do not alter it, and a violation refutes their conjunction, not either one alone \cite{Emary,WildeMizel}. Three facts delimit what a violation with a kime phase would establish. (a) A commutative model with an invasive readout can violate the bound: if each readout pins a classical Brownian phase until the next visit, then $C_{12}=C_{23}=1$ and $C_{13}=C_{\rm cl}(\zeta)$, so $K_3=2-C_{\rm cl}(\zeta)>1$ ($1.39$ for $\zeta=0.3$, confirmed by simulation). (b) One-time statistics do not reveal such a disturbance: in the pinning model, and for the rotor with either readout by Proposition~\ref{prop:meter}(v), an earlier readout leaves every later one-time distribution unchanged, so the two-time no-signaling-in-time conditions \cite{KoflerBrukner} hold while \eqref{eq:lg} fails. (c) Sequences of three readouts do reveal it: for the rotor with $g=\pi/4$ at $T_{\rm rev}/6$, an intermediate readout changes $\langle Q_1Q_3\rangle$ from $-0.402$ to $-0.103$, and in the pinning model from $C_{\rm cl}(\zeta)$ to $1$; the complete family of no-signaling conditions is necessary and sufficient for a macrorealistic description \cite{ClementeKofler}. In quantum mechanics, the disturbance is the state update of a readout that does not commute with the later one. In a classical model, it would be a mechanical back-action of the meter on the rotor. Therefore, a violation can be attributed to noncommutativity of the kime phase only after classical back-action has been bounded independently, by ideal negative-result readouts \cite{Knee}, by control experiments that quantify the invasiveness of each readout \cite{WildeMizel}, and with identical preparations and readout settings in the three pair contexts. The meter readout helps in one respect. Specifically, its back-action is finite and known, with energy $g^2/(4I)$, whereas that of a sharp projection is unbounded.
\end{corollary}

A Leggett--Garg test with a kime phase thus requires a two-outcome readout of the orientation with known back-action, controls for measurement invasiveness as in Corollary~\ref{cor:disturbance}, and a rotor whose coherence survives two delays, that is, to $T_{\rm rev}/3$ for the meter readout and to $T_{\rm rev}/4$ for the sharp one. Field-free rotational wave packets of molecules show the required revivals \cite{Seideman,StapelfeldtSeideman}, and Leggett--Garg violations have been demonstrated with superconducting circuits and with spins \cite{PalaciosLaloy,Knee,Emary}. This study does not assess the feasibility of the orientation-dependent meter coupling in a specific system. A violation under these controls would show that the kime phase of that system is not a classical latent variable read noninvasively. No such violation is possible for the stochastic kime models of longitudinal data, which are commutative by construction and are read without back-action.

\section{Application to repeated longitudinal measurements}\label{sec:application}

The pipeline for a longitudinal study with repeated runs and a phase-sensitive readout has six steps. (1) Establish or self-calibrate the response model of Assumption~\ref{ass:detector}, including the harmonic label. (2) Check the one-visit marginal against the arcsine law convolved with the error law and verify $\E H_1=\E H_2=0$. (3) Form the debiased products of Section~\ref{sec:inference} for each run. (4) Compute the six statistics with jackknife bias correction and leave-one-run-out standard errors, and apply Holm's adjustment. (5) If $\mathsf{T}_{H}$ rejects, profile the geometry exponent $\beta$ by \eqref{eq:geomfit}; otherwise pool over base visits and report $C_n(h)$, $q_n(h)$, and $J_h$. (6) Interpret rejections through Table~\ref{tab:tests}. Where the detector has an adjustable reference angle, it is set at random and recorded at each visit, and the test $\mathsf T_S$ and the estimates of $\Im\chi_n$ are added.

Table~\ref{tab:application} applies the pipeline to one simulated study per reference model with $N=300$ runs, the design of Table~\ref{tab:cert}, and self-calibration. The calibration recovered $\hat a=1.000$ and $\hat\sigma=0.301$ (true $1$ and $0.3$) in the Brownian study. After Holm's adjustment over the six tests, no hypothesis was rejected under Brownian rotation.
Resets and Cauchy jumps were detected by $\mathsf{T}_{G}$ and $\mathsf{T}_{B}$, while resets with drift were tracekd by $\mathsf T_O$ and $\mathsf T_J$, with $\widehat B=0.003\,(0.048)$, as Proposition~\ref{prop:twolag}(iv) predicts.
In addition, skewed jumps were detected by $\mathsf T_O$ and $\mathsf T_B$, heterogeneity was detected by $\mathsf{T}_{G}$ and $\mathsf{T}_{B}$, and frequency memory and drift were trached by $\mathsf{T}_{O}$.
Both nonhomogeneous geometries were detected by $\mathsf{T}_{H}$, with the correct exponent selected. Telegraph noise and the even part of the OU memory were not detected in single studies of this size, as Table~\ref{tab:cert} anticipates, and neither was the two-lag contrast under driftless resets, Cauchy jumps, and skewed jumps, where $\widehat J=0.28\,(0.13)$, $0.13\,(0.09)$, and $-0.05\,(0.06)$ did not survive the adjustment. The pooled ratio $\hat\Upsilon=\log\bar C_2(h)/\log\bar C_1(h)$ is approximately median-unbiased under Brownian rotation (median $4.05$ over the $5000$ studies of Table~\ref{tab:cert}) but has a heavy upper tail at this sample size, so inference should use $R_G$ and $J_h$.

\begin{table}[t]
\centering\small
\caption{Worked analysis of one simulated study per model ($N=300$, $J=12$, $h=1$\,s, self-calibrated). Bias-corrected estimates with jackknife standard errors; contrasts are multiplied by $100$. $\hat\beta$ is the profiled geometry exponent and ``sel.'' the selected geometry. Last column: hypotheses rejected after Holm adjustment over the six tests.}
\label{tab:application}
\setlength{\tabcolsep}{3.5pt}
\begin{tabular}{@{}lccccccc@{}}
\toprule
Model & $\hat\beta$ (sel.) & $100\,\widehat M$ & $100\,\widehat O$ & $100\,\widehat R_G$ & $100\,\widehat B$ & $100\,\widehat J$ & Rejected\\
\midrule
(M1) Brownian & $-0.25\,(0.23)$, 0 & $-1.2\,(2.5)$ & $-0.7\,(3.3)$ & $-5.7\,(5.0)$ & $-6.0\,(5.7)$ & $-5.2\,(5.3)$ & none\\
(M1) with drift & $0.05\,(0.18)$, 0 & $1.5\,(2.5)$ & $10.1\,(3.3)$ & $-0.7\,(4.6)$ & $4.7\,(5.5)$ & $0.0\,(5.5)$ & $\mathsf{T}_{O}$\\
(M2) Resets & $0.05\,(0.37)$, 0 & $-1.4\,(2.9)$ & $-2.6\,(3.2)$ & $43.5\,(6.9)$ & $43.3\,(7.7)$ & $27.6\,(13.4)$ & $\mathsf{T}_{G}$, $\mathsf{T}_{B}$\\
(M2) Resets, drift & $0.25\,(0.31)$, 0 & $2.0\,(2.4)$ & $25.3\,(2.9)$ & $-2.0\,(4.2)$ & $0.3\,(4.8)$ & $36.5\,(5.8)$ & $\mathsf{T}_{O}$, $\mathsf{T}_{J}$\\
(M3) Wrapped Cauchy & $0.00\,(0.29)$, 0 & $-1.5\,(3.1)$ & $-1.2\,(3.3)$ & $28.1\,(5.5)$ & $23.8\,(6.1)$ & $13.0\,(8.8)$ & $\mathsf{T}_{G}$, $\mathsf{T}_{B}$\\
(M4) Skewed jumps & $-0.20\,(0.36)$, 0 & $0.8\,(3.0)$ & $26.9\,(3.0)$ & $8.5\,(4.6)$ & $17.6\,(5.3)$ & $-5.1\,(5.9)$ & $\mathsf{T}_{O}$, $\mathsf{T}_{B}$\\
(M5) Heterogeneous & $0.15\,(0.28)$, 0 & $6.7\,(2.9)$ & $7.2\,(3.4)$ & $19.6\,(5.6)$ & $17.7\,(6.0)$ & $11.7\,(9.0)$ & $\mathsf{T}_{G}$, $\mathsf{T}_{B}$\\
(M6) OU frequency & $0.25\,(0.66)$, 0 & $2.4\,(2.6)$ & $14.1\,(3.7)$ & $8.3\,(5.2)$ & $9.1\,(5.9)$ & $5.1\,(8.8)$ & $\mathsf{T}_{O}$\\
(M7) Telegraph & $0.20\,(0.37)$, 0 & $-0.2\,(2.2)$ & $0.5\,(3.2)$ & $-5.7\,(4.4)$ & $-9.6\,(5.0)$ & $-2.5\,(5.2)$ & none\\
(M9) Log-cylinder & $0.75\,(0.41)$, 1 & $3.5\,(2.4)$ & $1.8\,(3.3)$ & $4.2\,(4.7)$ & $8.3\,(5.4)$ & $3.1\,(6.1)$ & $\mathsf{T}_{H}$\\
(M10) Polar plane & $1.85\,(0.21)$, 2 & $-2.5\,(2.5)$ & $-0.4\,(2.9)$ & $0.9\,(4.5)$ & $0.8\,(4.7)$ & $12.0\,(5.7)$ & $\mathsf{T}_{H}$\\
\bottomrule
\end{tabular}
\end{table}

In applications such as repeated functional imaging runs, the response surface is usually unknown. Assumption~\ref{ass:detector} then fails, and without restrictions on the surface the phase law is not identified, because the surface can absorb any reparametrization of the latent phase. Theorem~\ref{thm:ident} applies only after the response has been calibrated or restricted to a known family. The operator framework accordingly shifts the empirical program from one-time phase distributions, which are uniform and uninformative under stationarity, to two- and three-visit statistics of calibrated readouts.

\section{Discussion}\label{sec:discussion}

This study provides a precise answer to the question of whether a kime operator can be formulated. As a self-adjoint operator with kime values as spectral values, it cannot exist (Proposition~\ref{prop:polar}), and no continuous relabeling rescues it (Proposition~\ref{prop:noencode}). As a dynamical parameter, the kime phase is confined to the lower half-plane (Proposition~\ref{prop:kimeevolution}). As a normal operator, a kime observable exists and is unique up to unitary equivalence and multiplicity once covariance under dilations of the clock and rotations of the phase is required (Theorem~\ref{thm:mackey}), and its generators are fixed up to a gauge. This is the same kind of characterization that the Stone-von Neumann theorem gives for position and momentum.
The kime operator is the position operator of the cylinder $\R\times\T$ in logarithmic time, with conjugate dilation generator $D$ and phase charge $N$. A clock reading fixes the radius.
The multiplicity of the clock carries the unrecorded phase.

The empirical content of a kime model lies in the law of its latent phase, and how much of that law is reachable depends on the detector. Clock data reach none of it. A calibrated scalar detector with a fixed orientation reaches the symmetrized laws of single and adjacent increments, enough for tests of time homogeneity, dependence, Gaussianity, and the Brownian law, whose size and power we certified. A detector with recorded orientations reaches the joint law of the phase, and with it the sign of a drift and the symmetry on which two of the tests rely. Quantum probes reach the complex characteristic function and, through a Leggett--Garg test with controlled back-action, the commutativity of the phase. The program is falsifiable at three levels. First, a phase law can be rejected by $\mathsf{T}_{M}$, $\mathsf{T}_{O}$, $\mathsf{T}_{G}$, $\mathsf{T}_{B}$, and $\mathsf T_J$.
Second, a kime geometry by $\mathsf{T}_{H}$ and the profile of $\beta$.
And third, the classical character of a kime phase that is read noninvasively by \eqref{eq:lg}.

This approach has several limitations. First, commutative kime models are equivalent to classical stochastic phase models, so tests using only commuting readouts cannot distinguish a complex-time ontology from a classical fluctuating field. Distinguishing them requires a theory with a coupling derived independently of the data that constrains multiple experimental regimes, for example, the predicted dependence of $D$ on bath temperature at fixed drag for the overdamped marker. Second, identification relies heavily on Assumptions~\ref{ass:stationary} and~\ref{ass:detector}.
Therefore, outcome-dependent dropout, phase-dependent event selection, or unknown response surfaces require explicit modeling. Third, the tests are asymptotic and have modest power against weak alternatives at the reference design, including heterogeneity, weakly coupled telegraph noise, and (for the two-lag test $\mathsf T_J$) jump laws other than resets. Although $\mathsf T_J$ consistently tests the Brownian law within the L'evy class, it typically requires several hundred runs. Finally, a Leggett--Garg violation supports a noncommutative kime phase only to the extent that classical readout back-action is ruled out (Corollary~\ref{cor:disturbance}). Likewise, because classical environments with matching temperature histories can reproduce the three kime geometries, a kime-specific interpretation depends on the independent predictions in Section~\ref{sec:dynamics}.

Open problems include (i) a kime extension of covariant time-of-arrival observables, where the clock is a random outcome rather than a design parameter, (ii) noncommutative kime models with couplings motivated by physics rather than by analogy, (iii) efficient orientation designs, and an extension of the two-lag contrast to phases with nonstationary increments, and (iv) the relation between the dilation-covariant log-cylinder geometry and aging phenomena in systems with a physical time origin.

\newpage

\section*{Acknowledgments}

Parts of this work were supported by funding from NSF (2611649, 1916425, 1734853) and NIH (UL1 TR002240 and T32 GM141746).\\

\section*{Data and code availability}
No experimental data were used. The companion script \texttt{kime\_operator\_validation\_V3.py} generates the reported simulation results, see Appendix~\ref{app:code}.

\newpage

\appendix
APPNEDIX

\section{Proofs}\label{app:proofs}

\paragraph{Proof of Theorem~\ref{thm:ident}.}
\emph{Step 1 (deconvolution).} The joint characteristic function of $(Y_1,\dots,Y_J)$ is that of $(\mu+a\cos\Theta_{t_j})_j$ times $\prod_j\varphi_\epsilon(u_j)$; since $\varphi_\epsilon$ vanishes nowhere, the law of $(\cos\Theta_{t_j})_j$ is determined, and conversely, it determines the law of the responses.

\emph{Step 2 (moments).} A law on $[-1,1]^J$ is determined by its mixed moments, equivalently by $m(k)=\E\prod_j\cos(k_j\Theta_{t_j})$, $k\in\N_0^J$, because Chebyshev polynomials span the polynomials.

\emph{Step 3 (neutral sign patterns).} Writing $\Theta_{t_j}=\Theta_{t_1}+S_j$ with $S_1=0$ and $S_j=\delta_1+\dots+\delta_{j-1}$,
\[
 m(k)=2^{-J}\sum_{\epsilon\in\{\pm1\}^J}\E\,e^{i\sum_j\epsilon_jk_j\Theta_{t_j}}=2^{-J}\sum_{\epsilon:\ \sum_j\epsilon_jk_j=0}\E\,e^{i\sum_{j\ge2}\epsilon_jk_jS_j},
\]
because under Assumption~\ref{ass:stationary} the factor $\E e^{i(\sum_j\epsilon_jk_j)\Theta_{t_1}}$ vanishes unless the total coefficient is zero.

\emph{Step 4 ($J=2$).} Neutral patterns require $k_1=k_2=n$, giving $m(n,n)=\frac12\Re\chi_n(t_1,t_2)$; all other moments vanish identically. The values $\Re\chi_n$ are the Fourier coefficients of $\mathcal L^s(\delta_1)$.

\emph{Step 5 ($J=3$).} Let $c\in\Z^3$ with $c_1+c_2+c_3=0$. If all $c_j\ne0$, the largest of $\abs{c_j}$ equals the sum of the other two, and the only neutral sign patterns for $k=\abs c$ are $\pm\epsilon$ with $\epsilon\circ k=c$; hence $m(\abs c)=\frac14\Re\E e^{i(c_2S_2+c_3S_3)}$. If some $c_j=0$, the moment reduces to a two-visit moment. Since $c_2S_2+c_3S_3=(c_2+c_3)\delta_1+c_3\delta_2$ and $(c_2,c_3)$ ranges over $\Z^2$, every value $\Re\E e^{i(k_1\delta_1+k_2\delta_2)}$ is identified, and these are the Fourier coefficients of $\mathcal L^s(\delta_1,\delta_2)$. Conversely these values determine every $m(k)$.

\emph{Step 6 ($J=4$).} The Fourier coefficients of law $\mathrm B$ differ from those of law $\mathrm A$ only at $\pm(1,0,1)$, where they equal $-\varepsilon$, and at $\pm(1,0,-1)$, where they equal $\varepsilon$. These frequencies arise only from coefficient vectors $c$ with $\abs c=(1,1,1,1)$, whose six neutral patterns give $m(1,1,1,1)=\frac18[\Re\E e^{i(\delta_1-\delta_3)}+\Re\E e^{i(\delta_1+\delta_3)}+\Re\E e^{i(\delta_1+2\delta_2+\delta_3)}]$. Law $\mathrm B$ changes the first two terms by $+\varepsilon$ and $-\varepsilon$, so every moment is unchanged. The density of $\mathrm B$ is invariant under $(\delta_1,\delta_3)\mapsto(-\delta_1,-\delta_3)$, and $\E_{\mathrm B}[\sin\delta_1\sin\delta_3]=\varepsilon$, so the two symmetrized laws differ.

\emph{Step 7.} The reflection $\Theta\mapsto-\Theta$ preserves the law of the responses and maps $\chi_n$ to $\overline{\chi_n}$, so neither $\Im\chi_n$ nor the sign of a drift is identified. \qed

\paragraph{Proof of Proposition~\ref{prop:meter}(iv).}
Write $x=\tau/(2I)$, so that $V_\tau$ multiplies the Fourier mode $e^{ik\theta}$ by $e^{-ik^2x}$, and let $\langle\cdot\rangle$ denote the uniform average over $\theta$. For real $u,w$, $\langle\cos(u\cos\theta+w\sin\theta)\rangle=J_0(\sqrt{u^2+w^2})$. For angles $s,s'$ define $\mathcal T(s,s')=\langle\cos(g\cos(\theta+s))\,F_g(\theta)\,\sin(g\cos(\theta+s'))\rangle$. The identity $\cos\alpha\sin\beta\sin\gamma=\frac14[\cos(\alpha+\beta-\gamma)+\cos(\alpha-\beta+\gamma)-\cos(\alpha+\beta+\gamma)-\cos(\alpha-\beta-\gamma)]$ with $\alpha=g\cos(\theta+s)$, $\beta=2g\cos\theta$, $\gamma=g\cos(\theta+s')$ gives
\begin{equation}\label{eq:Tss}
 \mathcal T(s,s')=\tfrac14\bigl[J_0(g\abs{e^{is}+2-e^{is'}})+J_0(g\abs{e^{is}-2+e^{is'}})-J_0(g\abs{e^{is}+2+e^{is'}})-J_0(g\abs{e^{is}-2-e^{is'}})\bigr],
\end{equation}
because each of the four arguments has the form $g\,\Re[z\,e^{i\theta}]$ with the complex number $z$ shown.

\emph{Delay $T_{\rm rev}/8$} ($x=\pi/4$). The factor $e^{-ik^2\pi/4}$ equals $(-1)^{k/2}$ for even $k$ and $e^{-i\pi/4}$ for odd $k$, since then $k^2\equiv1\pmod8$. Hence $V_\tau A=A(\cdot+\pi/2)$ and $V_\tau B=e^{-i\pi/4}B$, so that $C_g=2\Re[e^{-i\pi/4}]\,\mathcal T(\pi/2,0)=\sqrt2\,\mathcal T(\pi/2,0)$. In \eqref{eq:Tss}, $\abs{i+2-1}=\abs{i-2+1}=\sqrt2$ and $\abs{i+2+1}=\abs{i-2-1}=\sqrt{10}$, so $\mathcal T(\pi/2,0)=\frac12[J_0(\sqrt2g)-J_0(\sqrt{10}g)]$; with $C_g(T_{\rm rev}/4)=0$ this is \eqref{eq:meter8}.

\emph{Delay $T_{\rm rev}/6$} ($x=\pi/3$). Put $\rho=e^{-i\pi/3}$. For even $k=2m$ the factor $e^{-ik^2\pi/3}$ equals $1$ if $3\mid m$ and $-\rho$ otherwise; for odd $k$ it equals $-1$ if $3\mid k$ and $\rho$ otherwise. The projections onto these classes of modes are averages over rotations, $PA=\frac13\sum_{j=0}^2A(\cdot+j\pi/3)$ and $P'B=\frac13\sum_{j=0}^2B(\cdot+2j\pi/3)$, so that $V_\tau A=-\rho A+(1+\rho)PA$ and $V_\tau B=\rho B-(1+\rho)P'B$. Since $\Re(1+\rho)=\frac32$ and $\abs{1+\rho}^2=3$,
\[
 \Re\langle V_\tau A,F_gV_\tau B\rangle=-\mathcal T(0,0)+\tfrac32\bigl[\langle A\,F_g\,P'B\rangle+\langle PA\,F_g\,B\rangle\bigr]-3\,\langle PA\,F_g\,P'B\rangle,
\]
and each average is a mean of values $\mathcal T(j\pi/3,2j'\pi/3)$. Evaluating \eqref{eq:Tss} at these pairs of angles, where the moduli take the values $0,1,\sqrt3,2,\sqrt7,3,2\sqrt3,\sqrt{13},4$, gives $\mathcal T(0,0)=\frac14[1-J_0(4g)]$,
\begin{align*}
 \langle A\,F_g\,P'B\rangle+\langle PA\,F_g\,B\rangle&=\tfrac16\bigl[1-J_0(4g)+2J_0(\sqrt3g)-2J_0(\sqrt7g)\bigr],\\
 \langle PA\,F_g\,P'B\rangle&=\tfrac1{36}\bigl[1-J_0(4g)+4J_0(\sqrt3g)-4J_0(\sqrt7g)\\
 &\qquad\quad{}-2J_0(g)-2J_0(2g)+2J_0(3g)+2J_0(2\sqrt3g)\bigr].
\end{align*}
Collecting terms, $C_g(T_{\rm rev}/6)=\frac13[J_0(g)+J_0(\sqrt3g)+J_0(2g)-J_0(\sqrt7g)-J_0(3g)-J_0(2\sqrt3g)]-\frac16[1-J_0(4g)]$, and $K_3=3C_g$ is \eqref{eq:meter6}. \qed

\paragraph{Corollary of Theorem~\ref{thm:mackey}.}
The Weyl relations \eqref{eq:weyl} are the integrated form of \eqref{eq:ccr}. A formal pair satisfying only \eqref{eq:ccr} on a dense domain need not integrate to \eqref{eq:weyl}, which is why uniqueness is stated for covariant PVMs rather than for commutation relations \cite{Galapon}. The finite cyclic analog $\Z_M\times\Z_L$ of \eqref{eq:weyl}, with shift and clock matrices, is verified in Appendix~\ref{app:code}.

\section{Debiased harmonic polynomials}\label{app:harmonics}

With $\nu_k=\E\eta^k$, $\nu_1=0$, and $v=\nu_2$, Lemma~\ref{lem:harmonics} gives
\begin{align*}
 H_1(x)&=x,\\
 H_2(x)&=2x^2-(2v+1),\\
 H_3(x)&=4x^3-(12v+3)x-4\nu_3,\\
 H_4(x)&=8x^4-(48v+8)x^2-32\nu_3x+48v^2-8\nu_4+8v+1 .
\end{align*}
For Gaussian errors $\nu_3=0$ and $\nu_4=3v^2$, so $H_4(x)=8x^4-(48v+8)x^2+24v^2+8v+1$. Higher harmonics need higher noise moments and amplify the error variance rapidly; the tests of Section~\ref{sec:inference} use only $H_1$ and $H_2$, which require only $v$.

\section{Reproducibility}\label{app:code}

The companion script \texttt{kime\_operator\_validation\_V3.py} requires Python~3.9 or later and NumPy only. It runs seven sections: (A) operator identities, including the normal-polar structure, the doubled operator, the empirical kime operator, the discrete Weyl relations and their gauge freedom, the half-plane bound, and the mean-value identity; (B) debiased harmonics and the identification identities, including the four-visit counterexample, verified exactly for all moments with $k_j\le4$, and the identities for recorded orientations; (C) the signatures of Table~\ref{tab:models}, the two-lag identity, and the jump contrast of Proposition~\ref{prop:twolag}; (D) the certification of Table~\ref{tab:cert}, the sample-size, self-calibration, and gain-error studies, the geometry selection, and the oriented design; (E) the worked analysis of Table~\ref{tab:application}; (F) the coherence ladders of Table~\ref{tab:ghz} and the Leggett--Garg computations, including grid simulations of the rotor with sharp and meter readouts and the disturbance checks of Corollary~\ref{cor:disturbance}; and (G) the planning formulas of Section~\ref{sec:inference}. Each section records pass/fail checks; a full run completes all $89$ checks in about two minutes on two CPU cores (Python~3.13, NumPy~2.5), and the output is identical with Python~3.11 and NumPy~1.24. All random streams derive from the master seed $20261212$.


\newpage

\begin{thebibliography}{99}
\small
\setlength{\itemsep}{2pt}

\bibitem{TCIU} I.~D. Dinov and M.~V. Velev, \emph{Data Science: Time Complexity, Inferential Uncertainty, and Spacekime Analytics} (De Gruyter, Berlin, 2021), \href{https://doi.org/10.1515/9783110697827}{doi:10.1515/9783110697827}.

\bibitem{gasiorowicz2003quantum}
S. Gasiorowicz, \emph{Quantum Physics}. John Wiley \& Sons, 2003.
\bibitem{Pauli} W. Pauli, \emph{General Principles of Quantum Mechanics} (Springer, Berlin, 1980).

\bibitem{Galapon} E.~A. Galapon, Pauli's theorem and quantum canonical pairs: the consistency of a bounded, self-adjoint time operator canonically conjugate to a Hamiltonian with non-empty point spectrum, Proc. R. Soc. Lond. A \textbf{458}, 451--472 (2002).

\bibitem{BGL1994} P. Busch, M. Grabowski, and P.~J. Lahti, Time observables in quantum theory, Phys. Lett. A \textbf{191}, 357--361 (1994).

\bibitem{Holevo} A.~S. Holevo, \emph{Probabilistic and Statistical Aspects of Quantum Theory}, 2nd ed. (Edizioni della Normale, Pisa, 2011).

\bibitem{MugaBook} J.~G. Muga, R. Sala Mayato, and \'I.~L. Egusquiza (eds.), \emph{Time in Quantum Mechanics}, Lecture Notes in Physics Vol.~734 (Springer, Berlin, 2008).

\bibitem{MugaLeavens} J.~G. Muga and C.~R. Leavens, Arrival time in quantum mechanics, Phys. Rep. \textbf{338}, 353--438 (2000).

\bibitem{PageWootters} D.~N. Page and W.~K. Wootters, Evolution without evolution: dynamics described by stationary observables, Phys. Rev. D \textbf{27}, 2885 (1983).

\bibitem{Hohn} P.~A. H\"ohn, A.~R.~H. Smith, and M.~P.~E. Lock, Trinity of relational quantum dynamics, Phys. Rev. D \textbf{104}, 066001 (2021).

\bibitem{Coh} I.~D. Dinov, Coherence-order spectroscopy of phase noise and the zero modes of complex time, \emph{manuscript in review} (2026).

\bibitem{ReedSimon} M. Reed and B. Simon, \emph{Methods of Modern Mathematical Physics I: Functional Analysis}, revised ed. (Academic Press, New York, 1980).

\bibitem{LevyLeblond} J.-M. L\'evy-Leblond, Who is afraid of nonhermitian operators? A quantum description of angle and phase, Ann. Phys. (N.Y.) \textbf{101}, 319--341 (1976).

\bibitem{Roberts} B.~W. Roberts, Unreal observables, Philos. Sci. \textbf{84}, 1265--1274 (2017).

\bibitem{Hunt} G.~A. Hunt, Semi-groups of measures on Lie groups, Trans. Amer. Math. Soc. \textbf{81}, 264--293 (1956).

\bibitem{Applebaum} D. Applebaum, \emph{Probability on Compact Lie Groups} (Springer, Cham, 2014).

\bibitem{Kato} T. Kato, \emph{Perturbation Theory for Linear Operators}, reprint of the 1980 ed. (Springer, Berlin, 1995).

\bibitem{Mackey1949PNAS} G.~W. Mackey, Imprimitivity for representations of locally compact groups I, Proc. Natl. Acad. Sci. USA \textbf{35}, 537--545 (1949).

\bibitem{Varadarajan} V.~S. Varadarajan, \emph{Geometry of Quantum Theory}, 2nd ed. (Springer, New York, 1985).

\bibitem{Folland} G.~B. Folland, \emph{A Course in Abstract Harmonic Analysis}, 2nd ed. (CRC Press, Boca Raton, 2016).

\bibitem{Mackey1949Duke} G.~W. Mackey, A theorem of Stone and von Neumann, Duke Math. J. \textbf{16}, 313--326 (1949).

\bibitem{Hall} B.~C. Hall, \emph{Quantum Theory for Mathematicians}, Graduate Texts in Mathematics Vol.~267 (Springer, New York, 2013).

\bibitem{CarruthersNieto} P. Carruthers and M.~M. Nieto, Phase and angle variables in quantum mechanics, Rev. Mod. Phys. \textbf{40}, 411--440 (1968).

\bibitem{Heinosaari} T. Heinosaari, D. Reitzner, and P. Stano, Notes on joint measurability of quantum observables, Found. Phys. \textbf{38}, 1133--1147 (2008).

\bibitem{LvovskyRaymer} A.~I. Lvovsky and M.~G. Raymer, Continuous-variable optical quantum-state tomography, Rev. Mod. Phys. \textbf{81}, 299--332 (2009).

\bibitem{BergCR} C. Berg, J.~P.~R. Christensen, and P. Ressel, \emph{Harmonic Analysis on Semigroups} (Springer, New York, 1984).

\bibitem{UhlenbeckOrnstein} G.~E. Uhlenbeck and L.~S. Ornstein, On the theory of the Brownian motion, Phys. Rev. \textbf{36}, 823--841 (1930).

\bibitem{LimMuniandy} S.~C. Lim and S.~V. Muniandy, Self-similar Gaussian processes for modeling anomalous diffusion, Phys. Rev. E \textbf{66}, 021114 (2002).

\bibitem{Jeon} J.-H. Jeon, A.~V. Chechkin, and R. Metzler, Scaled Brownian motion: a paradoxical process with a time dependent diffusivity for the description of anomalous diffusion, Phys. Chem. Chem. Phys. \textbf{16}, 15811--15817 (2014).

\bibitem{RevuzYor} D. Revuz and M. Yor, \emph{Continuous Martingales and Brownian Motion}, 3rd ed. (Springer, Berlin, 1999).

\bibitem{BodrovaNJP} A.~S. Bodrova, A.~V. Chechkin, A.~G. Cherstvy, and R. Metzler, Ultraslow scaled Brownian motion, New J. Phys. \textbf{17}, 063038 (2015).

\bibitem{BodrovaPCCP} A. Bodrova, A.~V. Chechkin, A.~G. Cherstvy, and R. Metzler, Quantifying non-ergodic dynamics of force-free granular gases, Phys. Chem. Chem. Phys. \textbf{17}, 21791--21798 (2015).

\bibitem{Bouchaud} J.-P. Bouchaud, L.~F. Cugliandolo, J. Kurchan, and M. M\'ezard, Out of equilibrium dynamics in spin-glasses and other glassy systems, in \emph{Spin Glasses and Random Fields}, edited by A.~P. Young (World Scientific, Singapore, 1998); arXiv:cond-mat/9702070.

\bibitem{vanderVaart} A.~W. van der Vaart, \emph{Asymptotic Statistics} (Cambridge University Press, Cambridge, 1998).

\bibitem{ShaoTu} J. Shao and D. Tu, \emph{The Jackknife and Bootstrap} (Springer, New York, 1995).

\bibitem{Holm} S. Holm, A simple sequentially rejective multiple test procedure, Scand. J. Stat. \textbf{6}, 65--70 (1979).

\bibitem{Szankowski} P. Sza\'nkowski, G. Ramon, J. Krzywda, D. Kwiatkowski, and \L. Cywi\'nski, Environmental noise spectroscopy with qubits subjected to dynamical decoupling, J. Phys.: Condens. Matter \textbf{29}, 333001 (2017).

\bibitem{Degen} C.~L. Degen, F. Reinhard, and P. Cappellaro, Quantum sensing, Rev. Mod. Phys. \textbf{89}, 035002 (2017).

\bibitem{Monz} T. Monz, P. Schindler, J.~T. Barreiro, M. Chwalla, D. Nigg, W.~A. Coish, M. Harlander, W. H\"ansel, M. Hennrich, and R. Blatt, 14-qubit entanglement: creation and coherence, Phys. Rev. Lett. \textbf{106}, 130506 (2011).

\bibitem{Ozaeta} A. Ozaeta and P.~L. McMahon, Decoherence of up to 8-qubit entangled states in a 16-qubit superconducting quantum processor, Quantum Sci. Technol. \textbf{4}, 025015 (2019).

\bibitem{Palma} G.~M. Palma, K.-A. Suominen, and A.~K. Ekert, Quantum computers and dissipation, Proc. R. Soc. Lond. A \textbf{452}, 567--584 (1996).

\bibitem{LeggettGarg} A.~J. Leggett and A. Garg, Quantum mechanics versus macroscopic realism: is the flux there when nobody looks?, Phys. Rev. Lett. \textbf{54}, 857--860 (1985).

\bibitem{Emary} C. Emary, N. Lambert, and F. Nori, Leggett--Garg inequalities, Rep. Prog. Phys. \textbf{77}, 016001 (2014).

\bibitem{Fritz} T. Fritz, Quantum correlations in the temporal Clauser--Horne--Shimony--Holt (CHSH) scenario, New J. Phys. \textbf{12}, 083055 (2010).

\bibitem{BudroniEmary} C. Budroni and C. Emary, Temporal quantum correlations and Leggett--Garg inequalities in multilevel systems, Phys. Rev. Lett. \textbf{113}, 050401 (2014).

\bibitem{WildeMizel} M.~M. Wilde and A. Mizel, Addressing the clumsiness loophole in a Leggett--Garg test of macrorealism, Found. Phys. \textbf{42}, 256--265 (2012).

\bibitem{KoflerBrukner} J. Kofler and \v{C}. Brukner, Condition for macroscopic realism beyond the Leggett--Garg inequalities, Phys. Rev. A \textbf{87}, 052115 (2013).

\bibitem{ClementeKofler} L. Clemente and J. Kofler, Necessary and sufficient conditions for macroscopic realism from quantum mechanics, Phys. Rev. A \textbf{91}, 062103 (2015).

\bibitem{Knee} G.~C. Knee, S. Simmons, E.~M. Gauger, J.~J.~L. Morton, H. Riemann, N.~V. Abrosimov, P. Becker, H.-J. Pohl, K.~M. Itoh, M.~L.~W. Thewalt, G.~A.~D. Briggs, and S.~C. Benjamin, Violation of a Leggett--Garg inequality with ideal non-invasive measurements, Nat. Commun. \textbf{3}, 606 (2012).

\bibitem{Seideman} T. Seideman, Revival structure of aligned rotational wave packets, Phys. Rev. Lett. \textbf{83}, 4971--4974 (1999).

\bibitem{StapelfeldtSeideman} H. Stapelfeldt and T. Seideman, Colloquium: Aligning molecules with strong laser pulses, Rev. Mod. Phys. \textbf{75}, 543--557 (2003).

\bibitem{PalaciosLaloy} A. Palacios-Laloy, F. Mallet, F. Nguyen, P. Bertet, D. Vion, D. Esteve, and A.~N. Korotkov, Experimental violation of a Bell's inequality in time with weak measurement, Nat. Phys. \textbf{6}, 442--447 (2010).

\bibitem{hansell1974borel}
R.~W. Hansell, \emph{On {B}orel mappings and {B}aire functions}, Trans. Amer. Math. Soc. \textbf{194} (1974), 195--211.

\bibitem{kuratowski2014topology}
K.~Kuratowski, \emph{Topology}, Vol.~1, Elsevier, 2014.



\end{thebibliography}
\end{document}